\documentclass[aps, pra, a4paper, showpacs, twocolumn, english, 10pt, nofootinbib]{revtex4-1}
\usepackage[T1]{fontenc}
\usepackage{babel}
\usepackage{bbm, amsthm, bm, textcomp, nicefrac, geometry, ragged2e}
\usepackage[dvipsnames]{xcolor}
\usepackage{float}
\usepackage[bbgreekl]{mathbbol}
\usepackage{graphicx, epstopdf, color, verbatim, enumitem, ulem}
\usepackage{pbox, array}
\usepackage{mathrsfs}
\usepackage{physics}
\usepackage{amssymb}
\usepackage{mathtools}
\usepackage{stackrel}
\usepackage[thinlines]{easytable}
\usepackage{amsmath}
\usepackage{makecell}
\usepackage{aligned-overset}
\usepackage{booktabs}

\makeatletter
\usepackage[caption=false]{subfig}
\addto\captionsenglish{}
\usepackage{hyperref}
\usepackage{tikz}
\usetikzlibrary{shapes,arrows, positioning, calc}  

\hypersetup{
    colorlinks = true,
    linkcolor = BrickRed,
    citecolor = BrickRed,
    filecolor = Black,     
    urlcolor = Black,
}

\DeclareMathSymbol{\shortminus}{\mathbin}{AMSa}{"39}
\newcommand{\sm}{\shortminus}

\renewcommand\bra[1]{{\langle{#1}|}}
\renewcommand\ket[1]{{|{#1}\rangle}}
\begin{document}

\title{Noisy stabilizer formalism for continuous-variable and mixed-dimensional systems}
\author{Paul Aigner}
\email[Corresponding author: ]{paul.aigner@uibk.ac.at}
\affiliation{Institut f\"ur Theoretische Physik, Universit\"at Innsbruck, Technikerstra{\ss}e 21a, 6020 Innsbruck, Austria}
\author{Wolfgang D\"ur}
\affiliation{Institut f\"ur Theoretische Physik, Universit\"at Innsbruck, Technikerstra{\ss}e 21a, 6020 Innsbruck, Austria}
\date{\today}

\begin{abstract}
We extend the noisy stabilizer formalism from uniform finite-dimensional systems to continuous-variable (CV) and heterogeneous finite-dimensional systems, enabling efficient classical simulation of infinite and mixed dimensional stabilizer systems in the presence of noise.  In both cases, a noisy state is
represented by an ideal stabilizer state together with Weyl-diagonal noise
channels, and circuit operations are implemented by updating the ideal state
and the noise independently.  For ideal CV graph states, we derive explicit graphical
noise update rules under Gaussian Clifford operations and quadrature measurements. We also show that two CV graph states are locally Clifford equivalent if and only if they are connected by a finite sequence of graphical operations, i.e. generalized local complementation and local multiplication, extending an analogous result for prime-power dimensional graph states. Furthermore, we discuss non-Weyl-diagonal channels,
finite-squeezing corrections,
and illustrate the CV noisy stabilizer formalism on a noisy graph-state network protocol.  For finite systems with heterogeneous local dimensions,
 we formulate the noisy stabilizer formalism over finite Abelian groups, enabling simulation of noisy stabilizer systems over quantum networks and hybrid quantum processors that combine nodes or
subsystems based on different finite-dimensional physical platforms.

\end{abstract}

\maketitle

\section{Introduction}
\label{Sec.Introduction}

Stabilizer methods make broad classes of quantum circuits classically
tractable by replacing exponentially large state descriptions with
compact algebraic representations. Their standard formulations are
most familiar for qubits~\cite{Gottesman1997} and qudits of uniform
prime-power dimension~\cite{kups50465,10.1063/1.2393152}. The noisy
stabilizer formalism (NSF)~\cite{PhysRevA.107.032424,gqfw-x72s} uses this
structure to account for noise. It represents a noisy state as an ideal
stabilizer state acted on by a sequence of error channels, allowing the
ideal state and the error distributions to be updated separately. We
extend this approach to continuous-variable (CV) systems and to
discrete-variable (DV) registers with arbitrary local dimensions. In
both settings, Weyl operators specify the ideal stabilizers and label
the errors.

In CV systems, Weyl errors displace the quadratures of bosonic modes,
such as those of optical and microwave
fields~\cite{Braunstein2005,PhysRevLett.82.1784}. Optical multiplexing
enables the generation of large entangled states, and homodyne
detection provides efficient quadrature
readout~\cite{Yoshikawa2016,Asavanant2019,Larsen2019}. CV graph states
describe entanglement among modes through weighted graphs and linear
nullifiers~\cite{PhysRevA.76.032321,PhysRevA.79.062318}. They serve as
resources for measurement-based quantum
computation~\cite{PhysRevLett.112.120504}, quantum secret
sharing~\cite{PhysRevA.65.042310,PRXQuantum.2.040339}, quantum
metrology~\cite{PhysRevA.102.052601}, and quantum
cryptography~\cite{PhysRevA.86.052333}. Ideal CV stabilizer circuits can
be simulated efficiently~\cite{PhysRevLett.88.097904,PhysRevLett.89.207903},
and Gaussian states admit compact descriptions through first moments
and covariance matrices, with a graphical calculus for pure
states~\cite{PhysRevA.82.034303,PhysRevA.83.042335}. Discrete or
heavy-tailed displacement errors can produce non-Gaussian mixtures
whose measurement statistics generally depend on the full displacement
distribution, which is not captured by the standard stabilizer formalism.

Our CV extension, NSF$_{\mathbbm{R}}$, propagates these general Weyl error distributions
through Clifford operations and quadrature measurements. To the aim of a graphical formalism, we
prove that two CV graph states are equivalent under local Clifford
operations if and only if their graphs are related by a finite
sequence of the specified graph transformations. This extends the
corresponding characterization for prime-power-dimensional DV graph
states~\cite{bahramgiri2006graph,1-2008}. We obtain Weyl expectation
values directly from the characteristic functions of the error
distributions and illustrate the formalism in a noisy graph-state
network protocol. We also examine the applicability of the ideal
construction at finite squeezing and develop a complementary
finite-energy description based on error-probability tensors.

For mixed-dimensional DV registers, the local dimensions determine
the algebra of the Weyl errors. Such registers arise, for example, in
quantum networks or hybrid processors that couple a two-level
interface to a multilevel memory. A register with local dimensions
$d_1,\ldots,d_n$ has a computational basis indexed by the finite
Abelian group
$
    G=\mathbb{Z}_{d_1}\times\cdots\times\mathbb{Z}_{d_n}.
$
Its Weyl operators are built from shifts indexed by elements of $G$
and phase operators indexed by characters of $G$. This group
structure supports efficient classical simulation of ideal stabilizer
circuits through generalizations of the Gottesman--Knill
theorem~\cite{bermejovega2014classical,moses2024cliffordcircuitsnoncyclicabelian}.
Such systems, which have composite local dimensions and heterogeneous registers, have been studied, e.g., in quantum steering~\cite{PhysRevA.94.012346} and quantum error correction~\cite{PhysRevA.88.022328,yqck-92fb,gonzálezlociga2026mixeddimensionalquantummacwilliamsidentity,dongre2026mixedregisterstabilizercodescodingtheoretic}.

Our mixed-dimensional extension, NSF$_G$, uses this group structure
to propagate Weyl-diagonal noise through Clifford operations and
Pauli measurements. Clifford operations admit direct algebraic
updates of the ideal stabilizer state and the error channels. For
Pauli measurements, the update depends on what the outcome reveals
about the accumulated Weyl error. Conditioning on an informative
outcome can correlate errors from different channels. We identify
three regimes according to the information revealed by the outcome
and the resulting branching requirements. We derive explicit
algorithmic update rules for each regime and illustrate their
application with small mixed-dimensional examples.

The article is organized as follows. Section~\ref{Sec.Background} reviews the standard NSF and the
stabilizer descriptions of CV and mixed-dimensional DV systems.
Section~\ref{sec:graph_man_rules} derives the graphical rules for CV
graph states. Section~\ref{sec: cont_var_nsf} develops
NSF$_{\mathbbm{R}}$, applies it to a noisy network protocol, and
discusses finite squeezing and the finite-energy framework.
Section~\ref{sec:finite_abelian_nsf} develops NSF$_G$ and illustrates
its Clifford and Pauli-measurement updates with a heterogeneous
register. We conclude in Sec.~\ref{sec:conclusion}.

\section{Background}
\label{Sec.Background}
We first introduce the required CV notions, and then review the DV noisy-stabilizer formalism as well as the DV error-probability tensor framework. In the end we introduce the mixed-dimensional DV stabilizer formalism. We review the basics of infinite dimensional quantum information in Appendix~\ref{app:inf_dim_qu_info}.

\subsection{CV Heisenberg-Weyl group}
The standard Pauli group for CV quantum computation on n oscillators is the Heisenberg-Weyl group $\text{HW}(n)$~\citep{PhysRevLett.88.097904}. It consists of a continuous group of phase space displacement operators, and is hence not finitely generated. Instead of infinite group generators we can look at the generating algebra $\text{hw}(n)$, which is spanned by the canonical position and momentum operators $\hat{q}_i, \hat{p}_i$, and the identity operator $\hat{\mathbbm{1}}$, fulfilling $[\hat{q}_i, \hat{p}_j]=i \delta_{ij}\mathbbm{1}$ (setting $\hbar \equiv 1$). The single oscillator Heisenberg-Weyl group, whose algebra is generated by $\hat q, \hat p, \mathbbm{1}$, contains the single oscillator Pauli operators 
\begin{equation}
    X(q):=e^{-i q \hat{p}}, \quad Z(p):= e^{i p \hat{q}},
\end{equation}
with $q,p \in \mathbbm{R}$. They fulfill the commutation relation
\begin{equation}\label{equ:com_rel_pauli}
    X(q)Z(p)=e^{-iqp}Z(p)X(q).
\end{equation}
Pauli operators on multiple oscillators will be denoted as $X(\bm q)=\bigotimes_v X_v(\bm q_v)$ and $ Z(\bm p)=\bigotimes_v Z_v(\bm p_v)$, where $O_v$ is operator $O$ acting on the $v$-th system and acting as identity on the others. Using the Pauli operators from above, we can define the displacement operators
\begin{equation}\label{equ:displacement}
    D(\bm q, \bm p)=e^{-\frac{i}{2} \bm q^{T}\bm p}Z(\bm p) X(\bm q),
\end{equation}
which acts as displacements on the quadrature operators
\begin{equation}
\begin{aligned}
    D(\bm q, \bm p)^\dag \hat{\bm q}D(\bm q, \bm p)&=\hat{\bm q} + \bm q, \\ D(\bm q, \bm p)^\dag \hat{ \bm p}D(\bm q, \bm p)&=\hat{\bm p} + \bm p.
\end{aligned}
\end{equation}

\subsection{CV Clifford group}
The Clifford group $\text{Cl}(n)$ is the normalizer of the Heisenberg-Weyl group $\text{HW}(n)$, i.e., elements of the Clifford group map the Heisenberg-Weyl group to itself under conjugation. The Clifford group, whose corresponding algebra is generated by the algebra of inhomogeneous quadratic polynomials in the canonical operators, is given by the semi-direct product of the Heisenberg-Weyl group and the symplectic group~\citep{PhysRevLett.88.097904}. The group is (multiplicatively) generated by the infinite set of operators given in Table~\ref{tab:Clifford generators} \citep{PhysRevLett.88.097904}. These generators map Pauli operators to Pauli operators under conjugation, as shown in Table~\ref{tab:Clifford commutation relations} \citep{PhysRevLett.88.097904}.

\begin{table}[t]
    \centering
    
    \renewcommand{\arraystretch}{1.35}
    \begin{tabular}{@{}cc@{}}
        \toprule \toprule
        Generator & Definition \\
        \midrule
        $X(q)$
            & $\exp\!\left(-iq\hat p\right)$ 
         \\
$F$
            & $\exp\!\left[\dfrac{i\pi}{4}
                \left(\hat q^{\,2}+\hat p^{\,2}\right)\right]$ 
        \\
 $P(\eta)$
            & $\exp\!\left(\dfrac{i\eta}{2}\hat q^{\,2}\right)$
        \\
         $\operatorname{SUM}_{i \to j}$
            & $\exp\!\left(-i\hat q_i\hat p_j\right)$
        \\
        \bottomrule
        \bottomrule
    \end{tabular}
    \caption{CV Clifford generators. The parameters satisfy
    $q,\eta\in\mathbbm{R}$.}
    \label{tab:Clifford generators}
\end{table}

\begin{table}[t]
    \centering
    \renewcommand{\arraystretch}{1.45}
    \begin{tabular}{@{}c cc@{}}
        \toprule
        \toprule
        Clifford $U$
            & $U X_v(q) U^\dagger$
            & $U Z_v(p) U^\dagger$ \\
        \midrule
        $X_v(a)$
            & $X_v(q)$
            & $\mathrm{e}^{-iap}Z_v(p)$ \\

        $F_v$
            & $Z_v(q)$
            & $X_v(-p)$ \\

        $P_v(\eta)$
            & $\mathrm{e}^{i\eta q^2/2}X_v(q)Z_v(\eta q)$
            & $Z_v(p)$ \\

        \addlinespace
        $\operatorname{SUM}_{i\to j}$
            &
            $\begin{cases}
                X_i(q)X_j(q), & v=i,\\
                X_j(q),      & v=j,
            \end{cases}$
            &
            $\begin{cases}
                Z_i(p),             & v=i,\\
                Z_i(-p)Z_j(p),      & v=j.
            \end{cases}$ \\
        \bottomrule
        \bottomrule
    \end{tabular}
    \caption{Conjugation of CV Pauli operators by the CV Clifford generators,
    $P\mapsto P'=UPU^\dagger$.}
    \label{tab:Clifford commutation relations}
\end{table}

\subsection{CV stabilizer formalism}
A CV stabilizer state $\ket{S}$ is uniquely defined via its stabilizer group
\begin{equation}
S=\{W \in \text{HW}(n) : W  \ket{S}=\ket{S} \},
\end{equation}
which is an Abelian subgroup of the Heisenberg-Weyl group that does not contain any non-trivial multiple of the identity.
The state $\ket{S}$ is the unique (up to phase) simultaneous $+1$ eigenstate of $n$ independent, mutually commuting elements $g_i=\exp(i\phi_i)X(\boldsymbol{a}_i)Z(\boldsymbol{b}_i)$ of the Heisenberg-Weyl group~\cite{PhysRevA.80.052333}:
\begin{equation}
    S=\langle\{\exp(i r\phi_i) X(r\boldsymbol{a}_j)Z(r\boldsymbol{b}_j) : r \in \mathbbm{R}\}_{j=1}^n \rangle.
\end{equation}
Hence, via specifying $n$ vectors $\bm v_i=(\phi_i,\bm a_i, \bm b_i)\in \mathbbm{R}^{2n+1}$ we uniquely determine a stabilizer state. Therefore, we have an efficient description of CV stabilizer states in terms of the generators. 
\subsection{CV graph states}
\begin{figure}
    \centering
\includegraphics[width=1\linewidth]{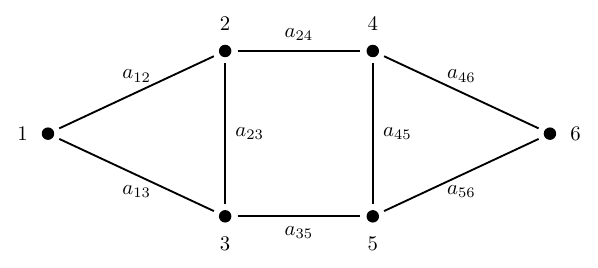}
    \caption{Illustration of a weighted graph, where dots represent vertices labeled by integers $j$, lines between them represent edges, and variables $a_{ij}=A_{(i,j)}$ on the edges represent real-valued edge weights.}
    \label{fig:1}
\end{figure}

(Weighted) CV graph states are states which are uniquely specified by a weighted graph $G=(V,E,A)$, where $V$ is the set of vertices, $E$ the set of edges, and $A$ denotes the adjacency matrix, such that $ A_{(i,j)}\equiv a_{ij} \in \mathbbm{R}$, and denotes the set of weights of the edges. 
An example of such a graph is given in Fig~\ref{fig:1}. 

Graph states associated with a certain graph $G$ are a subclass of stabilizer states~\citep{PhysRevA.80.052333} that fulfill the following eigenvalue equations
\begin{equation} \label{equ:graph_stab}
X_v(r)Z(rA_v)\ket{G}=\ket{G}, \ \forall v \in V, \forall r \in \mathbbm{R},
\end{equation}
where $A_v$ denotes the $v$-th row of the adjacency matrix. Every stabilizer state can be brought to a graph state by means of local Clifford operations~\citep{PhysRevA.80.052333}. Hence, graph states serve as a canonical normal form of all stabilizer states, which allow for an intuitive visual representation of the entanglement properties. From the stabilizer equations in Eq.~\eqref{equ:graph_stab} and the commutation relations given in Tab~\ref{tab:Clifford commutation relations}, one observes that one can canonically generate such a graph state by first initializing in the quadrature $\hat p$ ground state $\ket{0}_{\hat p}^{\otimes n}$ and then applying controlled Pauli $Z(A_{(i,j)})$ gates $C_Z(A_{(i,j)})$, with $A_{(i,j)}$ corresponding to the graph edge weights.   

Equivalently to the infinite set of stabilizer equations, we can define graph states with respect to a finite number of so-called nullifier equations~\citep{PhysRevA.79.062318,PhysRevA.76.010302}
\begin{equation} \label{equ:real_nullifier_equ}
    \left(\hat{p}-A\hat{q}\right)\ket{G}=0. 
\end{equation}
This system of $n$ equations similarly uniquely specifies the corresponding graph state.  
Ideal CV graph states, are infinite squeezed states, and hence correspond to nonphysical states. Physical approximate CV graph states, can be represented by pure Gaussian states~\citep{PhysRevA.83.042335}, which are discussed in Appendix~\ref{app:gaussian_states}.

\subsection{CV noise model}

Here we consider Pauli (displacement) diagonal noise. A Pauli channel $\mathcal{E}$ acting on a state $\rho$ is defined as
\begin{equation} \label{equ:noise_channel_definition}
    \mathcal{E} (\rho) = \int \,d\bm q\,d \bm p \lambda(\bm q,\bm p) X(\bm q) Z(\bm p) \rho (X(\bm q) Z(\bm p))^\dag,
\end{equation}
where $\int \,d\bm q\,d \bm p \lambda(\bm q,\bm p)=1$ and $\lambda(\bm q,\bm p) \geq 0$. Such noise can e.g. arise from linear coupling to a classical fluctuating force. Each force realization induces a displacement in phase space, and averaging over realizations yields a statistical mixture of displacements~\cite{PhysRevA.91.022113}. Prominent examples are Gaussian noise channels, which can stem from any Gaussian stationary process~~\cite{PhysRevA.91.022113}, for which the probability distribution $\lambda$ is a multivariate Gaussian. Importantly, however, our framework is not restricted to Gaussian noise. It allows arbitrary probability distributions $\lambda$ and therefore encompasses general classical displacement-noise channels~\cite{PhysRevLett.133.230604,Huber_2018}. This includes, for example, $\alpha$-stable noise channels~\cite{Wilde_2009}, such as Cauchy-distributed noise, as well as arbitrary discrete probability distributions. The generalized central limit theorem motivates $\alpha$-stable distributions as models of displacement noise. Normalized sums of independent, identically distributed fluctuations with appropriate power-law tails can converge to an $\alpha$-stable law~\cite{Wilde_2009}. Discrete probability distributions can originate from phase space kicks or jitter, attributable to imperfect generation or transmission through a noisy channel~\citep{PhysRevLett.96.253601}. Restricting $\lambda$ to Gaussian distributions would instead limit the description to mixed Gaussian states, which can already be efficiently tracked using the generalized continuous-variable Gottesman-Knill theorem~\citep{PhysRevLett.89.207903,PhysRevLett.88.097904}.

Moreover, any CV noise channel can be (approximately) mapped to a Pauli-diagonal channel by (finite-energy) Pauli twirling~\cite{PhysRevA.103.022404,Temel2025}.

\subsection{DV noisy stabilizer formalism}
The noisy stabilizer formalism was introduced for qubits in Ref.~\cite{PhysRevA.107.032424} and later generalized to qudits in Ref.~\cite{gqfw-x72s}. It provides an efficient method to fully describe and analyze Pauli-diagonal noise acting on graph states manipulated by Clifford operations and Pauli measurements. Its efficiency relies on the independent treatment and update of graph states and noise channels. This is achieved by retaining the normal form \begin{equation}
\rho=\mathcal{E}_1\cdots\mathcal{E}_n(\ketbra{G}),
\end{equation} 
via updating the noise channels $\mathcal{E}_i$ and the graph state $\ket{G}$ by specified update rules.

These update rules follow from the commutation relations between Pauli noise operators and manipulation operators. For a manipulation $O$, the noise operator $N$ is updated by Clifford conjugation or, for Pauli measurements, by inserting suitable stabilizers. The updated operator $\tilde{N}$ satisfies $ON |G\rangle=\tilde{N}O|G\rangle$ on the reference graph state $|G\rangle$. The manipulation operator can then be applied directly to the graph state, whose evolution is efficiently described by the generalized Gottesman--Knill theorem \cite{2-2013,osti_319738,PhysRevA.70.052328,van2010classical}. The noise channels are updated independently using the corresponding update rules.

\subsection{DV error probability tensor}
The error probability tensor framework introduced in Ref.~\cite{PhysRevA.98.052316} is an analytical method for tracking qudit Pauli noise channels under Clifford operations and Pauli measurements.

Its central idea is to combine all error channels into a single map. The discrete probability distribution specifying which Pauli noise operators are applied is called the \textit{error probability tensor}. Additional error channels, Clifford operations, and Pauli measurements are incorporated through corresponding update rules for this tensor.

\subsection{Mixed-dimensional stabilizer formalism}
\label{subsec:finite_abelian_stabilizer_formalism}

The stabilizer formalism for heterogeneous finite-dimensional systems is most
naturally formulated in terms of finite Abelian groups. This formulation
contains the usual qubit and qudit stabilizer theories as special cases, but it
does not rely on a finite-field structure and therefore also applies to
composite and mixed local dimensions. In the following, we summarize the
formalism following
Ref.~\cite{bermejovega2014classical}.

\subsubsection{Finite-Abelian phase space.}
Let
\begin{equation}
    G
    =
    \mathbb Z_{d_1}\times\cdots\times\mathbb Z_{d_n},
    \qquad
    \mathfrak g
    :=
    \lvert G\rvert
    =
    \prod_{i=1}^{n}d_i,
\end{equation}
and associate with $G$ the Hilbert space
\begin{equation}
    \mathcal H_G
    =
    \operatorname{span}
    \{\lvert g\rangle:g\in G\}
    \cong
    \bigotimes_{i=1}^{n}\mathbb C^{d_i}.
\end{equation}
The canonical characters of $G$ are
\begin{equation}
    \chi_g(h)
    :=
    \exp\!\left(
        2\pi i
        \sum_{i=1}^{n}\frac{g_i h_i}{d_i}
    \right),
    \qquad
    g,h\in G.
    \label{equ:abelian_character}
\end{equation}
They identify $G$ with its dual group $\widehat G$.

The shift and phase operators are defined by
\begin{align}
    X(h)\lvert g\rangle
    &=
    \lvert g+h\rangle,
    \\
    Z(g)\lvert h\rangle
    &=
    \chi_g(h)\lvert h\rangle.
\end{align}
Choosing $\gamma=\exp(i\pi/\mathfrak g)$, a Pauli operator over $G$ is written
as
\begin{equation}
    \sigma(a,g,h)
    :=
    \gamma^a Z(g)X(h),
    \qquad
    a\in\mathbb Z_{2\mathfrak g},
    \quad
    g,h\in G.
    \label{equ:abelian_pauli_label}
\end{equation}
The triple $(a,g,h)$ is its Pauli label. Although $\sigma(a,g,h)$ acts on a
$\mathfrak g$-dimensional space, its label requires only
$O(\log\mathfrak g)$ bits. Products, powers, inverses, and commutators of
Paulis can therefore be evaluated using arithmetic on their labels. In
particular,
\begin{equation}
    Z(g)X(h)
    =
    \chi_g(h)X(h)Z(g),
\end{equation}
and two Paulis with phase-space labels $(g,h)$ and $(g',h')$ commute if and
only if
\begin{equation}
    \chi_g(h')
    =
    \chi_{g'}(h).
    \label{equ:abelian_pauli_commutation}
\end{equation}

\subsubsection{Stabilizer groups and codes.}
A subgroup $\mathcal S\leq\mathcal P_G$ is a stabilizer group if its common
$+1$ eigenspace
\begin{equation}
    \mathcal V_{\mathcal S}
    :=
    \{\lvert\psi\rangle:
    S\lvert\psi\rangle=\lvert\psi\rangle
    \text{ for every }S\in\mathcal S\}
    \label{equ:abelian_stabilizer_code}
\end{equation}
is nonzero. Every stabilizer group is Abelian and contains no nontrivial scalar
multiple of the identity. Conversely, for Pauli subgroups these two conditions
ensure that the group average
\begin{equation}
    \Pi_{\mathcal S}
    =
    \frac{1}{\lvert\mathcal S\rvert}
    \sum_{S\in\mathcal S}S
    \label{equ:abelian_code_projector}
\end{equation}
is a nonzero projector onto $\mathcal V_{\mathcal S}$. Since every nonscalar
Pauli has vanishing trace,
\begin{equation}
    \dim\mathcal V_{\mathcal S}
    =
    \operatorname{tr}\Pi_{\mathcal S}
    =
    \frac{\mathfrak g}{\lvert\mathcal S\rvert}.
    \label{equ:abelian_code_dimension_group_size}
\end{equation}
The code is a stabilizer state precisely when
$\lvert\mathcal S\rvert=\mathfrak g$. We uniquely define the stabilizer group by specifying $\textrm{polylog}(\mathfrak g)$ group generators. Unlike in the uniform prime-power dimensional case, a
minimal generating set need not contain exactly one generator per subsystem. 
Note, if the local dimensions are coprime then they cannot share entanglement. Consider a two-qudit stabilizer state, where the two subsystems have coprime dimensions
$d_A$ and $d_B$. Take any
stabilizer $g\propto g_A\otimes g_B$ supported on $A\cup B$.
The power $g^{d_B}$ acts trivially on $B$ up to a phase.
Since $d_B$ is invertible modulo $d_A$, further powering recovers
$g_A\otimes I_B$ up to a phase. The $B$ factor can be isolated similarly.
Thus, the stabilizer group is generated by
local stabilizers, implying separability. The same argument establishes full separability for $n$ constituents with pairwise coprime dimensions.

\subsubsection{Clifford gates.}
As in the CV setting, Clifford gates are unitaries that map the Pauli group onto itself under conjugation. Every Clifford gate can be decomposed into
$\operatorname{poly}(\log \mathfrak g)$ normalizer gates~\cite{moses2024cliffordcircuitsnoncyclicabelian}, summarized in Table~\ref{tab:normalizer-gates}.

\begin{table}[t]
    \centering
    \renewcommand{\arraystretch}{1.6}
    \setlength{\tabcolsep}{5pt}
    \begin{tabular}{c c}
        \hline
        \hline
        Gate
        & Action on basis states
       
        \\
        \hline
        \(F_i\)
        &
        \(\displaystyle
        \ket{g}
        \mapsto
        \frac{1}{\sqrt{d_i}}
        \sum_{x\in\mathbbm Z_{d_i}}
        \omega_i^{g(i)x}
        \ket{g_1,\ldots,x,\ldots,g_m}
        \)
        
        \\
        
        \(U_\alpha\)
        &
        \(\displaystyle
        \ket{g}\mapsto\ket{\alpha(g)}
        \)
        \\
        
        \(D_\xi\)
        &
        \(\displaystyle
        \ket{g}\mapsto\xi(g)\ket{g}
        \)
        \\
        \hline
        \hline
    \end{tabular}
    \caption{
        Elementary unitary normalizer gates over the finite Abelian group
        \(G\).
        Here
        \(\omega_i=\exp(2\pi\mathrm{i}/d_i)\), \(\alpha\in\operatorname{Aut}(G)\),
        and \(\xi:G\to U(1)\) is quadratic, i.e., it exist a bilinear $ B_\xi$ fulfilling
        \(\xi(g+h)=\xi(g)\xi(h)B_\xi(g,h)\).
    }
    \label{tab:normalizer-gates}
\end{table}

Each elementary normalizer gate has a description of size polynomial in $\log\mathfrak g$. Every normalizer gate acts on
Pauli labels as
\begin{equation}
    U\sigma(a,g,h)U^\dagger
    =
    \sigma\!\left(
        a+q_U(g,h),
        A_U(g,h)
    \right),
    \label{equ:abelian_normalizer_label_action}
\end{equation}
where $A_U$ is an efficiently computable automorphism of $G\times G$ and $q_U$ is an efficiently computable phase
correction. It follows that a stabilizer generating set 
$\{S_1,\ldots,S_r\}$ is updated simply as
\begin{equation}
    \mathcal S
    \longmapsto
    U\mathcal S U^\dagger
    =
    \langle US_1U^\dagger,\ldots,US_rU^\dagger\rangle.
    \label{equ:abelian_stabilizer_unitary_update}
\end{equation}
The number of generators does not increase, and every updated label is
obtained in time polynomial in $\log\mathfrak g$. Note, that Clifford gates can only induce entanglement if the subsystems are not coprime~\citep{dongre2026mixedregisterstabilizercodescodingtheoretic}.

\subsubsection{Pauli measurements.}
Let $P$ be the Pauli observable of a given Pauli measurement and define the commutation-phase homomorphism
\begin{equation}
    PS
    =
    \omega_P(S)SP,
    \qquad
    \omega_P:\mathcal S\longrightarrow U(1).
\end{equation}
Its kernel is the centralizer of $P$ inside the stabilizer,
\begin{equation}
    \ker\omega_P
    =
    C_{\mathcal S}(P),
\end{equation}
while its image $K_P:=\omega_P(\mathcal S)$ determines the ideal measurement
statistics. The possible outcome labels form a coset
$\lambda_0K_P$ and are uniformly distributed on that coset. More details on the above statements are given in Appendix~\ref{app:details_on_pauli_meas}.

Conditioned on outcome labeled by $\lambda$, the updated stabilizer group is
\begin{equation}
    \mathcal S_\lambda
    =
    \left\langle
        \lambda^{-1}P,
        C_{\mathcal S}(P)
    \right\rangle.
    \label{equ:abelian_measurement_stabilizer_update}
\end{equation}
Conceptually, all old stabilizers incompatible with the measured eigenspace are
removed, their commuting combinations are retained, and the measured Pauli is
inserted with the observed eigenvalue. Algorithmically, the generators of the centralizer can be computed polynomial time in $\log\mathfrak g$.

\subsection{DV noise model}
\label{subsec:finite_abelian_noise_model}
For the mixed-dimensional registers, analogous to the CV case, we consider Weyl-diagonal noise channels~\citep{PhysRevA.109.032607}. A Weyl-diagonal noise channel $\mathcal{E}$ acting on a state $\rho$ is defined as
\begin{equation} \label{equ:noise_channel_definition}
    \mathcal{E} (\rho) = \sum_{g,h \in G} \lambda(g,h) X(g) Z(h) \rho (X(g) Z(h))^\dag,
\end{equation}
where $\sum_{g,h \in G} \lambda(g,h)=1$ and $\lambda(h,g) \geq 0$. Any finite-dimensional noise channel can be mapped to a Weyl-diagonal channel by the means of Pauli twirling~\citep{PhysRevA.72.052326}.

\section{Graph manipulation rules of CV graph states}\label{sec:graph_man_rules}
Here we demonstrate the graphical rules for quadrature measurement operations, as well as (local) Clifford operations mapping CV graph states to CV graph states. In particular, we establish a new result for the CV graph state setting: the graphical rules for local Clifford operations completely characterize local Clifford equivalence. We show that any two CV graph states are local Clifford equivalent, i.e., related by a sequence of local Clifford operations, iff they are related by a finite sequence of certain graph manipulation operations.

\subsection{Clifford operations}
Here, we discuss the graphical transformation rules of Clifford gates, which map graph states to graph states. 

As shown in Appendix~\ref{app:LC_equ}, the action of local Clifford operations that map graph states to graph states can be captured by two types of graph transformations, analogous to those for qudit graph states~\cite{bahramgiri2006graph}.\footnote{This result applies only to qudits of prime-power dimension. For composite dimensions, a characterization of local Clifford equivalence in terms of graphical rules is, to our knowledge, not yet known.}

The first graph manipulation operation, as already considered in Ref.~\citep{PhysRevA.82.034303}, is called the local complementation, and is associated to the local complementation operator
\begin{equation}
    L_a(\delta)=P_{X_a}(\sm \delta)P(A_a^2 \delta),
\end{equation}
where $P_{X_a}(\eta)=F P(\eta) F^{\sm 1}$. $P_{X_a}(\eta)$ conjugates Weyl operators as follows:
\begin{equation}
    \begin{aligned}
        P_{X_a}(\eta) : \ &X(q) \mapsto X(q), \\
        &Z(p) \mapsto e^{-i p^2 \eta/2} X(\sm p \eta) Z(p).
    \end{aligned}
\end{equation}
Utilizing the conjugation properties of the local complementation operator, one can show that
the action of a local complementation on a CV graph state is purely described in graph theoretical terms~\cite{PhysRevA.82.034303}. The updated graph adjacency matrix after a local complementation on vertex $a$ by weighting factor $\delta$, denoted as $G'=G*_\delta a$, is given by $A_{(i,j)}'= A_{(i,j)}-\delta A_{(a,i)} A_{(a,j)}$~\footnote{Note that this update rule is algebraically equivalent to the qudit local complementation rule up to an irrelevant conventional sign~\cite{bahramgiri2006graph}.}. At the graph level, local complementation is generally not defined for finitely squeezed graph states but is approximately valid for strongly squeezed states~\citep{ciliberto2026graphicalrigiditycontinuousvariable}.

\begin{figure}
    \centering
    \includegraphics[width=1\linewidth]{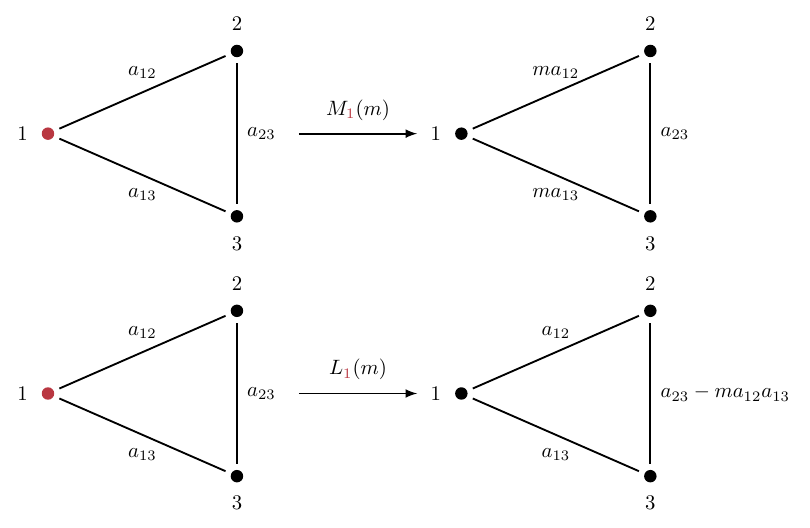}
    \caption{Illustration of local multiplication (above) and local complementation (below) on a graph state. The left node where the local operations are applied is colored in red.}
    \label{fig:3}
\end{figure}

The second graph-manipulation operation, which we call the local multiplication operation in analogy with the qudit case~\cite{bahramgiri2006graph}, is composed of standard local Clifford operations: a squeezing operation and the Fourier gate. We define the local multiplication gate as
\begin{equation}
M(x)= F^{2 \delta_{0,q}} S(r),
\end{equation}
with $x=(-1)^{1+\delta_{0,q}}e^{\sm r}$. The squeezing operator $S(r)$ maps the Weyl operators $X(q)$ and $Z(p)$ to $X(e^{r}q)$ and $Z(e^{\sm r}p)$, respectively. Its action on a CV graph state transforms the adjacency matrix according to $A'_{aj}=e^{\sm r}A_{aj}$. In addition, applying $F_a^2$ changes the sign of the corresponding row and column, such that $A_a'=-A_a$. Overall, the action of the local multiplication gate $M_v(x)$, denoted by $G\circ_x v$, is given by $A_a'=xA_a$. We show an example of those two graph manipulation operations in Fig.~\ref{fig:3}.

Moreover, we note that the application of the non-local Clifford generator ${C_Z}_{vw}(x)$ corresponds to the addition of the weight $x$ to the edge connecting vertices $v$ and $w$.

\subsection{Quadrature measurements} \label{subsec:quad_meas_graph_rules}
Here, we describe the graphical transformation of quadrature measurements on CV graph states. The action of a measurement of $\hat q_a$ with outcome $x_a$ is given by $\ket{G'}=Z(x_aA_a)\ket{G\setminus \{a\}}$, where $G\setminus \{a\}$ describes the graph obtained by removing vertex $a$ and all incident edges. To map graph states directly to graph states, we define the corrected measurement map $\mathcal{L}_{\hat q_a,x_a}:=Z(\sm x_aA_a) M(\hat q_a,x_a)$, where $M(\hat q_a,x_a)=\bra{x_a}_{\hat q_a}$ is the measurement operator for outcome $x_a$. Measurements of other quadratures can then be obtained using the local Clifford operations described above.

In particular, measurements of $\hat{q}+\delta\hat{p}$ are obtained by conjugating the $\hat q$ projector with $L_a(\theta)$, where $\tan(\theta)=\delta$ \citep{PhysRevA.82.034303}. A measurement of $\hat p$ is obtained by conjugating the $\hat q$ projector first with $L_a(1)$ and then with $L_b(\sm A_{(a,b)}^{\sm 2})$ \citep{PhysRevA.82.034303}. More generally, an arbitrary quadrature measurement is obtained by additionally conjugating the $\hat{q}+\delta\hat{p}$ measurement with an appropriate squeezing operation $S_a(r)$ and, if required, the sign-flip operation $(F^2)^x$. This yields the quadrature $(-1)^x e^{\sm r}\hat{q}+(-1)^x e^r\delta\hat{p}$.

\section{Continuous variable noisy stabilizer formalism} \label{sec: cont_var_nsf}
 Here, we introduce the NSF$_\mathbbm{R}$. We first present a graphical formulation that provides an intuitive framework with a fixed set of rules for tracking the error channels and the underlying pure state separately, analogous to the original discrete-variable formulations~\cite{PhysRevA.107.032424,gqfw-x72s}. We then introduce a more abstract, stabilizer-state-based formulation that enables direct calculations without requiring a locally Clifford-equivalent graph-state representative, analogous to Ref.~\cite{aigner2026analyticalcompressedsimulationnoisy} in the DV setting. Finally, we show how the formalism can be used to compute expectation values of observables composed of Heisenberg-Weyl operators.

\subsection{Graphical framework}\label{Sec:CV_NSF_graph}
Here, we introduce the graphical NSF$_\mathbbm{R}$ framework, following the logical structure of the standard NSF as introduced in \cite{PhysRevA.107.032424,gqfw-x72s}.

We consider a collection of Pauli diagonal noise channels $\mathcal{E}_i$, see Eq.~\eqref{equ:noise_channel_definition}, which act on an ideal CV graph state $\ket{G}$ yielding
\begin{equation} \label{equ:NSF_standard_form}
    \rho=\mathcal{E}_1 \cdots \mathcal{E}_N (\ketbra{G}).
\end{equation}
The goal is to stay in the algebraic form, given in Eq.~\eqref{equ:NSF_standard_form}, also under Clifford gates, and measurement operations, which map CV graph states to CV graph states. 

As a key simplification step, we utilize the stabilizer structure of CV graph states. We can write any Pauli diagonal noise channel which acts on a CV graph state, solely in terms of $Z$-type Pauli operators. This can be readily seen by looking at the action of an $X$-type Weyl operator on a graph state $\ket{G}$:
\begin{equation}
\begin{aligned}
    X_k(q) \ket{G}&=X_k(q) X_k(\sm q) Z(\sm A_k q) \ket{G} \\
    &= Z(\sm A_k q) \ket{G}.
\end{aligned}
\end{equation}
As Pauli diagonal channel commute, we can apply this translation to each noise channel independently and can therefore transform any series of Pauli diagonal channels, to a series of Pauli diagonal channels only containing $Z$-type noise operators. Hence, hereafter we consider only $Z$-type noise channels. 

As a next step, we are going to develop explicit update rules, how each manipulation operator modifies the $Z$-type noise operators in the error channels. These update rules can be performed independently on each channel, as we will show below.

\subsubsection{Update rules: Clifford gates}
The Clifford update rules are obtained by conjugating each noise channel with the gate Clifford $U$, applying the conjugation relations between $U$ and the Weyl operators, and subsequently reducing the transformed channel to $Z$-type noise:
\begin{equation}
U\rho U^\dag=\tilde{\mathcal{E}}_1 \cdots \tilde{\mathcal{E}}_N (U\ketbra{G}U^\dag).
\end{equation}
The updated channels are given by
\begin{equation}
\begin{aligned}
\tilde{\mathcal{E}}_i(\ketbra{G})
&=\int d \bm p \lambda_i(\bm p) U N(\bm p)U^\dag U \ketbra{G} U^\dag (U N(\bm p)U^\dag)^\dag \\
&=\int d \bm p \lambda_i(\bm p) \tilde{N}(\bm p) \ketbra{G'} \tilde{N}(\bm p)^\dag,
\end{aligned}
\end{equation}
where $N$ and $\tilde{N}$ denote the original and updated noise operators, respectively, and
\begin{equation}
U \ketbra{G} U^\dag=\ketbra{G'}
\end{equation}
is the ideally updated graph state.

Below, we explicitly list the update rules for the Clifford generators that map graph states to graph states.

\paragraph{Local complementation}
The $Z_a$ operator is updated under local complementation to 
\begin{equation}
\begin{aligned}
    L_a(\delta) Z_a(p) \ket{G}&= e^{\sm i p^2 \delta/2} X_a( \delta p) Z_a(p) \ket{G'} \\ &=Z_a(p) Z( \sm A_a \delta p) \ket{G'},
\end{aligned}
\end{equation}
if the noise operator is acting on the same vertex as the local complementation. If they act on different vertices they commute. 
\paragraph{Local multiplication}
The $Z_a$ operator is updated under local multiplication to 
\begin{equation}
    M_a(x)Z_a(p)= Z_a(p x) M_a(x),
\end{equation}
if they act on the same vertex. For different vertices they commute.
\paragraph{Controlled $Z$}
The $Z_a$ operator commutes with the non-local Clifford generator $C_Z$ and hence there is only the trivial update.

\subsubsection{Update rules: Measurement}
For the measurement update rules, we may restrict, without loss of generality, to measurements of the $\hat q$ quadrature, since measurements of other quadratures can be reduced to this case by suitable local Clifford transformations, as detailed in Sec.~\ref{subsec:quad_meas_graph_rules}.

The update rule follows from the fact that the measurement projector commutes with the translated noise channels and can therefore be applied directly to the pure graph state. To map the post-measurement state to a graph state, we subsequently apply a measurement-outcome-dependent Pauli correction. This correction also commutes with the noise channels and may therefore likewise be applied directly to the pure graph state. Since the measured vertex is then disconnected from the remaining graph state, it can be traced out, which removes all noise operators supported on that vertex.

Consequently, under the measurement map $\mathcal{L}_{\hat q_a,x_a}$, the operator $Z_a(p)$ is removed:
\begin{equation}
\mathcal{L}_{\hat q_a, x_a} Z_a(p)=\mathcal{L}_{\hat q_a, x_a},
\end{equation}
up to a global phase. Noise operators acting on vertices other than $a$ commute with the measurement map and remain unchanged.

\subsection{Stabilizer framework}\label{sec:CV_abstract_NSF}

In this subsection, we introduce an abstract stabilizer formulation of the NSF$_\mathbbm{R}$, following the logical structure of the reformulation developed in Ref.~\cite{aigner2026analyticalcompressedsimulationnoisy}. In contrast to the graphical framework, this formulation does not require the pure-state representative to be a graph state. Instead, it applies directly to arbitrary CV stabilizer states and therefore avoids the need to transform the state to a graph-state representative before each manipulation.

We consider a general stabilizer state $\ket{S}$ subject to a sequence of Pauli-diagonal noise channels,
\begin{equation}
\label{equ:nsf_standard_form}
\rho=\mathcal{E}_1\cdots\mathcal{E}_N(\ketbra{S}).
\end{equation}
As in the graphical formulation, the objective is to preserve the algebraic form in Eq.~\eqref{equ:nsf_standard_form} under Clifford operations and quadrature measurements. The pure stabilizer state and the noise channels are therefore updated separately. Rather than providing a closed set of graphical rules for each manipulation, we describe a general algebraic strategy for updating, as in Sec.~\ref{Sec:CV_NSF_graph}, both parts of the representation.

\subsubsection{Clifford update strategy}

Let $U$ be a Clifford operator. Its action on the noisy stabilizer state can be written as
\begin{equation}
U\rho U^\dag
=
\widetilde{\mathcal{E}}_1\cdots
\widetilde{\mathcal{E}}_N
\left(U\ketbra{S}U^\dag\right),
\end{equation}
where the transformed noise channels are defined by
\begin{equation}
\widetilde{\mathcal{E}}_j
=
\mathcal{U}\circ\mathcal{E}_j\circ\mathcal{U}^{-1},
\qquad
\mathcal{U}(\rho)=U\rho U^\dag.
\end{equation}
Since Clifford conjugation maps Weyl operators to Weyl operators, each noise channel remains Pauli diagonal and can be updated independently using the corresponding conjugation relations. The pure-state representative $U\ket{S}$ is updated separately using the standard stabilizer formalism. Consequently, the state retains the standard form of Eq.~\eqref{equ:nsf_standard_form}.

\subsubsection{Measurement update strategy}

For quadrature measurements, it is useful to distinguish between deterministic and nondeterministic measurements.

A quadrature measurement is deterministic if the measured quadrature is contained in the real nullifier space introduced in Eq.~\eqref{equ:real_nullifier_equ}. For the ideal stabilizer state, the measurement outcome is then fixed to zero, and the measurement leaves the pure-state representative unchanged. Such a measurement is therefore not useful for manipulating the ideal stabilizer state. It can, however, reveal information about the noise: a nonzero measurement outcome indicates that the state has been displaced away from the ideal nullifier eigenspace. Deterministic measurements are not included in the standard NSF$_\mathbbm{R}$ update framework and are discussed separately in Sec.~\ref{sec:generalizations}.

A quadrature measurement is nondeterministic if the measured quadrature is not contained in the real nullifier space. Its outcome is then not fixed by the stabilizer constraints. Moreover, the measured quadrature fails to commute with at least one nullifier and, equivalently, the corresponding measurement projector fails to commute with at least one nontrivial stabilizer operator.

The measurement update is based on the freedom to multiply the Weyl operators appearing in a noise channel by stabilizers of $\ket{S}$ without changing their action on the pure-state representative. For each noise channel, one selects a suitable stabilizer operator such that the resulting Weyl noise operator commutes with the measurement projector. Since the Pauli-diagonal noise channels commute with one another, this transformation can be carried out independently for every channel.

After this transformation, all noise channels commute with the measurement projector. The projector can therefore be moved through the noise channels and applied directly to the pure stabilizer state. The post-measurement stabilizer state is then obtained using the standard stabilizer measurement update rules, while the transformed noise channels remain outside the measurement map. In this way, the post-measurement state again yields the standard NSF$_\mathbbm{R}$ form of Eq.~\eqref{equ:nsf_standard_form}.

\subsection{Discretized noise channels}
We now consider an error probability distribution given by a weighted Dirac comb, so that each error channel is a finite Kraus sum of Heisenberg-Weyl operators. This may either be the physical error model itself~\citep{PhysRevLett.96.253601} or a discretization of a continuous displacement channel.

Hence, assume the CV error channels are given as
\begin{equation}
    \mathcal{E}_i(\rho)=\sum_{(\bm q| \bm p)\in E_i\subset \mathbbm{R}^{2n}} p^i_{\bm q, \bm p} X(\bm q)Z(\bm p) \rho \left(X(\bm q)Z(\bm p) \right)^\dag,
\end{equation}
with $|E_i|=m_i$ and $\sum_{\bm v \in E_i} p_{\bm v}^i=1$. The NSF$_\mathbbm{R}$ updates these channels and the ideal state independently. By the generalized Gottesman--Knill theorem~\citep{PhysRevLett.88.097904}, the update complexity is polynomial in both the total number of Kraus terms $M=\sum_i m_i$ and the number of modes $n$.

\subsection{Calculation of expectation values}
As in the discrete case~\cite{aigner2026analyticalcompressedsimulationnoisy}, the Heisenberg action of the noise channels allows expectation values of observables containing polynomially many Heisenberg--Weyl operators to be evaluated analytically. A displacement channel maps a Weyl operator to itself times the characteristic function of the noise distribution:
\begin{equation}
    \begin{aligned}
&\mathcal{E}^\dag(X(\bm r)Z(\bm s)) \\ &=\int \,d\bm q\,d \bm p \lambda(\bm q,\bm p) (X(\bm q) Z(\bm p))^\dag X(\bm r)Z(\bm s) X(\bm q) Z(\bm p)  \\
&=\int \,d\bm q\,d \bm p \lambda(\bm q,\bm p) e^{\sm i(\bm p^T \bm r - \bm q^T \bm s)} X(\bm r)Z(\bm s) \\ 
&\equiv c \times X(\bm r)Z(\bm s),
    \end{aligned}
\end{equation}
where
\begin{equation}
    c(\bm r,\bm s)
    =
    \int d\bm q\,d\bm p\,
    \lambda(\bm q,\bm p)
    e^{ \sm i(\bm p^T\bm r-\bm q^T\bm s)}.
\end{equation}
Hence, the Heisenberg action can be evaluated efficiently whenever the characteristic function, i.e. the Fourier transform of the error-probability distribution, is efficiently computable. Examples include linear combinations of Gaussian distributions, uniform distributions, and the Cauchy distribution. In particular for the discretized case, evaluating the factor for channel $i$ requires only efficient operations on $m_i$ terms. For $N$ channels, the scaling factors multiply. 

This allows us to calculate 
\begin{equation}
    \mathrm{tr}(X(\bm r)Z(\bm s) \mathcal{E}_1 \cdots \mathcal{E}_N \rho )=\prod_{i=1}^N c_i \mathrm{tr}(X(\bm r)Z(\bm s) \rho),
\end{equation}
If there exists a $\phi \in \mathbbm{R}$ such that $e^{i\phi}X(\bm r)Z(\bm s) \in \mathcal{S}$, then $\mathrm{tr}[X(\bm r)Z(\bm s)\rho]=e^{-i\phi}$; otherwise the expectation value vanishes.

Having access to Heisenberg–Weyl expectation values allows one to calculate several quality metrics of the noisy stabilizer state. In particular, entanglement witnesses constructed from Hermitian combinations of displacement operators can be evaluated directly~\citep{Asadian2016}. For continuous-variable graph states, stabilizer expectation values determine the characteristic functions of the nullifier distributions, providing access to noise correlations, finite-resolution nullifier-test probabilities, and Gaussian-regularized overlaps used in graph-state certification~\citep{PhysRevA.111.022413}. Quantities involving polynomially many Weyl terms can be evaluated efficiently whenever the required noise characteristic functions are efficiently computable, whereas overlap and fidelity expressions may additionally require phase-space integration.

\subsection{Application of NSF$_\mathbbm{R}$}
\label{sec:example}

We illustrate the NSF$_\mathbbm{R}$ using a noisy version of a quantum-network
protocol analyzed in Ref.~\cite{centrone2023cost}.\footnote{Reference~\cite{centrone2023cost}
considers the protocol for finitely squeezed pure Gaussian states. Here, we
analyze displacement noise in the infinite-squeezing limit.} The protocol
transfers several graph-state edges into a single effective edge, via suitable quadrature measurements, allowing for the power of parallel
enhancement of entanglement in the noiseless setting. In the noisy
setting, the same measurements transfer displacement errors from the measured
modes to the two output modes and thereby generate correlated noise. The
derivation of the results stated below is given in
Appendix~\ref{app:diamond_protocol_derivation}.

\begin{figure}
    \centering
    \begin{minipage}{0.9\columnwidth}
        \centering
        \includegraphics[width=\linewidth]{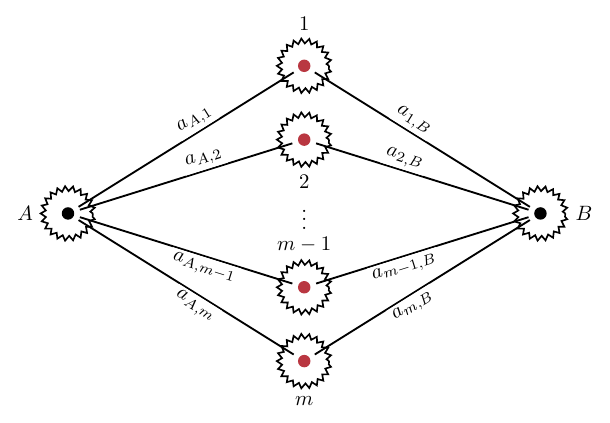}
        \vspace{0.3em}
        {\small (a)}
    \end{minipage}
    \begin{minipage}{0.8\columnwidth}
        \centering
        \includegraphics[width=\linewidth]{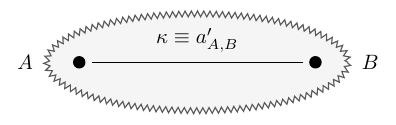}
        \vspace{0.3em}
        {\small (b)}
    \end{minipage}
    \caption{Illustration of the noisy entanglement-transfer protocol.
    \textbf{(a)}~Initial noisy diamond graph state. The jagged contours
    indicate independent noise channels acting on the individual modes, while
    the red vertices mark the measured modes.
    \textbf{(b)}~Resulting two-mode graph state after quadrature measurements
    of the intermediate modes. The common jagged contour represents the
    correlated noise channel acting jointly on the two output modes.}
    \label{fig:diamond_protocol}
\end{figure}

Consider two output modes, $A$ and $B$, and $m$ intermediate modes
$V_{\mathrm{mid}}=\{1,\ldots,m\}$. Each $j$ is connected only to $A$
and $B$, with edge weights
$A_{(A,j)}=a_{A,j} \equiv a_j$ and
    $A_{(j,B)}=a_{j,B} \equiv b_j$. There are no edges between intermediate modes and initially no direct output
edge, $A_{(j,k)}=A_{(A,B)}=0$. The corresponding diamond graph is shown in
Fig.~\ref{fig:diamond_protocol}(a).

We assume independent $Z$-type displacement channels on all modes. The noisy
input state is
\begin{equation}
    \rho_{\mathrm{in}}
    =
    \mathcal E_A\mathcal E_B
    \prod_{j=1}^{m}\mathcal E_j
    \bigl(\ketbra{G}\bigr),
    \label{eq:diamond_input_state}
\end{equation}
where
\begin{equation}
    \mathcal E_\mu(\rho)
    =
    \int_{\mathbbm R}d\xi_\mu\,
    \lambda_\mu(\xi_\mu)
    Z_\mu(\xi_\mu)\rho Z_\mu(\xi_\mu)^\dag.
    \label{eq:diamond_noise_channel}
\end{equation}
The distributions $\lambda_\mu$ are arbitrary and need not be Gaussian. For
each $j$, we apply a local complementation $L_{j}(\delta_j)$ followed by a
measurement of $\hat q_{j}$. Equivalently, the two operations implement a
suitable quadrature measurement on $j$, see Fig.~\ref{fig:diamond_protocol}(b) for an illustration of the resulting noisy graph state.

After all intermediate modes have been measured, the ideal output is the
two-mode graph state $\ket{G_\kappa}$ with edge weight
\begin{equation}
    \kappa
    =
    \sm\sum_{j=1}^{m}\delta_j a_jb_j.
    \label{eq:diamond_output_edge}
\end{equation}
For a fixed realization $\bm\xi=(\xi_A,\xi_B,\xi_1,\ldots,\xi_m)$, the
effective output displacement is
\begin{equation}
    N_{\mathrm{out}}(\bm\xi)
    =Z_A(u)Z_B(v),
    \label{eq:diamond_output_displacement}
\end{equation}
where
\begin{equation}
    u=\xi_A\sm\sum_{j=1}^{m}\delta_j a_j\xi_j,
    \qquad
    v=\xi_B\sm\sum_{j=1}^{m}\delta_j b_j\xi_j.
    \label{eq:diamond_output_variables}
\end{equation}
Thus, each measured mode contributes the same random variable $\xi_j$ to both
output displacements and generally correlates them.

The joint output density is
\begin{equation}
\begin{aligned}
    \lambda_{\mathrm{out}}(u,v)
    ={}&
    \int_{\mathbbm R^m}\prod_{j=1}^{m}d\xi_j\,
    \lambda_A\!\left(u+\sum_{j=1}^{m}\delta_j a_j\xi_j\right)
    \\
    &\times
    \lambda_B\!\left(v+\sum_{j=1}^{m}\delta_j b_j\xi_j\right)
    \prod_{j=1}^{m}\lambda_j(\xi_j).
    \label{eq:diamond_output_density}
\end{aligned}
\end{equation}
Consequently,
\begin{equation}
\begin{aligned}
    &\rho_{\mathrm{out}}
    \\ =&
    \int_{\mathbbm R^2}du\,dv\,
    \lambda_{\mathrm{out}}(u,v)Z_A(u)Z_B(v)
    \ketbra{G_\kappa}Z_B(v)^\dag Z_A(u)^\dag.
    \label{eq:diamond_output_state}
\end{aligned}
\end{equation}

Define the input characteristic functions by
\begin{equation}
    \chi_\mu(t)
    =\int_{\mathbbm R}d\xi\,\lambda_\mu(\xi)e^{-it\xi}.
    \label{eq:diamond_input_characteristic}
\end{equation}
The joint output characteristic function factorizes as
\begin{equation}
    \chi_{\mathrm{out}}(s,t)
    =
    \chi_A(s)\chi_B(t)
    \prod_{j=1}^{m}
    \chi_j\!\left(\sm\delta_j(a_js+b_jt)\right).
    \label{eq:diamond_output_characteristic}
\end{equation}
Equations~\eqref{eq:diamond_output_density} and
\eqref{eq:diamond_output_characteristic} are equivalent descriptions of the
generally non-Gaussian correlated output channel.
The ideal output state is stabilized by
\begin{equation}
    K_A(r)=X_A(r)Z_B(\kappa r),
    \qquad
    K_B(r)=X_B(r)Z_A(\kappa r).
    \label{eq:diamond_output_stabilizers}
\end{equation}
For the noisy output state, we obtain the family of expectation values
\begin{equation}
\begin{aligned}
    \expval{K_A(s)K_B(t)}
    ={}&
    \chi_A(s)\chi_B(t)
    \prod_{j=1}^{m}
    \chi_j\!\left(\sm\delta_j(a_js+b_jt)\right).
    \label{eq:diamond_joint_stabilizer}
\end{aligned}
\end{equation}

As an analytically tractable non-Gaussian example, suppose that every input
error is Cauchy distributed with scale parameter $\gamma_\mu$~\cite{Wilde_2009},
\begin{equation}
    \lambda_\mu(\xi)
    =\frac{\gamma_\mu}{\pi(\xi^2+\gamma_\mu^2)},
    \qquad
    \chi_\mu(t)=e^{-\gamma_\mu|t|}.
    \label{eq:diamond_cauchy_model}
\end{equation}
Equation~\eqref{eq:diamond_joint_stabilizer} becomes
\begin{equation}
\begin{aligned}
    \expval{K_A(s)K_B(t)}
    =
    \exp\!\bigg[
        &\sm\gamma_A|s|\sm\gamma_B|t|
        \\
        &\sm\sum_{j=1}^{m}\gamma_j
        \left|\delta_j(a_js+b_jt)\right|
    \bigg].
    \label{eq:diamond_cauchy_stabilizer}
\end{aligned}
\end{equation}
This result is not captured by the covariance matrix formalism, but follows directly from
the NSF$_\mathbbm R$.

\begin{figure}
    \centering
    \includegraphics[width=1\linewidth]{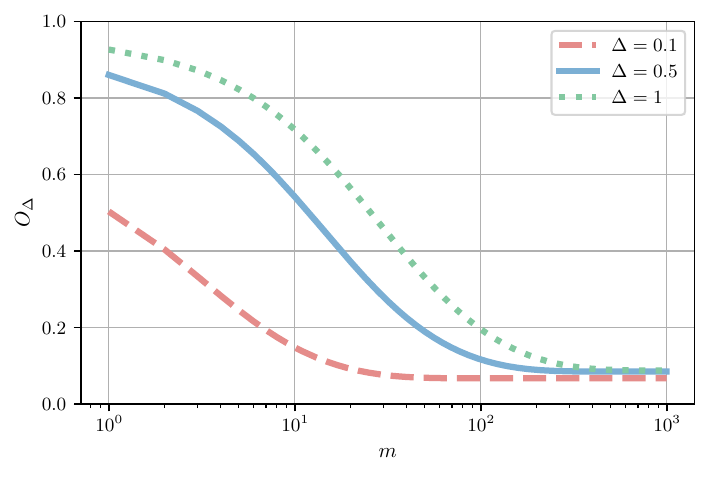}
    \caption{Gaussian-regularized overlap $O_\Delta$ as a function of the number $m$ of identical intermediate paths for $\Delta\in\{0.1,0.5,1\}$. All paths have equal edge weights and local-complementation parameters, $a_j=b_j=1$ and $\delta_j=1$, with identical intermediate-mode Cauchy scale $\gamma_j=0.02$ and output-mode scales $\gamma_A=\gamma_B=0.02$.}
    \label{fig:regularized_overlap}
\end{figure}

Because ideal CV graph states are infinitely squeezed, ordinary fidelity
is not a useful noise diagnostic. Following Ref.~\cite{PhysRevA.111.022413},
we instead use the Gaussian-regularized overlap
\begin{equation}
\begin{aligned}
    O_\Delta(\rho)
    &:=
    \int_{\mathbbm R^2}d^2\bm x\,
    e^{-\lVert\bm x\rVert^2/\Delta^2}
    \langle G_{\bm x}\rvert\rho\lvert G_{\bm x}\rangle,
    \\
    \ket{G_{\bm x}}&:=Z_A(x_A)Z_B(x_B)\ket{G_\kappa}.
    \end{aligned}
    \label{eq:diamond_regularized_overlap}
\end{equation}
The Gaussian envelope regularizes the infinitely squeezed graph state into a physical, finitely squeezed state. The overlap $O_\Delta$ approaches unity when the noisy state is close to this regularized ideal state, while smaller $\Delta$ provides a more faithful comparison with the infinitely squeezed limit. For the Cauchy noise model, the result is
\begin{equation}
\begin{aligned}
    O_\Delta(\rho_{\mathrm{out}})
    ={}&
    \left(\frac{\Delta}{2\sqrt{\pi}}\right)^2
    \int_{\mathbbm R^2}ds\,dt\,
    \exp\!\bigg[
        \sm\frac{\Delta^2}{4}(s^2+t^2)
        \\
        & \sm\gamma_A|s|\sm\gamma_B|t|
        \sm\sum_{j=1}^{m}\gamma_j
        \left|\delta_j(a_js+b_jt)\right|
    \bigg].
    \label{eq:diamond_cauchy_overlap}
\end{aligned}
\end{equation}
In Fig.~\ref{fig:regularized_overlap} we show the regularized overlap for different path numbers $m$, and varying regularization strengths $\Delta$, while fixing the edge weights and Cauchy scale parameters. It can be seen that the regularized overlap decreases with increasing $m$, as well as with decreasing $\Delta$. 

\subsection{Beyond ideal CV stabilizer states}
\label{sec:beyond_ideal_cv}

\subsubsection{Finite-squeezing regime}

The exact NSF$_\mathbbm{R}$ uses real nullifiers and therefore applies directly to ideal,
infinitely squeezed stabilizer states.  A finitely squeezed pure Gaussian
state is instead described by a complex graph matrix
$Z=A+iU$ and satisfies
\begin{equation}
    (\hat{\bm p}-Z\hat{\bm q})\lvert Z\rangle=0.
\end{equation}
Translating an $X_v(s)$ displacement with this nullifier produces the ideal
real displacement $Z(-sA_v)$ together with an imaginary displacement
$Z(-isU_v)$ and a non-unit scalar factor.  Consequently, reordered noise
operators change their weights rather than only acquiring phases, and the
individual Weyl-diagonal channels are not exactly closed under independent NSF$_\mathbbm{R}$
updates. Hence, the NSF$_\mathbbm{R}$ does not apply to finitely squeezed states.

Nevertheless, the ideal NSF$_\mathbbm{R}$ gives the leading perturbative contribution in the strong
squeezing regime. The details are deferred to
Appendix~\ref{app:finite_squeezing}.

\subsubsection{Continuous-variable error probability tensor}
\label{sec:err_prob_framework}

At finite energy, as the NSF$_\mathbbm{R}$ fails, it can become necessary to combine all displacement errors into a single
phase-space distribution,
\begin{equation}
    \mathcal E_\lambda(\rho)
    =
    \int_{\mathbbm R^{2n}}d\bm\xi\,
    \lambda(\bm\xi)W(\bm\xi)\rho W(\bm\xi)^\dagger.
    \label{eq:cv_ept_summary}
\end{equation}
This is the CV analogue of the error probability tensor of
Ref.~\cite{PhysRevA.98.052316}.  A Clifford transformation
$\bm\xi\mapsto A_U\bm\xi$ pushes the density forward as
$\lambda\mapsto\lambda\circ A_U^{-1}$; concatenating independent channels
convolves their densities; discarding modes takes a marginal; and a
$\hat q_k$ measurement marginalizes over the unobservable $p_k$ error while
the $q_k$ displacement shifts the recorded outcome.  These rules remain
meaningful for finitely squeezed input states because they propagate the
classical displacement distribution rather than using stabilizer-equivalent
errors.  The price one pays is that one cannot treat the error channels independently. In particular, the computational complexity of discretized noise channels grows exponentially with the number of composed noise channels because the number of terms in the error probability tensor grows multiplicatively.  Detailed derivations are collected in Appendix~\ref{app:cv_ept}.

\section{Generalizations of NSF$_\mathbbm{R}$}
\label{sec:generalizations}

Here, we discuss extensions of the standard NSF$_\mathbbm{R}$ framework to non-diagonal channels and deterministic quadrature measurements. Analogous extensions were introduced for DV stabilizer circuits in Ref.~\cite{aigner2026analyticalcompressedsimulationnoisy}. Here, we formulate their CV counterparts. Treating non-diagonal channels is
motivated by physically relevant bosonic noise processes, including
photon loss and phase diffusion, which are not generally equivalent to
random displacement noise~\cite{PRXQuantum.3.020334}. Deterministic
quadrature measurements arise, for example, in nullifier-based syndrome
extraction~\cite{PRXQuantum.4.020342} and CV graph-state
verification~\cite{PhysRevA.111.022413}. Their outcomes are fixed on the
ideal reference state but can reveal information about errors in the
noisy setting, motivating their inclusion when analyzing conditional
states and error-detection protocols. These generalizations generally
require tracking a linear combination of NSF$_\mathbbm{R}$ terms and
are therefore efficient only when the resulting expansion and the cost
of updating its terms remain sufficiently small.

\subsubsection{Non-diagonal channels}

A general quantum channel is not necessarily diagonal in the Heisenberg-Weyl basis. Formally, it can be expanded as
\begin{equation}
\mathcal{N}(\rho)
=
\int d\bm{\xi}d\bm{\eta}
c(\bm{\xi},\bm{\eta})
W(\bm{\xi})\rho W(\bm{\eta})^\dag,
\end{equation}
where $c(\bm{\xi},\bm{\eta})$ is the kernel of the channel. Weyl-diagonal channels correspond to kernels supported only on $\bm{\xi}=\bm{\eta}$.

Consider a state in NSF$_\mathbbm{R}$ standard form
\begin{equation}
\rho
=
\mathcal{E}_1\cdots\mathcal{E}_N
\left(\ketbra{S}\right),
\end{equation}
where
\begin{equation}
\mathcal{E}_j(\rho)
=
\int d\bm{\zeta}
\lambda_j(\bm{\zeta})
W(\bm{\zeta})\rho W(\bm{\zeta})^\dag.
\end{equation}
The action of the general channel can be evaluated independently for every pair $(\bm{\xi},\bm{\eta})$:
\begin{equation}
\begin{aligned}
\mathcal{N}(\rho)
=
\int d\bm{\xi}d\bm{\eta}
c(\bm{\xi},\bm{\eta})
\mathcal{E}_1^{\bm{\xi},\bm{\eta}}
\cdots
\mathcal{E}_N^{\bm{\xi},\bm{\eta}}
\Bigl(
W(\bm{\xi})
\ketbra{S}
W(\bm{\eta})^\dag
\Bigr).
\end{aligned}
\end{equation}
Using the Pauli commutation relations, see Eq.~\eqref{equ:com_rel_pauli}, we find
\begin{equation}
W(\bm{\xi})W(\bm{\zeta})
=
e^{-i\bm{\xi}^{T}\Sigma\bm{\zeta}}
W(\bm{\zeta})W(\bm{\xi}),
\end{equation}
and that the updated maps are
\begin{equation}
\begin{aligned}
\mathcal{E}_j^{\bm{\xi},\bm{\eta}}(\rho)
=
\int d\bm{\zeta}
\lambda_j(\bm{\zeta})
e^{-i(\bm{\xi}-\bm{\eta})^{T}\Sigma\bm{\zeta}}
W(\bm{\zeta})\rho W(\bm{\zeta})^\dag.
\end{aligned}
\end{equation}
These maps remain diagonal in the Weyl basis, but their coefficients are generally complex. They therefore need not represent physical channels. Nevertheless, their algebraic propagation under Clifford operations and nondeterministic quadrature measurements is identical to that of physical Weyl-diagonal channels.

Consequently, a non-diagonal channel maps one NSF$_\mathbbm{R}$ term to a linear combination of NSF$_\mathbbm{R}$ terms. For a finite or discretized expansion,
\begin{equation}
\mathcal{N}(\rho)
=
\sum_{k=1}^{K}
c_k
W(\bm{\xi}_k)\rho W(\bm{\eta}_k)^\dag,
\end{equation}
the simulation cost increases by a factor of $K$. The extension therefore remains efficient for a polynomial number of nonzero Weyl-pair terms and a sufficiently small number of non-diagonal channels. For a general continuous kernel, the expansion instead requires an analytical evaluation or a suitable discretization of the corresponding phase-space integrals.

\subsubsection{Deterministic measurements}

A quadrature measurement is deterministic with respect to the reference stabilizer state if the measured observable
\begin{equation}
\hat B=\bm b^{T}\hat{\bm z}
\end{equation}
belongs to its real nullifier space. Hence, the eigenvalue of the projector is zero:
\begin{equation}
\hat B\ket{S}=0.
\end{equation}
In the absence of noise, the measurement outcome is therefore fixed. Displacement noise, however, shifts the eigenvalue and makes the outcome informative about the noise realization.

The projector associated with outcome $x$ can be written formally as \citep{Przhiyalkovskiy_2022,markovich2026nonparametriclearningnongaussianquantum}
\begin{equation}
\Pi_{B,x}
=
\frac{1}{2\pi}
\int_{\mathbbm R}dr
e^{-irx}e^{ir\hat B}.
\end{equation}
Since $e^{ir\hat B}$ belongs to the one-parameter stabilizer subgroup of $\ket{S}$,
\begin{equation}
e^{ir\hat B}\ket{S}
=
\ket{S}.
\end{equation}

The normalized post-measurement state is
\begin{equation}
\rho_x
=
\frac{\Pi_{B,x}\rho\Pi_{B,x}}
{p(x)},
\qquad
p(x)=\tr(\Pi_{B,x}\rho),
\end{equation}
where $p(x)$ denotes the probability density of the outcome. Because the noisy state is a mixture of displaced eigenstates of $\hat B$, the projector commutes with $\rho$, such that
\begin{equation}
\rho_x
=
\frac{\Pi_{B,x}\rho }{p(x)}.
\end{equation}

Expanding the projector gives:
\begin{equation}
\rho_x
=
\frac{1}{2\pi p(x)}
\int_{\mathbbm R}dr
e^{-irx}e^{ir\hat B}\rho.
\end{equation}
Let
\begin{equation}
W(\bm{\zeta})^\dag
\hat B
W(\bm{\zeta})
=
\hat B+\Delta_B(\bm{\zeta}),
\end{equation}
where $\Delta_B(\bm{\zeta})$ is the measurement shift induced by the displacement. Commuting $e^{ir\hat B}$ through the noise channels yields
\begin{equation}
e^{ir\hat B}\rho
=
\widetilde{\mathcal{E}}_1^{(r)}
\cdots
\widetilde{\mathcal{E}}_N^{(r)}
\left(\ketbra{S}\right),
\end{equation}
with
\begin{equation}
\widetilde{\mathcal{E}}_j^{(r)}(\rho)
=
\int d\bm{\zeta}
\lambda_j(\bm{\zeta})
e^{ir\Delta_B(\bm{\zeta})}
W(\bm{\zeta})\rho W(\bm{\zeta})^\dag.
\end{equation}
Hence,
\begin{equation}
\rho_x
=
\frac{1}{2\pi p(x)}
\int_{\mathbbm R}dr
e^{-irx}
\widetilde{\mathcal{E}}_1^{(r)}
\cdots
\widetilde{\mathcal{E}}_N^{(r)}
\left(\ketbra{S}\right)
.
\end{equation}
The maps $\widetilde{\mathcal{E}}_j^{(r)}$ are generally non-physical Weyl-diagonal maps, but they can be propagated using the standard NSF$_\mathbbm{R}$ rules.

Equivalently, the update can be understood as conditioning the displacement distribution on the observed outcome. Thus, unlike a nondeterministic quadrature measurement, a deterministic measurement changes the noise distribution in an outcome-dependent manner. For discretized noise channels, this conditioning can be performed by retaining only error configurations compatible with the measured outcome. For continuous distributions, it corresponds to conditioning the phase-space distribution on the corresponding affine hyperplane. Subsequent Clifford operations and nondeterministic measurements can then be applied independently to the resulting NSF$_\mathbbm{R}$ terms.
\section{Mixed-dimensional noisy stabilizer formalism}
\label{sec:finite_abelian_nsf}

The continuous-variable construction has a discrete-variable counterpart over heterogeneous local dimensions.  We now formulate that realization, deriving the NSF$_G$ updates under Clifford gates and Pauli measurement. The full NSF$_G$ is naturally formulated in the abstract algebraic formulation, similar to Sec.~\ref{sec:CV_abstract_NSF} and \citep{aigner2026analyticalcompressedsimulationnoisy}. A full graphical framework, capturing the evolution of all noisy stabilizer states, analogous to Sec.~\ref{Sec:CV_NSF_graph} and \citep{PhysRevA.107.032424,gqfw-x72s} is not possible in full generality, as not all stabilizer states are Clifford equivalent to graph states \cite{bermejovega2014classical}.

\subsection{Clifford-gate updates in the NSF$_G$}
\label{subsec:abelian_normalizer_nsf_update}

We now combine the finite-Abelian stabilizer representation with the NSF$_G$
standard form. Let
\begin{equation}
    \rho
    =
    \mathcal E_1\cdots\mathcal E_N(\rho_S),
    \qquad
    \rho_S
    =
    \lvert S\rangle\!\langle S\rvert,
    \label{equ:abelian_nsf_standard_form}
\end{equation}
where $\lvert S\rangle$ is a finite-Abelian stabilizer state and
\begin{equation}
    \mathcal E_i(\bullet)
    =
    \sum_{j=1}^{K_i}
    p_j^{(i)}
    N_j^{(i)}\,(\bullet)\,N_j^{(i)\dagger},
    \label{equ:abelian_nsf_noise_channel}
\end{equation}
is a stochastic Weyl channel. As in the qubit NSF, the pure stabilizer
representative and the noise channels are updated independently
\cite{aigner2026analyticalcompressedsimulationnoisy}.

Let $U$ be a Clifford gate and define
$\mathcal U(\bullet)=U\,(\bullet)\,U^\dagger$. Inserting
$\mathbbm{1}=\mathcal U^{-1}\mathcal U$ around every channel gives
\begin{equation}
    \mathcal U(\rho)
    =
    \mathcal E_1^{U}\cdots\mathcal E_N^{U}
    \!\left(
        \rho_{S^U}
    \right),
    \label{equ:abelian_nsf_normalizer_update}
\end{equation}
where
\begin{align}
    \rho_{S^U}
    &:={}
    U\rho_SU^\dagger,
    \
    \mathcal S^U
    :={}
    U\mathcal S U^\dagger,
    \\
    \mathcal E_i^U(\bullet)
    &:={}
    \sum_{j=1}^{K_i}
    p_j^{(i)}
    \bigl(UN_j^{(i)}U^\dagger\bigr)
    \,(\bullet)\,
    \bigl(UN_j^{(i)}U^\dagger\bigr)^\dagger.
    \label{equ:abelian_nsf_conjugated_channel}
\end{align}
Since every Clifford gate maps Paulis to Paulis, each
$\mathcal E_i^U$ is again a stochastic Weyl channel and the number $K_i$ of Weyl terms are unchanged. Thus,
Clifford gates preserve the NSF$_G$ standard form. For completeness, we state the explicit update rules of the elementary generating normalizer gates in the Appendix~\ref{app:update_rules_normalizer_gates}.

\subsection{Pauli measurement update in the NSF$_G$}
\label{subsec:mixed_dimensional_measurements}

Here, we discuss the NSF$_G$ measurement update. We again consider the
NSF$_G$ standard form
\begin{equation}
    \rho
    =
    \mathcal E_1\cdots\mathcal E_N(\rho_S),
    \qquad
    \rho_S
    =
    \lvert S\rangle\!\langle S\rvert.
    \label{equ:mixed_dim_nsf_standard_form}
\end{equation}

The conjugation superoperators of two Weyl operators commute, since their
operator commutator is only a scalar phase. Consequently, the channels in
Eq.~\eqref{equ:mixed_dim_nsf_standard_form} can be freely rearranged when deriving the
measurement update.

\subsubsection{Stabilizer translation criterion.}
For every $S_N\in\mathcal S$, insertion of $S_N$ next to the pure reference
state leaves a noise term invariant,
\begin{equation}
    N\rho_SN^\dagger
    =
    NS_N\rho_SS_N^\dagger N^\dagger.
    \label{equ:mixed_dim_stabilizer_insertion}
\end{equation}
The translated operator $\widetilde N:=NS_N$ commutes with $P$ precisely when
\begin{equation}
    1
    =
    \omega_P(\widetilde N)
    =
    \omega_P(N)\omega_P(S_N).
\end{equation}
Such a stabilizer exists if and only if
\begin{equation}
    \omega_P(N)
    \in
    K_P=\omega_P(\mathcal{S}).
    \label{equ:mixed_dim_translation_condition}
\end{equation}
This is the exact condition under which a Weyl error can be made commuting by
stabilizer insertion. A channel can be updated term by term without splitting
if its commutation-phase support is contained in $K_P$. When $K_P=\Omega_P:=\omega_P(\mathcal{P}_G)$, Eq.~\eqref{equ:mixed_dim_translation_condition} holds for
every Weyl error. This is the direct mixed-dimensional generalization of the
standard NSF update for a non-deterministic qubit measurement: an appropriate
noncommuting stabilizer is inserted into every noncommuting noise term, after
which the projector can be propagated through all noise channels and applied
directly to $\rho_S$.

\subsubsection{Quotient-group branch decomposition.}
If Eq.~\eqref{equ:mixed_dim_translation_condition} is violated, stabilizer
insertion cannot remove the entire commutation phase. The invariant obstruction
is its coset in
\begin{equation}
    \mathfrak B_P
    :=
    \Omega_P/K_P.
    \label{equ:mixed_dim_branch_group}
\end{equation}
Choose a representative $\nu_\alpha\in\Omega_P$ for every
$\alpha\in\mathfrak B_P$. If
$\omega_P(N)\in\nu_\alpha K_P$, one can choose $S_N\in\mathcal S$ such that
\begin{equation}
    \widetilde N
    :=
    NS_N,
    \qquad
    \omega_P(\widetilde N)
    =
    \nu_\alpha.
    \label{equ:mixed_dim_canonical_phase}
\end{equation}
Thus, stabilizer insertion does not necessarily make every term commuting, but
it reduces all terms in the same coset to a common canonical phase.

Each noise channel decomposes into non-normalized branch maps
\begin{equation}
    \widetilde{\mathcal E}_{i,\alpha}(\bullet)
    :=
    \sum_{j:\,[\omega_P(N_j^{(i)})]=\alpha}
    p_j^{(i)}
    \widetilde N_j^{(i)}\,(\bullet)\,
    \widetilde N_j^{(i)\dagger},
    \label{equ:mixed_dim_single_channel_branches}
\end{equation}
where $[\omega]$ denotes the coset of $\omega$ in $\mathfrak B_P$. For several
channels, branch labels combine by multiplication in the quotient group. The
accumulated branch maps are therefore the group convolution
\begin{equation}
    \widetilde{\mathcal E}_{\alpha}
    =
    \sum_{\substack{\alpha_1,\ldots,\alpha_N\\
    \alpha_1\cdots\alpha_N=\alpha}}
    \widetilde{\mathcal E}_{1,\alpha_1}
    \cdots
    \widetilde{\mathcal E}_{N,\alpha_N}.
    \label{equ:mixed_dim_channel_convolution}
\end{equation}
The product of the chosen representatives can differ from $\nu_\alpha$ by an
element of $K_P$. After the convolution, this residual $K_P$ phase is removed
by one further stabilizer translation. Thus, without loss of generality, every
accumulated Kraus operator in $\widetilde{\mathcal E}_\alpha$ has commutation
phase exactly $\nu_\alpha$. We then have
\begin{equation}
    \rho
    =
    \sum_{\alpha\in\mathfrak B_P}
    \widetilde{\mathcal E}_{\alpha}(\rho_S).
    \label{equ:mixed_dim_branch_decomposition}
\end{equation}
The branch weight
\begin{equation}
    w_\alpha
    :=
    \operatorname{tr}
    \!\left[
        \widetilde{\mathcal E}_{\alpha}(\rho_S)
    \right]
\end{equation}
gives the total probability of all accumulated Weyl-error histories in the coset labeled by
$\alpha$. 
\subsubsection{Noisy measurement update.}
Let
\begin{equation}
    \mathcal M_{P,\lambda}(\bullet)
    :=
    \Pi_{P,\lambda}\,(\bullet)\,\Pi_{P,\lambda}
\end{equation}
denote the unnormalized measurement map. The commutation relation implies the
projector update rule
\begin{equation}
    \Pi_{P,\lambda}\widetilde N
    =
    \widetilde N
    \Pi_{P,\nu_\alpha^{-1}\lambda},
\label{equ:mixed_dim_projector_covariance}
\end{equation}
where $\omega_P(\widetilde N)=\nu_\alpha$.
Applying Eq.~\eqref{equ:mixed_dim_projector_covariance} to
Eq.~\eqref{equ:mixed_dim_branch_decomposition} gives
\begin{equation}
    \mathcal M_{P,\lambda}(\rho)
    =
    \sum_{\substack{\alpha\in\mathfrak B_P:\\
    \nu_\alpha^{-1}\lambda\in\Lambda_S}}
    \widetilde{\mathcal E}_{\alpha}
    \!\left(
        \mathcal M_{P,\nu_\alpha^{-1}\lambda}(\rho_S)
    \right).
    \label{equ:mixed_dim_measurement_update}
\end{equation}
The sets $\nu_\alpha\Lambda_S$ are disjoint cosets of $K_P$. Consequently,
every accessible physical outcome $\lambda$ selects a unique noise branch
$\alpha(\lambda)$ and a unique associated ideal outcome
\begin{equation}
    \mu(\lambda)
    :=
    \nu_{\alpha(\lambda)}^{-1}\lambda
    \in
    \Lambda_S.
    \label{equ:mixed_dim_ideal_outcome_from_physical}
\end{equation}
Defining
\begin{equation}
    \rho^S_\mu
    :=
    \lvert K_P\rvert
    \mathcal M_{P,\mu}(\rho_S),
    \qquad
    \widehat{\mathcal E}_\alpha
    :=
    \frac{\widetilde{\mathcal E}_\alpha}{w_\alpha},
\end{equation}
the outcome probability and normalized conditional state are
\begin{align}
    p(\lambda)
    &=
    \frac{w_{\alpha(\lambda)}}{\lvert K_P\rvert},
    \label{equ:mixed_dim_outcome_probability}
    \\
    \rho_\lambda
    &=
    \widehat{\mathcal E}_{\alpha(\lambda)}
    \!\left(
        \rho^S_{\mu(\lambda)}
    \right).
    \label{equ:mixed_dim_conditional_state}
\end{align}
Thus, the measurement outcome contains two pieces of information: the coset
$\alpha(\lambda)$ identifies the accumulated noise phase modulo stabilizer
translations, whereas $\mu(\lambda)$ is the uniformly random ideal stabilizer
outcome.

Each selected branch can again be written in standard NSF$_G$ form. Choose a Pauli operator $R_\alpha$ with
$\omega_P(R_\alpha)=\nu_\alpha$. Every canonical branch operator factors as
\begin{equation}
    \widetilde N
    =
    C_N R_\alpha,
    \qquad
    C_N
    :=
    \widetilde N R_\alpha^{-1},
    \qquad
    [C_N,P]=0.
\end{equation}
The common factor $R_\alpha$ is absorbed into the pure-state representative,
while the residual operators $C_N$ define a channel commuting with the
projector. In particular,
\begin{equation}
    \rho_\lambda
    =
    \widehat{\mathcal C}_\alpha
    \!\left(
        R_\alpha\rho^S_\mu R_\alpha^\dagger
    \right),
    \qquad
    \alpha=\alpha(\lambda),
    \quad
    \mu=\mu(\lambda),
    \label{equ:mixed_dim_branchwise_nsf}
\end{equation}
where every Kraus operator of $\widehat{\mathcal C}_\alpha$ commutes with $P$.
The new pure representative is stabilized by
$R_\alpha\mathcal S_\mu R_\alpha^\dagger$ and has the observed eigenvalue
$\lambda=\nu_\alpha\mu$. Hence, although a single global NSF$_G$ update may fail,
the NSF$_G$ standard form is recovered separately inside every quotient branch.

The number of in-equivalent noise branches is
\begin{equation}
    B_P
    :=
    \lvert\mathfrak B_P\rvert
    =
    \frac{\lvert\Omega_P\rvert}{\lvert K_P\rvert}.
    \label{equ:mixed_dim_branch_number}
\end{equation}
This yields three regimes.
\begin{enumerate}
    \item Fully random measurement: If $K_P=\Omega_P$, then
    $B_P=1$. All Weyl errors can be translated to commuting representatives,
    and the standard NSF measurement update applies without splitting. The
    ideal outcomes range uniformly over the full spectrum generated by
    $\Omega_P$.

    \item Deterministic measurement: If $K_P=\{1\}$, then the pure
    reference state has one ideal eigenvalue $\lambda_0$. No stabilizer has a
    nontrivial commutation phase with $P$, and the outcome directly reveals the
    accumulated error phase. There are $B_P=\lvert\Omega_P\rvert$ phase-error
    branches.

    \item Partially random measurement: If
    $\{1\}\subsetneq K_P\subsetneq\Omega_P$, the ideal outcome is random only
    within $\lambda_0K_P$, whereas noise can shift it between distinct cosets.
    This regime is absent when the commutation-phase group has prime order, but
    it occurs naturally for composite or heterogeneous dimensions.
\end{enumerate}

\subsubsection{Example: a partially random ququart measurement.}
Let $d=4$, and consider
\begin{equation}
    \lvert S\rangle
    =
    \frac{\lvert0\rangle+\lvert2\rangle}{\sqrt2}, \ 
    \mathcal S
    =
    \langle X^2,Z^2\rangle.
\end{equation}
For a measurement of $P=Z$, the full phase group is
$\Omega_Z=\{1,i,-1,-i\}$, while
$K_Z=\omega_Z(\mathcal S)=\{1,-1\}$. The noiseless outcomes are therefore
$\Lambda_S=\{1,-1\}$, each with probability $1/2$, and the quotient has two
branches. An error $X^a$ belongs to the trivial branch when $a$ is even and to
the nontrivial branch when $a$ is odd. Accordingly, even errors preserve the
outcome coset $\{1,-1\}$, whereas odd errors shift it to $\{i,-i\}$. This
example separates the ideal randomness within $K_Z$ from the noise information
carried by the quotient $\Omega_Z/K_Z$.

\subsubsection{Example: illustration of methodology}
\label{sec:nsfg-469-example}

We illustrate the measurement update on an entangled register with local
dimensions $4$, $6$, and $9$, subject to local depolarizing noise. The example
shows how the ideal stabilizer state and the noise channels are updated
separately, and how a partially random measurement selects a noise branch.
The measured system is retained throughout.

Let $G=\mathbbm Z_4\times\mathbbm Z_6\times\mathbbm Z_9$, and label the three
systems by $A$, $B$, and $C$. We choose the ideal reference state $\rho_S$ to
be stabilized by
\begin{equation}
\begin{aligned}
 K_A&=X_AZ_B^3,\\
 K_B&=Z_A^2X_BZ_C^3,\\
 K_C&=Z_B^2X_C,
\end{aligned}
\label{eq:nsfg-469-input-generators}
\end{equation}
with stabilizer group $ S=\langle K_A,K_B,K_C\rangle.$
Identities on the other systems are implicit. The generators commute and
have independent orders $4$, $6$, and $9$, respectively. Hence
$|S|=216=|G|$, so they specify a unique pure state. 

The noisy input is in standard form,
\begin{equation}
 \rho=\mathcal E_A\mathcal E_B\mathcal E_C(\rho_S),
 \qquad \mathcal E_j=\mathcal D_{d_j,p_j},
\label{eq:nsfg-469-noisy-input}
\end{equation}
where
$\mathcal D_{d,p}(\sigma)=(1-p)\sigma+p\,\operatorname{tr}(\sigma)I_d/d$.
For the measured system, write the channel explicitly as
\begin{equation}
\begin{aligned}
 \mathcal E_A(\bullet)
 &=\sum_{r,s=0}^{3}q_{rs}\,N_{rs}(\bullet)N_{rs}^\dagger,\\
 N_{rs}&=Z_A^rX_A^s,\qquad
 q_{rs}=(1-p_A)\delta_{r0}\delta_{s0}+\frac{p_A}{16}.
\end{aligned}
\label{eq:nsfg-469-input-channel}
\end{equation}
We measure $P=X_A$, with corresponding 
eigenvalues $\lambda\in\{1,i,-1,-i\}$.

First consider the ideal stabilizer update. Since $P$ commutes with $K_A$
and $K_C$ and anticommutes with $K_B$, its centralizer inside $S$ is
\begin{equation}
 C_S(P)=\langle K_A,K_B^2,K_C\rangle .
\label{eq:nsfg-469-centralizer}
\end{equation}
Moreover, $K_A^2=X_A^2\in S$. The ideal outcome therefore satisfies
$\mu^2=1$, so $\Lambda_S=\{1,-1\}$, with probability $1/2$ for each
outcome. The stabilizer measurement rule gives
\begin{equation}
\begin{aligned}
 S^\mu&=\langle\mu^{-1}P,C_S(P)\rangle\\
 &=\big\langle\mu^{-1}X_A,\ \mu Z_B^3,\
                  X_B^2Z_C^6,\ Z_B^2X_C\big\rangle .
\end{aligned}
\label{eq:nsfg-469-ideal-update}
\end{equation}
Here we used $K_B^2=X_B^2Z_C^6$ and replaced $K_A$ by
$(\mu^{-1}X_A)^{-1}K_A=\mu Z_B^3$. The resulting generators have
independent orders $4$, $2$, $3$, and $9$, so the ideally updated state
$\rho_S^\mu$ is again pure on the full register.

We next update the channel by stabilizer insertion. For the measured Pauli,
\begin{equation}
 K_P=\{1,-1\},\qquad
 \Omega_P=\{1,i,-1,-i\},\qquad
 \mathcal B_P\cong\mathbb Z_2.
\label{eq:nsfg-469-quotient}
\end{equation}
Thus, two noise branches are required. In particular,
$PN_{rs}=i^{-r}N_{rs}P$: even values of $r$ have commutation phases in
$K_P$, whereas odd values belong to the other coset. To translate the
errors within these cosets, choose
\begin{equation}
 T:=K_B^3=Z_A^2X_B^3\in S.
\label{eq:nsfg-469-insertion-stabilizer}
\end{equation}
Write $r=\alpha+2t$, with $\alpha,t\in\{0,1\}$, and insert $T^t$ into
each noise term. Stabilizer invariance gives
\begin{equation}
 N_{rs}\rho_SN_{rs}^\dagger
 =N_{rs}T^t\rho_S(T^t)^\dagger N_{rs}^\dagger .
\label{eq:nsfg-469-insertion-identity}
\end{equation}
The translated error is
\begin{equation}
 \widetilde N_{rs}:=N_{rs}T^t
 \doteq Z_A^\alpha X_A^sX_B^{3t},
 \qquad r=\alpha+2t,
\label{eq:nsfg-469-translated-error}
\end{equation}
where $\doteq$ denotes equality up to a scalar phase, which cancels in
the channel. For example, the $r=2$ errors become $X_A^sX_B^3$, while
the $r=3$ errors become $Z_AX_A^sX_B^3$. All translated errors in branch
$\alpha$ now have the same commutation phase $\nu_\alpha=i^{-\alpha}$.
Consequently,
\begin{equation}
 \Pi_{P,\lambda}\widetilde N_{rs}
 =\widetilde N_{rs}\Pi_{P,i^\alpha\lambda}.
\label{eq:nsfg-469-projector-update}
\end{equation}
An observed outcome $\lambda$ therefore selects
$\alpha=0$ for $\lambda=\pm1$ and $\alpha=1$ for $\lambda=\pm i$.
The associated ideal outcome is $\mu=i^\alpha\lambda\in\Lambda_S$.

To recover standard form inside the selected branch, factor out the common
Pauli $R_\alpha=Z_A^\alpha$ and absorb it into the pure reference. Define
\begin{equation}
 \rho_{S_\lambda}=R_\alpha\rho_S^\mu R_\alpha^\dagger,
 \qquad \mu=i^\alpha\lambda .
\label{eq:nsfg-469-branch-reference}
\end{equation}
Since $R_\alpha X_AR_\alpha^\dagger=i^\alpha X_A$, its stabilizer group is
\begin{equation}
 S_\lambda=\big\langle
 \lambda^{-1}X_A,\ \mu Z_B^3,\
 X_B^2Z_C^6,\ Z_B^2X_C\big\rangle .
\label{eq:nsfg-469-final-generators}
\end{equation}
In particular, the measured ququart has the observed eigenvalue $\lambda$,
including when this eigenvalue was inaccessible on the original reference.
After extracting $R_\alpha$, the residual noise operators are, up to phase,
$X_A^sX_B^{3t}$ and commute with $P$.

The branch weights follow by summing the original channel coefficients:
\begin{equation}
\begin{aligned}
 w_0&=\sum_s(q_{0s}+q_{2s})=1-\frac{p_A}{2},\\
 w_1&=\sum_s(q_{1s}+q_{3s})=\frac{p_A}{2}.
\end{aligned}
\label{eq:nsfg-469-branch-weights}
\end{equation}
For $w_\alpha>0$, the normalized residual channel is
\begin{equation}
\begin{aligned}
 \mathcal C_\alpha(\bullet)
 ={}&\frac{1}{w_\alpha}\sum_{t=0}^{1}\sum_{s=0}^{3}
 q_{\alpha+2t,s}\\
 &\times X_A^sX_B^{3t}(\bullet)(X_A^sX_B^{3t})^\dagger .
\end{aligned}
\label{eq:nsfg-469-residual-channel}
\end{equation}
One further insertion simplifies this channel. The updated stabilizer
$g_A=\lambda^{-1}X_A\in S_\lambda$ implies
\begin{equation}
 (X_A^sX_B^{3t})g_A^{-s}=\lambda^sX_B^{3t}.
\label{eq:nsfg-469-final-insertion}
\end{equation}
Thus the factors acting on $A$ can be removed from the residual channel,
without discarding the ququart. Summing over $s$ yields the equivalent
updated channel
\begin{equation}
\begin{aligned}
 \mathcal E'_{A,\alpha}(\bullet)
 &=(1-\eta_\alpha)(\bullet)
   +\eta_\alpha X_B^3(\bullet)X_B^{-3},\\
 \eta_0&=\frac{p_A}{4-2p_A},\qquad \eta_1=\frac12.
\end{aligned}
\label{eq:nsfg-469-final-channel}
\end{equation}
The channels on $B$ and $C$
are unchanged: their noise operators commute with the measurement, and
Weyl conjugation channels commute with one another, allowing the
stabilizer translations to be applied independently.

The normalized conditional state is therefore in standard form,
\begin{equation}
 \rho_\lambda=
 \mathcal E'_{A,\alpha}\mathcal E_B\mathcal E_C(\rho_{S_\lambda}),
 \qquad \mu=i^\alpha\lambda,
\label{eq:nsfg-469-final-standard-form}
\end{equation}
with outcome probabilities
\begin{equation}
 p(\lambda)=\frac{w_\alpha}{2}
 =\begin{cases}
 \frac12-\frac{p_A}{4},&\lambda=\pm1,\\[3pt]
 \frac{p_A}{4},&\lambda=\pm i.
 \end{cases}
\label{eq:nsfg-469-outcome-probabilities}
\end{equation}

The example shows explicitly how the observed outcome identifies a noise
coset while retaining uniform ideal randomness within that coset. The ideal
reference is updated by stabilizer-generator arithmetic, and the original
noise on $A$ becomes a conditional channel on $B$ through two stabilizer
insertions.

While, the example concerns small systems, and hence could be explicitly treated via the density matrix formalism, the method is applicable to large systems with only $\textrm{poly}(n)$ computational overhead.

\section{Discussion and outlook}
\label{sec:conclusion}

We developed a noisy stabilizer formalism for infinitely-squeezed CV systems and
heterogeneous finite-dimensional systems.  In both realizations, the noisy
state is tracked by the separate evolution of an ideal stabilizer state and a string of
Weyl-diagonal error channels.

For CV graph states, this architecture yields explicit graphical updates under
Gaussian Clifford operations and quadrature measurements.  Arbitrary
displacement noise can be reduced to $Z$-type noise on the ideal graph-state
representative, and Weyl expectation values follow directly from the
characteristic functions of the propagated distributions.  The network
example shows how local non-Gaussian displacement noise is converted into a
correlated output noise distribution, enabling the calculation of a regularized overlap, characterizing the quality of the effective link. 

For registers with arbitrary local dimensions, the finite-Abelian formulation
replaces the finite-field linear algebra framework for uniform finite-dimensional DV states. It
gives NSF$_G$ update rules for Clifford gates and for completely un-informative Pauli measurements. 

The two NSFs also have their limitations. In finite
systems, the numerical complexity grows exponentially in the number of (partially)-informative Pauli measurements. In CV systems, finite squeezing replaces real stabilizers by complex
nullifiers and obstructs the exact independent-channel translation. The ideal
NSF$_\mathbbm{R}$ nevertheless remains perturbatively accurate in the strong squeezing regime. 

These results provide a basis for simulation of noisy stabilizer circuits over mixed local
dimensions and CV systems. Stabilizer formalisms exist also in discrete infinite dimensions~\cite{bermejovega2015normalizercircuitsgottesmanknilltheorem} and for hybrid CV-DV systems~\cite{chakraborty2026hybridoscillatorquditquantumprocessors}. Hence, an extension of the NSF to those systems might be interesting.

\section*{Acknowledgments}
This research was funded in whole or in part by the Austrian Science Fund (FWF) 10.55776/P36009, 10.55776/P36010, 10.55776/PAT1710825 and 10.55776/COE1. We also acknowledge support by the Austrian Research Promotion Agency
(FFG) under Contract Number 914030 (Next Generation EU). For open access purposes, the author has applied a CC BY public copyright license to any author accepted manuscript version arising from this submission. Finanziert von der Europ\"aischen Union - NextGenerationEU.
 
\section*{AI declaration}
During the preparation of this manuscript, the authors used GPT-6.1 Sol, GPT-6 Astra, GPT-6 Sol, and
GPT-5.6 Sol to assist with language editing, manuscript organization and literature searches. The tool also provided technical assistance through discussion and exploratory checking of selected mathematical arguments, and the development and presentation of examples. The authors formulated the research objectives, supplied and developed the underlying theoretical framework, directed the analysis, and determined the scientific interpretation and conclusions. All retained AI-assisted material, including mathematical arguments and examples was critically reviewed, corrected where necessary, and independently verified by the authors, who take full responsibility for the final manuscript.

\normalem 
\bibliographystyle{apsrev4-1}

\bibliography{ref.bib}

\begin{thebibliography}{58}%
\makeatletter
\providecommand \@ifxundefined [1]{%
 \@ifx{#1\undefined}
}%
\providecommand \@ifnum [1]{%
 \ifnum #1\expandafter \@firstoftwo
 \else \expandafter \@secondoftwo
 \fi
}%
\providecommand \@ifx [1]{%
 \ifx #1\expandafter \@firstoftwo
 \else \expandafter \@secondoftwo
 \fi
}%
\providecommand \natexlab [1]{#1}%
\providecommand \enquote  [1]{``#1''}%
\providecommand \bibnamefont  [1]{#1}%
\providecommand \bibfnamefont [1]{#1}%
\providecommand \citenamefont [1]{#1}%
\providecommand \href@noop [0]{\@secondoftwo}%
\providecommand \href [0]{\begingroup \@sanitize@url \@href}%
\providecommand \@href[1]{\@@startlink{#1}\@@href}%
\providecommand \@@href[1]{\endgroup#1\@@endlink}%
\providecommand \@sanitize@url [0]{\catcode `\\12\catcode `\$12\catcode `\&12\catcode `\#12\catcode `\^12\catcode `\_12\catcode `\%12\relax}%
\providecommand \@@startlink[1]{}%
\providecommand \@@endlink[0]{}%
\providecommand \url  [0]{\begingroup\@sanitize@url \@url }%
\providecommand \@url [1]{\endgroup\@href {#1}{\urlprefix }}%
\providecommand \urlprefix  [0]{URL }%
\providecommand \Eprint [0]{\href }%
\providecommand \doibase [0]{http://dx.doi.org/}%
\providecommand \selectlanguage [0]{\@gobble}%
\providecommand \bibinfo  [0]{\@secondoftwo}%
\providecommand \bibfield  [0]{\@secondoftwo}%
\providecommand \translation [1]{[#1]}%
\providecommand \BibitemOpen [0]{}%
\providecommand \bibitemStop [0]{}%
\providecommand \bibitemNoStop [0]{.\EOS\space}%
\providecommand \EOS [0]{\spacefactor3000\relax}%
\providecommand \BibitemShut  [1]{\csname bibitem#1\endcsname}%
\let\auto@bib@innerbib\@empty
\bibitem [{\citenamefont {Gottesman}(1997)}]{Gottesman1997}%
  \BibitemOpen
  \bibfield  {author} {\bibinfo {author} {\bibfnamefont {D.~E.}\ \bibnamefont {Gottesman}},\ }\emph {\bibinfo {title} {Stabilizer Codes and Quantum Error Correction}},\ \href {\doibase 10.7907/rzr7-dt72} {Ph.D. thesis},\ \bibinfo  {school} {California Institute of Technology} (\bibinfo {year} {1997}),\ \Eprint {http://arxiv.org/abs/quant-ph/9705052} {arXiv:quant-ph/9705052} \BibitemShut {NoStop}%
\bibitem [{\citenamefont {Heinrich}(2021)}]{kups50465}%
  \BibitemOpen
  \bibfield  {author} {\bibinfo {author} {\bibfnamefont {M.}~\bibnamefont {Heinrich}},\ }\emph {\bibinfo {title} {On stabiliser techniques and their application to simulation and certification of quantum devices}},\ \href {http://kups.ub.uni-koeln.de/50465/} {Ph.D. thesis},\ \bibinfo  {school} {Universit{\"a}t zu K{\"o}ln} (\bibinfo {year} {2021})\BibitemShut {NoStop}%
\bibitem [{\citenamefont {Gross}(2006)}]{10.1063/1.2393152}%
  \BibitemOpen
  \bibfield  {author} {\bibinfo {author} {\bibfnamefont {D.}~\bibnamefont {Gross}},\ }\href {\doibase 10.1063/1.2393152} {\bibfield  {journal} {\bibinfo  {journal} {Journal of Mathematical Physics}\ }\textbf {\bibinfo {volume} {47}},\ \bibinfo {pages} {122107} (\bibinfo {year} {2006})}\BibitemShut {NoStop}%
\bibitem [{\citenamefont {Mor-Ruiz}\ and\ \citenamefont {D\"ur}(2023)}]{PhysRevA.107.032424}%
  \BibitemOpen
  \bibfield  {author} {\bibinfo {author} {\bibfnamefont {M.~F.}\ \bibnamefont {Mor-Ruiz}}\ and\ \bibinfo {author} {\bibfnamefont {W.}~\bibnamefont {D\"ur}},\ }\href {\doibase 10.1103/PhysRevA.107.032424} {\bibfield  {journal} {\bibinfo  {journal} {Phys. Rev. A}\ }\textbf {\bibinfo {volume} {107}},\ \bibinfo {pages} {032424} (\bibinfo {year} {2023})}\BibitemShut {NoStop}%
\bibitem [{\citenamefont {Aigner}\ \emph {et~al.}(2025)\citenamefont {Aigner}, \citenamefont {Mor-Ruiz},\ and\ \citenamefont {D\"ur}}]{gqfw-x72s}%
  \BibitemOpen
  \bibfield  {author} {\bibinfo {author} {\bibfnamefont {P.}~\bibnamefont {Aigner}}, \bibinfo {author} {\bibfnamefont {M.~F.}\ \bibnamefont {Mor-Ruiz}}, \ and\ \bibinfo {author} {\bibfnamefont {W.}~\bibnamefont {D\"ur}},\ }\href {\doibase 10.1103/gqfw-x72s} {\bibfield  {journal} {\bibinfo  {journal} {Phys. Rev. A}\ }\textbf {\bibinfo {volume} {112}},\ \bibinfo {pages} {022402} (\bibinfo {year} {2025})}\BibitemShut {NoStop}%
\bibitem [{\citenamefont {Braunstein}\ and\ \citenamefont {van Loock}(2005)}]{Braunstein2005}%
  \BibitemOpen
  \bibfield  {author} {\bibinfo {author} {\bibfnamefont {S.~L.}\ \bibnamefont {Braunstein}}\ and\ \bibinfo {author} {\bibfnamefont {P.}~\bibnamefont {van Loock}},\ }\href {\doibase 10.1103/RevModPhys.77.513} {\bibfield  {journal} {\bibinfo  {journal} {Reviews of Modern Physics}\ }\textbf {\bibinfo {volume} {77}},\ \bibinfo {pages} {513} (\bibinfo {year} {2005})}\BibitemShut {NoStop}%
\bibitem [{\citenamefont {Lloyd}\ and\ \citenamefont {Braunstein}(1999)}]{PhysRevLett.82.1784}%
  \BibitemOpen
  \bibfield  {author} {\bibinfo {author} {\bibfnamefont {S.}~\bibnamefont {Lloyd}}\ and\ \bibinfo {author} {\bibfnamefont {S.~L.}\ \bibnamefont {Braunstein}},\ }\href {\doibase 10.1103/PhysRevLett.82.1784} {\bibfield  {journal} {\bibinfo  {journal} {Physical Review Letters}\ }\textbf {\bibinfo {volume} {82}},\ \bibinfo {pages} {1784} (\bibinfo {year} {1999})}\BibitemShut {NoStop}%
\bibitem [{\citenamefont {Yoshikawa}\ \emph {et~al.}(2016)\citenamefont {Yoshikawa}, \citenamefont {Yokoyama}, \citenamefont {Kaji}, \citenamefont {Sornphiphatphong}, \citenamefont {Shiozawa}, \citenamefont {Makino},\ and\ \citenamefont {Furusawa}}]{Yoshikawa2016}%
  \BibitemOpen
  \bibfield  {author} {\bibinfo {author} {\bibfnamefont {J.-i.}\ \bibnamefont {Yoshikawa}}, \bibinfo {author} {\bibfnamefont {S.}~\bibnamefont {Yokoyama}}, \bibinfo {author} {\bibfnamefont {T.}~\bibnamefont {Kaji}}, \bibinfo {author} {\bibfnamefont {C.}~\bibnamefont {Sornphiphatphong}}, \bibinfo {author} {\bibfnamefont {Y.}~\bibnamefont {Shiozawa}}, \bibinfo {author} {\bibfnamefont {K.}~\bibnamefont {Makino}}, \ and\ \bibinfo {author} {\bibfnamefont {A.}~\bibnamefont {Furusawa}},\ }\href {\doibase 10.1063/1.4962732} {\bibfield  {journal} {\bibinfo  {journal} {APL Photonics}\ }\textbf {\bibinfo {volume} {1}},\ \bibinfo {pages} {060801} (\bibinfo {year} {2016})}\BibitemShut {NoStop}%
\bibitem [{\citenamefont {Asavanant}\ \emph {et~al.}(2019)\citenamefont {Asavanant}, \citenamefont {Shiozawa}, \citenamefont {Yokoyama}, \citenamefont {Charoensombutamon}, \citenamefont {Emura}, \citenamefont {Alexander}, \citenamefont {Takeda}, \citenamefont {Yoshikawa}, \citenamefont {Menicucci}, \citenamefont {Yonezawa},\ and\ \citenamefont {Furusawa}}]{Asavanant2019}%
  \BibitemOpen
  \bibfield  {author} {\bibinfo {author} {\bibfnamefont {W.}~\bibnamefont {Asavanant}}, \bibinfo {author} {\bibfnamefont {Y.}~\bibnamefont {Shiozawa}}, \bibinfo {author} {\bibfnamefont {S.}~\bibnamefont {Yokoyama}}, \bibinfo {author} {\bibfnamefont {B.}~\bibnamefont {Charoensombutamon}}, \bibinfo {author} {\bibfnamefont {H.}~\bibnamefont {Emura}}, \bibinfo {author} {\bibfnamefont {R.~N.}\ \bibnamefont {Alexander}}, \bibinfo {author} {\bibfnamefont {S.}~\bibnamefont {Takeda}}, \bibinfo {author} {\bibfnamefont {J.-i.}\ \bibnamefont {Yoshikawa}}, \bibinfo {author} {\bibfnamefont {N.~C.}\ \bibnamefont {Menicucci}}, \bibinfo {author} {\bibfnamefont {H.}~\bibnamefont {Yonezawa}}, \ and\ \bibinfo {author} {\bibfnamefont {A.}~\bibnamefont {Furusawa}},\ }\href {\doibase 10.1126/science.aay2645} {\bibfield  {journal} {\bibinfo  {journal} {Science}\ }\textbf {\bibinfo {volume} {366}},\ \bibinfo {pages} {373} (\bibinfo {year} {2019})}\BibitemShut {NoStop}%
\bibitem [{\citenamefont {Larsen}\ \emph {et~al.}(2019)\citenamefont {Larsen}, \citenamefont {Guo}, \citenamefont {Breum}, \citenamefont {Neergaard-Nielsen},\ and\ \citenamefont {Andersen}}]{Larsen2019}%
  \BibitemOpen
  \bibfield  {author} {\bibinfo {author} {\bibfnamefont {M.~V.}\ \bibnamefont {Larsen}}, \bibinfo {author} {\bibfnamefont {X.}~\bibnamefont {Guo}}, \bibinfo {author} {\bibfnamefont {C.~R.}\ \bibnamefont {Breum}}, \bibinfo {author} {\bibfnamefont {J.~S.}\ \bibnamefont {Neergaard-Nielsen}}, \ and\ \bibinfo {author} {\bibfnamefont {U.~L.}\ \bibnamefont {Andersen}},\ }\href {\doibase 10.1126/science.aay4354} {\bibfield  {journal} {\bibinfo  {journal} {Science}\ }\textbf {\bibinfo {volume} {366}},\ \bibinfo {pages} {369} (\bibinfo {year} {2019})}\BibitemShut {NoStop}%
\bibitem [{\citenamefont {van Loock}\ \emph {et~al.}(2007)\citenamefont {van Loock}, \citenamefont {Weedbrook},\ and\ \citenamefont {Gu}}]{PhysRevA.76.032321}%
  \BibitemOpen
  \bibfield  {author} {\bibinfo {author} {\bibfnamefont {P.}~\bibnamefont {van Loock}}, \bibinfo {author} {\bibfnamefont {C.}~\bibnamefont {Weedbrook}}, \ and\ \bibinfo {author} {\bibfnamefont {M.}~\bibnamefont {Gu}},\ }\href {\doibase 10.1103/PhysRevA.76.032321} {\bibfield  {journal} {\bibinfo  {journal} {Physical Review A}\ }\textbf {\bibinfo {volume} {76}},\ \bibinfo {pages} {032321} (\bibinfo {year} {2007})}\BibitemShut {NoStop}%
\bibitem [{\citenamefont {Gu}\ \emph {et~al.}(2009)\citenamefont {Gu}, \citenamefont {Weedbrook}, \citenamefont {Menicucci}, \citenamefont {Ralph},\ and\ \citenamefont {van Loock}}]{PhysRevA.79.062318}%
  \BibitemOpen
  \bibfield  {author} {\bibinfo {author} {\bibfnamefont {M.}~\bibnamefont {Gu}}, \bibinfo {author} {\bibfnamefont {C.}~\bibnamefont {Weedbrook}}, \bibinfo {author} {\bibfnamefont {N.~C.}\ \bibnamefont {Menicucci}}, \bibinfo {author} {\bibfnamefont {T.~C.}\ \bibnamefont {Ralph}}, \ and\ \bibinfo {author} {\bibfnamefont {P.}~\bibnamefont {van Loock}},\ }\href {\doibase 10.1103/PhysRevA.79.062318} {\bibfield  {journal} {\bibinfo  {journal} {Phys. Rev. A}\ }\textbf {\bibinfo {volume} {79}},\ \bibinfo {pages} {062318} (\bibinfo {year} {2009})}\BibitemShut {NoStop}%
\bibitem [{\citenamefont {Menicucci}(2014)}]{PhysRevLett.112.120504}%
  \BibitemOpen
  \bibfield  {author} {\bibinfo {author} {\bibfnamefont {N.~C.}\ \bibnamefont {Menicucci}},\ }\href {\doibase 10.1103/PhysRevLett.112.120504} {\bibfield  {journal} {\bibinfo  {journal} {Physical Review Letters}\ }\textbf {\bibinfo {volume} {112}},\ \bibinfo {pages} {120504} (\bibinfo {year} {2014})}\BibitemShut {NoStop}%
\bibitem [{\citenamefont {Tyc}\ and\ \citenamefont {Sanders}(2002)}]{PhysRevA.65.042310}%
  \BibitemOpen
  \bibfield  {author} {\bibinfo {author} {\bibfnamefont {T.}~\bibnamefont {Tyc}}\ and\ \bibinfo {author} {\bibfnamefont {B.~C.}\ \bibnamefont {Sanders}},\ }\href {\doibase 10.1103/PhysRevA.65.042310} {\bibfield  {journal} {\bibinfo  {journal} {Physical Review A}\ }\textbf {\bibinfo {volume} {65}},\ \bibinfo {pages} {042310} (\bibinfo {year} {2002})}\BibitemShut {NoStop}%
\bibitem [{\citenamefont {Walk}\ and\ \citenamefont {Eisert}(2021)}]{PRXQuantum.2.040339}%
  \BibitemOpen
  \bibfield  {author} {\bibinfo {author} {\bibfnamefont {N.}~\bibnamefont {Walk}}\ and\ \bibinfo {author} {\bibfnamefont {J.}~\bibnamefont {Eisert}},\ }\href {\doibase 10.1103/PRXQuantum.2.040339} {\bibfield  {journal} {\bibinfo  {journal} {PRX Quantum}\ }\textbf {\bibinfo {volume} {2}},\ \bibinfo {pages} {040339} (\bibinfo {year} {2021})}\BibitemShut {NoStop}%
\bibitem [{\citenamefont {Wang}\ and\ \citenamefont {Fang}(2020)}]{PhysRevA.102.052601}%
  \BibitemOpen
  \bibfield  {author} {\bibinfo {author} {\bibfnamefont {Y.}~\bibnamefont {Wang}}\ and\ \bibinfo {author} {\bibfnamefont {K.}~\bibnamefont {Fang}},\ }\href {\doibase 10.1103/PhysRevA.102.052601} {\bibfield  {journal} {\bibinfo  {journal} {Phys. Rev. A}\ }\textbf {\bibinfo {volume} {102}},\ \bibinfo {pages} {052601} (\bibinfo {year} {2020})}\BibitemShut {NoStop}%
\bibitem [{\citenamefont {Qian}\ \emph {et~al.}(2012)\citenamefont {Qian}, \citenamefont {Shen}, \citenamefont {He},\ and\ \citenamefont {Zeng}}]{PhysRevA.86.052333}%
  \BibitemOpen
  \bibfield  {author} {\bibinfo {author} {\bibfnamefont {Y.}~\bibnamefont {Qian}}, \bibinfo {author} {\bibfnamefont {Z.}~\bibnamefont {Shen}}, \bibinfo {author} {\bibfnamefont {G.}~\bibnamefont {He}}, \ and\ \bibinfo {author} {\bibfnamefont {G.}~\bibnamefont {Zeng}},\ }\href {\doibase 10.1103/PhysRevA.86.052333} {\bibfield  {journal} {\bibinfo  {journal} {Phys. Rev. A}\ }\textbf {\bibinfo {volume} {86}},\ \bibinfo {pages} {052333} (\bibinfo {year} {2012})}\BibitemShut {NoStop}%
\bibitem [{\citenamefont {Bartlett}\ \emph {et~al.}(2002)\citenamefont {Bartlett}, \citenamefont {Sanders}, \citenamefont {Braunstein},\ and\ \citenamefont {Nemoto}}]{PhysRevLett.88.097904}%
  \BibitemOpen
  \bibfield  {author} {\bibinfo {author} {\bibfnamefont {S.~D.}\ \bibnamefont {Bartlett}}, \bibinfo {author} {\bibfnamefont {B.~C.}\ \bibnamefont {Sanders}}, \bibinfo {author} {\bibfnamefont {S.~L.}\ \bibnamefont {Braunstein}}, \ and\ \bibinfo {author} {\bibfnamefont {K.}~\bibnamefont {Nemoto}},\ }\href {\doibase 10.1103/PhysRevLett.88.097904} {\bibfield  {journal} {\bibinfo  {journal} {Phys. Rev. Lett.}\ }\textbf {\bibinfo {volume} {88}},\ \bibinfo {pages} {097904} (\bibinfo {year} {2002})}\BibitemShut {NoStop}%
\bibitem [{\citenamefont {Bartlett}\ and\ \citenamefont {Sanders}(2002)}]{PhysRevLett.89.207903}%
  \BibitemOpen
  \bibfield  {author} {\bibinfo {author} {\bibfnamefont {S.~D.}\ \bibnamefont {Bartlett}}\ and\ \bibinfo {author} {\bibfnamefont {B.~C.}\ \bibnamefont {Sanders}},\ }\href {\doibase 10.1103/PhysRevLett.89.207903} {\bibfield  {journal} {\bibinfo  {journal} {Phys. Rev. Lett.}\ }\textbf {\bibinfo {volume} {89}},\ \bibinfo {pages} {207903} (\bibinfo {year} {2002})}\BibitemShut {NoStop}%
\bibitem [{\citenamefont {Zhang}(2010)}]{PhysRevA.82.034303}%
  \BibitemOpen
  \bibfield  {author} {\bibinfo {author} {\bibfnamefont {J.}~\bibnamefont {Zhang}},\ }\href {\doibase 10.1103/PhysRevA.82.034303} {\bibfield  {journal} {\bibinfo  {journal} {Phys. Rev. A}\ }\textbf {\bibinfo {volume} {82}},\ \bibinfo {pages} {034303} (\bibinfo {year} {2010})}\BibitemShut {NoStop}%
\bibitem [{\citenamefont {Menicucci}\ \emph {et~al.}(2011)\citenamefont {Menicucci}, \citenamefont {Flammia},\ and\ \citenamefont {van Loock}}]{PhysRevA.83.042335}%
  \BibitemOpen
  \bibfield  {author} {\bibinfo {author} {\bibfnamefont {N.~C.}\ \bibnamefont {Menicucci}}, \bibinfo {author} {\bibfnamefont {S.~T.}\ \bibnamefont {Flammia}}, \ and\ \bibinfo {author} {\bibfnamefont {P.}~\bibnamefont {van Loock}},\ }\href {\doibase 10.1103/PhysRevA.83.042335} {\bibfield  {journal} {\bibinfo  {journal} {Phys. Rev. A}\ }\textbf {\bibinfo {volume} {83}},\ \bibinfo {pages} {042335} (\bibinfo {year} {2011})}\BibitemShut {NoStop}%
\bibitem [{\citenamefont {Bahramgiri}\ and\ \citenamefont {Beigi}(2007)}]{bahramgiri2006graph}%
  \BibitemOpen
  \bibfield  {author} {\bibinfo {author} {\bibfnamefont {M.}~\bibnamefont {Bahramgiri}}\ and\ \bibinfo {author} {\bibfnamefont {S.}~\bibnamefont {Beigi}},\ }\href {https://arxiv.org/abs/quant-ph/0610267} {\enquote {\bibinfo {title} {Graph states under the action of local clifford group in non-binary case},}\ } (\bibinfo {year} {2007}),\ \Eprint {http://arxiv.org/abs/quant-ph/0610267} {arXiv:quant-ph/0610267 [quant-ph]} \BibitemShut {NoStop}%
\bibitem [{\citenamefont {Danielsen}(2009)}]{1-2008}%
  \BibitemOpen
  \bibfield  {author} {\bibinfo {author} {\bibfnamefont {L.~E.}\ \bibnamefont {Danielsen}},\ }\href {\doibase 10.3934/amc.2009.3.329} {\bibfield  {journal} {\bibinfo  {journal} {Adv. Math. Commun.}\ }\textbf {\bibinfo {volume} {3}},\ \bibinfo {pages} {329} (\bibinfo {year} {2009})}\BibitemShut {NoStop}%
\bibitem [{\citenamefont {Bermejo-Vega}\ and\ \citenamefont {Van~den Nest}(2014)}]{bermejovega2014classical}%
  \BibitemOpen
  \bibfield  {author} {\bibinfo {author} {\bibfnamefont {J.}~\bibnamefont {Bermejo-Vega}}\ and\ \bibinfo {author} {\bibfnamefont {M.}~\bibnamefont {Van~den Nest}},\ }\href {\doibase 10.48550/arXiv.1210.3637} {\bibfield  {journal} {\bibinfo  {journal} {Quantum Information \& Computation}\ }\textbf {\bibinfo {volume} {14}},\ \bibinfo {pages} {181} (\bibinfo {year} {2014})},\ \Eprint {http://arxiv.org/abs/1210.3637} {arXiv:1210.3637 [quant-ph]} \BibitemShut {NoStop}%
\bibitem [{\citenamefont {Moses}\ \emph {et~al.}(2024)\citenamefont {Moses}, \citenamefont {Horecki}, \citenamefont {Deka},\ and\ \citenamefont {Tulowiecki}}]{moses2024cliffordcircuitsnoncyclicabelian}%
  \BibitemOpen
  \bibfield  {author} {\bibinfo {author} {\bibfnamefont {M.}~\bibnamefont {Moses}}, \bibinfo {author} {\bibfnamefont {J.}~\bibnamefont {Horecki}}, \bibinfo {author} {\bibfnamefont {K.}~\bibnamefont {Deka}}, \ and\ \bibinfo {author} {\bibfnamefont {J.}~\bibnamefont {Tulowiecki}},\ }\href {https://arxiv.org/abs/2402.13994} {\enquote {\bibinfo {title} {Clifford circuits over non-cyclic abelian groups},}\ } (\bibinfo {year} {2024}),\ \Eprint {http://arxiv.org/abs/2402.13994} {arXiv:2402.13994 [quant-ph]} \BibitemShut {NoStop}%
\bibitem [{\citenamefont {Goyeneche}\ \emph {et~al.}(2016)\citenamefont {Goyeneche}, \citenamefont {Bielawski},\ and\ \citenamefont {\ifmmode~\dot{Z}\else \.{Z}\fi{}yczkowski}}]{PhysRevA.94.012346}%
  \BibitemOpen
  \bibfield  {author} {\bibinfo {author} {\bibfnamefont {D.}~\bibnamefont {Goyeneche}}, \bibinfo {author} {\bibfnamefont {J.}~\bibnamefont {Bielawski}}, \ and\ \bibinfo {author} {\bibfnamefont {K.}~\bibnamefont {\ifmmode~\dot{Z}\else \.{Z}\fi{}yczkowski}},\ }\href {\doibase 10.1103/PhysRevA.94.012346} {\bibfield  {journal} {\bibinfo  {journal} {Phys. Rev. A}\ }\textbf {\bibinfo {volume} {94}},\ \bibinfo {pages} {012346} (\bibinfo {year} {2016})}\BibitemShut {NoStop}%
\bibitem [{\citenamefont {Wang}\ \emph {et~al.}(2013)\citenamefont {Wang}, \citenamefont {Yu}, \citenamefont {Fan},\ and\ \citenamefont {Oh}}]{PhysRevA.88.022328}%
  \BibitemOpen
  \bibfield  {author} {\bibinfo {author} {\bibfnamefont {Z.}~\bibnamefont {Wang}}, \bibinfo {author} {\bibfnamefont {S.}~\bibnamefont {Yu}}, \bibinfo {author} {\bibfnamefont {H.}~\bibnamefont {Fan}}, \ and\ \bibinfo {author} {\bibfnamefont {C.~H.}\ \bibnamefont {Oh}},\ }\href {\doibase 10.1103/PhysRevA.88.022328} {\bibfield  {journal} {\bibinfo  {journal} {Phys. Rev. A}\ }\textbf {\bibinfo {volume} {88}},\ \bibinfo {pages} {022328} (\bibinfo {year} {2013})}\BibitemShut {NoStop}%
\bibitem [{\citenamefont {Ball}\ and\ \citenamefont {Zhang}(2026)}]{yqck-92fb}%
  \BibitemOpen
  \bibfield  {author} {\bibinfo {author} {\bibfnamefont {S.}~\bibnamefont {Ball}}\ and\ \bibinfo {author} {\bibfnamefont {R.}~\bibnamefont {Zhang}},\ }\href {\doibase 10.1103/yqck-92fb} {\bibfield  {journal} {\bibinfo  {journal} {Phys. Rev. A}\ }\textbf {\bibinfo {volume} {113}},\ \bibinfo {pages} {012432} (\bibinfo {year} {2026})}\BibitemShut {NoStop}%
\bibitem [{\citenamefont {González-Lociga}\ and\ \citenamefont {Ball}(2026)}]{gonzálezlociga2026mixeddimensionalquantummacwilliamsidentity}%
  \BibitemOpen
  \bibfield  {author} {\bibinfo {author} {\bibfnamefont {D.}~\bibnamefont {González-Lociga}}\ and\ \bibinfo {author} {\bibfnamefont {S.}~\bibnamefont {Ball}},\ }\href {https://arxiv.org/abs/2604.25790} {\enquote {\bibinfo {title} {The mixed-dimensional quantum macwilliams identity: bounds for codes and absolutely maximally entangled states in heterogeneous systems},}\ } (\bibinfo {year} {2026}),\ \Eprint {http://arxiv.org/abs/2604.25790} {arXiv:2604.25790 [quant-ph]} \BibitemShut {NoStop}%
\bibitem [{\citenamefont {Dongre}\ and\ \citenamefont {Gunderman}(2026)}]{dongre2026mixedregisterstabilizercodescodingtheoretic}%
  \BibitemOpen
  \bibfield  {author} {\bibinfo {author} {\bibfnamefont {H.}~\bibnamefont {Dongre}}\ and\ \bibinfo {author} {\bibfnamefont {L.~G.}\ \bibnamefont {Gunderman}},\ }\href {https://arxiv.org/abs/2603.28459} {\enquote {\bibinfo {title} {Mixed-register stabilizer codes: A coding-theoretic perspective},}\ } (\bibinfo {year} {2026}),\ \Eprint {http://arxiv.org/abs/2603.28459} {arXiv:2603.28459 [quant-ph]} \BibitemShut {NoStop}%
\bibitem [{\citenamefont {Zhang}\ \emph {et~al.}(2009)\citenamefont {Zhang}, \citenamefont {He},\ and\ \citenamefont {Zeng}}]{PhysRevA.80.052333}%
  \BibitemOpen
  \bibfield  {author} {\bibinfo {author} {\bibfnamefont {J.}~\bibnamefont {Zhang}}, \bibinfo {author} {\bibfnamefont {G.}~\bibnamefont {He}}, \ and\ \bibinfo {author} {\bibfnamefont {G.}~\bibnamefont {Zeng}},\ }\href {\doibase 10.1103/PhysRevA.80.052333} {\bibfield  {journal} {\bibinfo  {journal} {Phys. Rev. A}\ }\textbf {\bibinfo {volume} {80}},\ \bibinfo {pages} {052333} (\bibinfo {year} {2009})}\BibitemShut {NoStop}%
\bibitem [{\citenamefont {Menicucci}\ \emph {et~al.}(2007)\citenamefont {Menicucci}, \citenamefont {Flammia}, \citenamefont {Zaidi},\ and\ \citenamefont {Pfister}}]{PhysRevA.76.010302}%
  \BibitemOpen
  \bibfield  {author} {\bibinfo {author} {\bibfnamefont {N.~C.}\ \bibnamefont {Menicucci}}, \bibinfo {author} {\bibfnamefont {S.~T.}\ \bibnamefont {Flammia}}, \bibinfo {author} {\bibfnamefont {H.}~\bibnamefont {Zaidi}}, \ and\ \bibinfo {author} {\bibfnamefont {O.}~\bibnamefont {Pfister}},\ }\href {\doibase 10.1103/PhysRevA.76.010302} {\bibfield  {journal} {\bibinfo  {journal} {Phys. Rev. A}\ }\textbf {\bibinfo {volume} {76}},\ \bibinfo {pages} {010302(R)} (\bibinfo {year} {2007})}\BibitemShut {NoStop}%
\bibitem [{\citenamefont {Trapani}\ \emph {et~al.}(2015)\citenamefont {Trapani}, \citenamefont {Bina}, \citenamefont {Maniscalco},\ and\ \citenamefont {Paris}}]{PhysRevA.91.022113}%
  \BibitemOpen
  \bibfield  {author} {\bibinfo {author} {\bibfnamefont {J.}~\bibnamefont {Trapani}}, \bibinfo {author} {\bibfnamefont {M.}~\bibnamefont {Bina}}, \bibinfo {author} {\bibfnamefont {S.}~\bibnamefont {Maniscalco}}, \ and\ \bibinfo {author} {\bibfnamefont {M.~G.~A.}\ \bibnamefont {Paris}},\ }\href {\doibase 10.1103/PhysRevA.91.022113} {\bibfield  {journal} {\bibinfo  {journal} {Phys. Rev. A}\ }\textbf {\bibinfo {volume} {91}},\ \bibinfo {pages} {022113} (\bibinfo {year} {2015})}\BibitemShut {NoStop}%
\bibitem [{\citenamefont {Oh}\ \emph {et~al.}(2024)\citenamefont {Oh}, \citenamefont {Chen}, \citenamefont {Wong}, \citenamefont {Zhou}, \citenamefont {Huang}, \citenamefont {Nielsen}, \citenamefont {Liu}, \citenamefont {Neergaard-Nielsen}, \citenamefont {Andersen}, \citenamefont {Jiang},\ and\ \citenamefont {Preskill}}]{PhysRevLett.133.230604}%
  \BibitemOpen
  \bibfield  {author} {\bibinfo {author} {\bibfnamefont {C.}~\bibnamefont {Oh}}, \bibinfo {author} {\bibfnamefont {S.}~\bibnamefont {Chen}}, \bibinfo {author} {\bibfnamefont {Y.}~\bibnamefont {Wong}}, \bibinfo {author} {\bibfnamefont {S.}~\bibnamefont {Zhou}}, \bibinfo {author} {\bibfnamefont {H.-Y.}\ \bibnamefont {Huang}}, \bibinfo {author} {\bibfnamefont {J.~A.~H.}\ \bibnamefont {Nielsen}}, \bibinfo {author} {\bibfnamefont {Z.-H.}\ \bibnamefont {Liu}}, \bibinfo {author} {\bibfnamefont {J.~S.}\ \bibnamefont {Neergaard-Nielsen}}, \bibinfo {author} {\bibfnamefont {U.~L.}\ \bibnamefont {Andersen}}, \bibinfo {author} {\bibfnamefont {L.}~\bibnamefont {Jiang}}, \ and\ \bibinfo {author} {\bibfnamefont {J.}~\bibnamefont {Preskill}},\ }\href {\doibase 10.1103/PhysRevLett.133.230604} {\bibfield  {journal} {\bibinfo  {journal} {Phys. Rev. Lett.}\ }\textbf {\bibinfo {volume} {133}},\ \bibinfo {pages} {230604} (\bibinfo {year} {2024})}\BibitemShut {NoStop}%
\bibitem [{\citenamefont {Huber}\ and\ \citenamefont {König}(2018)}]{Huber_2018}%
  \BibitemOpen
  \bibfield  {author} {\bibinfo {author} {\bibfnamefont {S.}~\bibnamefont {Huber}}\ and\ \bibinfo {author} {\bibfnamefont {R.}~\bibnamefont {König}},\ }\href {\doibase 10.1088/1751-8121/aab7ff} {\bibfield  {journal} {\bibinfo  {journal} {Journal of Physics A: Mathematical and Theoretical}\ }\textbf {\bibinfo {volume} {51}},\ \bibinfo {pages} {184001} (\bibinfo {year} {2018})}\BibitemShut {NoStop}%
\bibitem [{\citenamefont {Wilde}\ and\ \citenamefont {Kosko}(2009)}]{Wilde_2009}%
  \BibitemOpen
  \bibfield  {author} {\bibinfo {author} {\bibfnamefont {M.~M.}\ \bibnamefont {Wilde}}\ and\ \bibinfo {author} {\bibfnamefont {B.}~\bibnamefont {Kosko}},\ }\href {\doibase 10.1088/1751-8113/42/46/465309} {\bibfield  {journal} {\bibinfo  {journal} {Journal of Physics A: Mathematical and Theoretical}\ }\textbf {\bibinfo {volume} {42}},\ \bibinfo {pages} {465309} (\bibinfo {year} {2009})}\BibitemShut {NoStop}%
\bibitem [{\citenamefont {Heersink}\ \emph {et~al.}(2006)\citenamefont {Heersink}, \citenamefont {Marquardt}, \citenamefont {Dong}, \citenamefont {Filip}, \citenamefont {Lorenz}, \citenamefont {Leuchs},\ and\ \citenamefont {Andersen}}]{PhysRevLett.96.253601}%
  \BibitemOpen
  \bibfield  {author} {\bibinfo {author} {\bibfnamefont {J.}~\bibnamefont {Heersink}}, \bibinfo {author} {\bibfnamefont {C.}~\bibnamefont {Marquardt}}, \bibinfo {author} {\bibfnamefont {R.}~\bibnamefont {Dong}}, \bibinfo {author} {\bibfnamefont {R.}~\bibnamefont {Filip}}, \bibinfo {author} {\bibfnamefont {S.}~\bibnamefont {Lorenz}}, \bibinfo {author} {\bibfnamefont {G.}~\bibnamefont {Leuchs}}, \ and\ \bibinfo {author} {\bibfnamefont {U.~L.}\ \bibnamefont {Andersen}},\ }\href {\doibase 10.1103/PhysRevLett.96.253601} {\bibfield  {journal} {\bibinfo  {journal} {Phys. Rev. Lett.}\ }\textbf {\bibinfo {volume} {96}},\ \bibinfo {pages} {253601} (\bibinfo {year} {2006})}\BibitemShut {NoStop}%
\bibitem [{\citenamefont {Conrad}(2021)}]{PhysRevA.103.022404}%
  \BibitemOpen
  \bibfield  {author} {\bibinfo {author} {\bibfnamefont {J.}~\bibnamefont {Conrad}},\ }\href {\doibase 10.1103/PhysRevA.103.022404} {\bibfield  {journal} {\bibinfo  {journal} {Phys. Rev. A}\ }\textbf {\bibinfo {volume} {103}},\ \bibinfo {pages} {022404} (\bibinfo {year} {2021})}\BibitemShut {NoStop}%
\bibitem [{\citenamefont {Temel}\ and\ \citenamefont {{\v{S}}kori{\'c}}(2025)}]{Temel2025}%
  \BibitemOpen
  \bibfield  {author} {\bibinfo {author} {\bibfnamefont {M.~H.}\ \bibnamefont {Temel}}\ and\ \bibinfo {author} {\bibfnamefont {B.}~\bibnamefont {{\v{S}}kori{\'c}}},\ }\href {\doibase 10.1007/s11128-025-04991-4} {\bibfield  {journal} {\bibinfo  {journal} {Quantum Information Processing}\ }\textbf {\bibinfo {volume} {24}},\ \bibinfo {pages} {369} (\bibinfo {year} {2025})}\BibitemShut {NoStop}%
\bibitem [{\citenamefont {De~Beaudrap}(2013)}]{2-2013}%
  \BibitemOpen
  \bibfield  {author} {\bibinfo {author} {\bibfnamefont {N.}~\bibnamefont {De~Beaudrap}},\ }\href {\doibase https://doi.org/10.26421/QIC13.1-2-6} {\bibfield  {journal} {\bibinfo  {journal} {Quantum Info. Comput.}\ }\textbf {\bibinfo {volume} {13}},\ \bibinfo {pages} {73–115} (\bibinfo {year} {2013})}\BibitemShut {NoStop}%
\bibitem [{\citenamefont {Gottesman}(1998)}]{osti_319738}%
  \BibitemOpen
  \bibfield  {author} {\bibinfo {author} {\bibfnamefont {D.}~\bibnamefont {Gottesman}},\ }\href {https://www.osti.gov/biblio/319738} {{\selectlanguage {English}\emph {\bibinfo {title} {The {H}eisenberg {R}epresentation of {Q}uantum {C}omputers}}}},\ \bibinfo {type} {Tech. Rep.}\ \bibinfo {number} {LA-UR-98-2848; CONF-980788-}\ (\bibinfo  {institution} {Los Alamos National Laboratory, Los Alamos, NM},\ \bibinfo {year} {1998})\BibitemShut {NoStop}%
\bibitem [{\citenamefont {Aaronson}\ and\ \citenamefont {Gottesman}(2004)}]{PhysRevA.70.052328}%
  \BibitemOpen
  \bibfield  {author} {\bibinfo {author} {\bibfnamefont {S.}~\bibnamefont {Aaronson}}\ and\ \bibinfo {author} {\bibfnamefont {D.}~\bibnamefont {Gottesman}},\ }\href {\doibase 10.1103/PhysRevA.70.052328} {\bibfield  {journal} {\bibinfo  {journal} {Phys. Rev. A}\ }\textbf {\bibinfo {volume} {70}},\ \bibinfo {pages} {052328} (\bibinfo {year} {2004})}\BibitemShut {NoStop}%
\bibitem [{\citenamefont {Van Den~Nes}(2010)}]{van2010classical}%
  \BibitemOpen
  \bibfield  {author} {\bibinfo {author} {\bibfnamefont {M.}~\bibnamefont {Van Den~Nes}},\ }\href {https://dl.acm.org/doi/abs/10.5555/2011350.2011356} {\bibfield  {journal} {\bibinfo  {journal} {Quantum Info. Comput.}\ }\textbf {\bibinfo {volume} {10}},\ \bibinfo {pages} {258–271} (\bibinfo {year} {2010})}\BibitemShut {NoStop}%
\bibitem [{\citenamefont {Miller}\ \emph {et~al.}(2018)\citenamefont {Miller}, \citenamefont {Holz}, \citenamefont {Kampermann},\ and\ \citenamefont {Bru\ss{}}}]{PhysRevA.98.052316}%
  \BibitemOpen
  \bibfield  {author} {\bibinfo {author} {\bibfnamefont {D.}~\bibnamefont {Miller}}, \bibinfo {author} {\bibfnamefont {T.}~\bibnamefont {Holz}}, \bibinfo {author} {\bibfnamefont {H.}~\bibnamefont {Kampermann}}, \ and\ \bibinfo {author} {\bibfnamefont {D.}~\bibnamefont {Bru\ss{}}},\ }\href {\doibase 10.1103/PhysRevA.98.052316} {\bibfield  {journal} {\bibinfo  {journal} {Phys. Rev. A}\ }\textbf {\bibinfo {volume} {98}},\ \bibinfo {pages} {052316} (\bibinfo {year} {2018})}\BibitemShut {NoStop}%
\bibitem [{\citenamefont {Basile}\ \emph {et~al.}(2024)\citenamefont {Basile}, \citenamefont {de~Leon}, \citenamefont {Fonseca}, \citenamefont {Leyvraz},\ and\ \citenamefont {Pineda}}]{PhysRevA.109.032607}%
  \BibitemOpen
  \bibfield  {author} {\bibinfo {author} {\bibfnamefont {T.}~\bibnamefont {Basile}}, \bibinfo {author} {\bibfnamefont {J.~A.}\ \bibnamefont {de~Leon}}, \bibinfo {author} {\bibfnamefont {A.}~\bibnamefont {Fonseca}}, \bibinfo {author} {\bibfnamefont {F.}~\bibnamefont {Leyvraz}}, \ and\ \bibinfo {author} {\bibfnamefont {C.}~\bibnamefont {Pineda}},\ }\href {\doibase 10.1103/PhysRevA.109.032607} {\bibfield  {journal} {\bibinfo  {journal} {Phys. Rev. A}\ }\textbf {\bibinfo {volume} {109}},\ \bibinfo {pages} {032607} (\bibinfo {year} {2024})}\BibitemShut {NoStop}%
\bibitem [{\citenamefont {D{\"u}r}\ \emph {et~al.}(2005)\citenamefont {D{\"u}r}, \citenamefont {Hein}, \citenamefont {Cirac},\ and\ \citenamefont {Briegel}}]{PhysRevA.72.052326}%
  \BibitemOpen
  \bibfield  {author} {\bibinfo {author} {\bibfnamefont {W.}~\bibnamefont {D{\"u}r}}, \bibinfo {author} {\bibfnamefont {M.}~\bibnamefont {Hein}}, \bibinfo {author} {\bibfnamefont {J.~I.}\ \bibnamefont {Cirac}}, \ and\ \bibinfo {author} {\bibfnamefont {H.-J.}\ \bibnamefont {Briegel}},\ }\href {\doibase 10.1103/PhysRevA.72.052326} {\bibfield  {journal} {\bibinfo  {journal} {Phys. Rev. A}\ }\textbf {\bibinfo {volume} {72}},\ \bibinfo {pages} {052326} (\bibinfo {year} {2005})}\BibitemShut {NoStop}%
\bibitem [{\citenamefont {Ciliberto}\ and\ \citenamefont {Grosshans}(2026)}]{ciliberto2026graphicalrigiditycontinuousvariable}%
  \BibitemOpen
  \bibfield  {author} {\bibinfo {author} {\bibfnamefont {G.}~\bibnamefont {Ciliberto}}\ and\ \bibinfo {author} {\bibfnamefont {F.}~\bibnamefont {Grosshans}},\ }\href {https://arxiv.org/abs/2610.31933} {\enquote {\bibinfo {title} {Graphical rigidity of continuous variable graph states under gaussian local transformations},}\ } (\bibinfo {year} {2026}),\ \Eprint {http://arxiv.org/abs/2610.31933} {arXiv:2610.31933 [quant-ph]} \BibitemShut {NoStop}%
\bibitem [{\citenamefont {Aigner}\ \emph {et~al.}(2026)\citenamefont {Aigner}, \citenamefont {Matti}, \citenamefont {Mor-Ruiz}, \citenamefont {Wallnöfer},\ and\ \citenamefont {Dür}}]{aigner2026analyticalcompressedsimulationnoisy}%
  \BibitemOpen
  \bibfield  {author} {\bibinfo {author} {\bibfnamefont {P.}~\bibnamefont {Aigner}}, \bibinfo {author} {\bibfnamefont {J.}~\bibnamefont {Matti}}, \bibinfo {author} {\bibfnamefont {M.~F.}\ \bibnamefont {Mor-Ruiz}}, \bibinfo {author} {\bibfnamefont {J.}~\bibnamefont {Wallnöfer}}, \ and\ \bibinfo {author} {\bibfnamefont {W.}~\bibnamefont {Dür}},\ }\href {https://arxiv.org/abs/2604.22588} {\enquote {\bibinfo {title} {Analytical and compressed simulation of noisy stabilizer circuits},}\ } (\bibinfo {year} {2026}),\ \Eprint {http://arxiv.org/abs/2604.22588} {arXiv:2604.22588 [quant-ph]} \BibitemShut {NoStop}%
\bibitem [{\citenamefont {Asadian}\ \emph {et~al.}(2016)\citenamefont {Asadian}, \citenamefont {Erker}, \citenamefont {Huber},\ and\ \citenamefont {Kl{\"o}ckl}}]{Asadian2016}%
  \BibitemOpen
  \bibfield  {author} {\bibinfo {author} {\bibfnamefont {A.}~\bibnamefont {Asadian}}, \bibinfo {author} {\bibfnamefont {P.}~\bibnamefont {Erker}}, \bibinfo {author} {\bibfnamefont {M.}~\bibnamefont {Huber}}, \ and\ \bibinfo {author} {\bibfnamefont {C.}~\bibnamefont {Kl{\"o}ckl}},\ }\href {\doibase 10.1103/PhysRevA.94.010301} {\bibfield  {journal} {\bibinfo  {journal} {Phys. Rev. A}\ }\textbf {\bibinfo {volume} {94}},\ \bibinfo {pages} {010301(R)} (\bibinfo {year} {2016})}\BibitemShut {NoStop}%
\bibitem [{\citenamefont {Descamps}\ and\ \citenamefont {Markham}(2025)}]{PhysRevA.111.022413}%
  \BibitemOpen
  \bibfield  {author} {\bibinfo {author} {\bibfnamefont {E.}~\bibnamefont {Descamps}}\ and\ \bibinfo {author} {\bibfnamefont {D.}~\bibnamefont {Markham}},\ }\href {\doibase 10.1103/PhysRevA.111.022413} {\bibfield  {journal} {\bibinfo  {journal} {Phys. Rev. A}\ }\textbf {\bibinfo {volume} {111}},\ \bibinfo {pages} {022413} (\bibinfo {year} {2025})}\BibitemShut {NoStop}%
\bibitem [{\citenamefont {Centrone}\ \emph {et~al.}(2023)\citenamefont {Centrone}, \citenamefont {Grosshans},\ and\ \citenamefont {Parigi}}]{centrone2023cost}%
  \BibitemOpen
  \bibfield  {author} {\bibinfo {author} {\bibfnamefont {F.}~\bibnamefont {Centrone}}, \bibinfo {author} {\bibfnamefont {F.}~\bibnamefont {Grosshans}}, \ and\ \bibinfo {author} {\bibfnamefont {V.}~\bibnamefont {Parigi}},\ }\href {\doibase 10.1103/PhysRevA.108.042615} {\bibfield  {journal} {\bibinfo  {journal} {Phys. Rev. A}\ }\textbf {\bibinfo {volume} {108}},\ \bibinfo {pages} {042615} (\bibinfo {year} {2023})}\BibitemShut {NoStop}%
\bibitem [{\citenamefont {Hillmann}\ \emph {et~al.}(2022)\citenamefont {Hillmann}, \citenamefont {Quijandr{\'{\i}}a}, \citenamefont {Grimsmo},\ and\ \citenamefont {Ferrini}}]{PRXQuantum.3.020334}%
  \BibitemOpen
  \bibfield  {author} {\bibinfo {author} {\bibfnamefont {T.}~\bibnamefont {Hillmann}}, \bibinfo {author} {\bibfnamefont {F.}~\bibnamefont {Quijandr{\'{\i}}a}}, \bibinfo {author} {\bibfnamefont {A.~L.}\ \bibnamefont {Grimsmo}}, \ and\ \bibinfo {author} {\bibfnamefont {G.}~\bibnamefont {Ferrini}},\ }\href {\doibase 10.1103/PRXQuantum.3.020334} {\bibfield  {journal} {\bibinfo  {journal} {PRX Quantum}\ }\textbf {\bibinfo {volume} {3}},\ \bibinfo {pages} {020334} (\bibinfo {year} {2022})}\BibitemShut {NoStop}%
\bibitem [{\citenamefont {Xu}\ \emph {et~al.}(2023)\citenamefont {Xu}, \citenamefont {Wang}, \citenamefont {Kuo},\ and\ \citenamefont {Albert}}]{PRXQuantum.4.020342}%
  \BibitemOpen
  \bibfield  {author} {\bibinfo {author} {\bibfnamefont {Y.}~\bibnamefont {Xu}}, \bibinfo {author} {\bibfnamefont {Y.}~\bibnamefont {Wang}}, \bibinfo {author} {\bibfnamefont {E.-J.}\ \bibnamefont {Kuo}}, \ and\ \bibinfo {author} {\bibfnamefont {V.~V.}\ \bibnamefont {Albert}},\ }\href {\doibase 10.1103/PRXQuantum.4.020342} {\bibfield  {journal} {\bibinfo  {journal} {PRX Quantum}\ }\textbf {\bibinfo {volume} {4}},\ \bibinfo {pages} {020342} (\bibinfo {year} {2023})}\BibitemShut {NoStop}%
\bibitem [{\citenamefont {Przhiyalkovskiy}(2022)}]{Przhiyalkovskiy_2022}%
  \BibitemOpen
  \bibfield  {author} {\bibinfo {author} {\bibfnamefont {Y.~V.}\ \bibnamefont {Przhiyalkovskiy}},\ }\href {\doibase 10.1088/1751-8121/ac4b15} {\bibfield  {journal} {\bibinfo  {journal} {Journal of Physics A: Mathematical and Theoretical}\ }\textbf {\bibinfo {volume} {55}},\ \bibinfo {pages} {085301} (\bibinfo {year} {2022})}\BibitemShut {NoStop}%
\bibitem [{\citenamefont {Markovich}\ \emph {et~al.}(2026)\citenamefont {Markovich}, \citenamefont {Liu},\ and\ \citenamefont {Tura}}]{markovich2026nonparametriclearningnongaussianquantum}%
  \BibitemOpen
  \bibfield  {author} {\bibinfo {author} {\bibfnamefont {L.~A.}\ \bibnamefont {Markovich}}, \bibinfo {author} {\bibfnamefont {X.}~\bibnamefont {Liu}}, \ and\ \bibinfo {author} {\bibfnamefont {J.}~\bibnamefont {Tura}},\ }\href {https://arxiv.org/abs/2508.06431} {\enquote {\bibinfo {title} {Nonparametric learning non-gaussian quantum states of continuous variable systems},}\ } (\bibinfo {year} {2026}),\ \Eprint {http://arxiv.org/abs/2508.06431} {arXiv:2508.06431 [quant-ph]} \BibitemShut {NoStop}%
\bibitem [{\citenamefont {Bermejo-Vega}\ \emph {et~al.}(2015)\citenamefont {Bermejo-Vega}, \citenamefont {Lin},\ and\ \citenamefont {den Nest}}]{bermejovega2015normalizercircuitsgottesmanknilltheorem}%
  \BibitemOpen
  \bibfield  {author} {\bibinfo {author} {\bibfnamefont {J.}~\bibnamefont {Bermejo-Vega}}, \bibinfo {author} {\bibfnamefont {C.~Y.-Y.}\ \bibnamefont {Lin}}, \ and\ \bibinfo {author} {\bibfnamefont {M.~V.}\ \bibnamefont {den Nest}},\ }\href {https://arxiv.org/abs/1409.3208} {\enquote {\bibinfo {title} {Normalizer circuits and a gottesman-knill theorem for infinite-dimensional systems},}\ } (\bibinfo {year} {2015}),\ \Eprint {http://arxiv.org/abs/1409.3208} {arXiv:1409.3208 [quant-ph]} \BibitemShut {NoStop}%
\bibitem [{\citenamefont {Chakraborty}\ and\ \citenamefont {Albert}(2026)}]{chakraborty2026hybridoscillatorquditquantumprocessors}%
  \BibitemOpen
  \bibfield  {author} {\bibinfo {author} {\bibfnamefont {S.}~\bibnamefont {Chakraborty}}\ and\ \bibinfo {author} {\bibfnamefont {V.~V.}\ \bibnamefont {Albert}},\ }\href {https://arxiv.org/abs/2508.04819} {\enquote {\bibinfo {title} {Hybrid oscillator-qudit quantum processors: stabilizer states, stabilizer codes, symplectic operations, and non-commutative geometry},}\ } (\bibinfo {year} {2026}),\ \Eprint {http://arxiv.org/abs/2508.04819} {arXiv:2508.04819 [quant-ph]} \BibitemShut {NoStop}%
\bibitem [{\citenamefont {Bracewell}(1999)}]{bracewell1999fourier}%
  \BibitemOpen
  \bibfield  {author} {\bibinfo {author} {\bibfnamefont {R.~N.}\ \bibnamefont {Bracewell}},\ }\href@noop {} {\emph {\bibinfo {title} {The Fourier Transform and Its Applications}}},\ \bibinfo {edition} {3rd}\ ed.\ (\bibinfo  {publisher} {McGraw--Hill},\ \bibinfo {address} {New York},\ \bibinfo {year} {1999})\BibitemShut {NoStop}%
\end{thebibliography}%

\renewcommand\appendixname{Appendix}
\appendix

\section{Infinite-dimensional quantum information} \label{app:inf_dim_qu_info}
CV systems with $n$ modes are defined on the Hilbert space $\mathcal{H}=L^2(\mathbbm{R}^{n})$. We equip this space with the multimode Fock basis $\{\ket{\bm m}\}_{\bm m \in \mathbbm{N}^n}$, which consists of simultaneous eigenvectors of the mode number operators. In particular, the total number operator satisfies
\begin{equation}
    \hat n \ket{\bm m}=\left(\sum_{k=1}^n m_k\right) \ket{\bm m}.
\end{equation}
Defining the annihilation and creation operators $\hat a_k,  \hat a_l^\dag$ via the canonical commutation relation
\begin{equation}
    [\hat a_k, \hat a_l^\dag]=\delta_{kl},
\end{equation}
leads to the construction of a single-mode Fock basis state
\begin{equation}
\ket{m}=\frac{(\hat a^\dag)^m}{\sqrt{m!}}\ket{0},
\end{equation}
with corresponding single mode number operator $\hat n_k= \hat a_k^\dag \hat a_k$. We define the  quadrature phase operators in terms of the annihilation and creation operators:
\begin{equation}
\hat{q}_k=\frac{\hat a_k+\hat a_k^\dag}{\sqrt{2}}, \ \hat{p}_k=\frac{\hat a_k-\hat a_k^\dag}{i \sqrt{2}}. 
\end{equation}

\section{Gaussian states}
\label{app:gaussian_states}

We collect the canonical quadrature operators in the vector
\begin{equation}
\hat{\boldsymbol z}
=
\left(
\hat q_1,\ldots,\hat q_n,
\hat p_1,\ldots,\hat p_n
\right)^T,
\end{equation}
where $\hat z_i=\hat q_i$ and $\hat z_{n+i}=\hat p_i$. They satisfy the canonical commutation relations
\begin{equation}
[\hat z_i,\hat z_j]
=
i\Sigma_{ij},
\end{equation}
where
\begin{equation}
\Sigma
=
\begin{pmatrix}
0 & \mathbbm{1}\\
\sm\mathbbm{1} & 0
\end{pmatrix},
\end{equation}
is the symplectic form. For a state $\rho$, the first moments are defined as
\begin{equation}
\xi_i
=
\operatorname{tr}(\rho\hat z_i),
\end{equation}
and the covariance matrix is given by
\begin{equation}
\gamma_{ij}
=
\frac{1}{2}
\operatorname{tr}
\left[
\rho
\left\{
\hat z_i-\xi_i,
\hat z_j-\xi_j
\right\}
\right].
\end{equation}
A Gaussian state is completely characterized by its first moments and covariance matrix.

Every Gaussian pure state can be obtained from the ground state of $n$ harmonic oscillators by applying a Gaussian unitary, followed by a phase-space displacement. Since phase-space displacements affect only the first moments and do not alter the relevant noise properties, we neglect them in the following~\citep{PhysRevA.83.042335}.

The Heisenberg action of a Gaussian unitary $\hat U$ on the quadrature operators is
\begin{equation}
\hat{\boldsymbol z}'
=
\hat U^\dag
\hat{\boldsymbol z}
\hat U
=
S\hat{\boldsymbol z},
\end{equation}
where $S$ is a symplectic matrix satisfying
\begin{equation}
S\Sigma S^T
=
\Sigma.
\end{equation}
Conversely, every symplectic matrix defines a Gaussian unitary up to a global phase. We choose units such that the covariance matrix of the ground state is
\begin{equation}
\gamma_0
=
\frac{1}{2}\mathbbm{1}.
\end{equation}
Consequently, the covariance matrix of the Gaussian pure state generated by $S$ is
\begin{equation}
\gamma
=
\frac{1}{2}SS^T.
\end{equation}

A symplectic matrix can be decomposed as
\begin{equation}
S
=
\begin{pmatrix}
\mathbbm{1} & 0\\
V & \mathbbm{1}
\end{pmatrix}
\begin{pmatrix}
U^{\sm 1/2} & 0\\
0 & U^{1/2}
\end{pmatrix}
\begin{pmatrix}
X & \sm Y\\
Y & X
\end{pmatrix},
\end{equation}
where $U$ is real, symmetric, and positive definite, $V$ is real and symmetric, and $X+iY$ is unitary. The final factor is orthogonal and therefore does not contribute to $SS^T$. For the description of the covariance matrix, we may consequently choose $X=\mathbbm{1}$ and $Y=0$ and define
\begin{equation}
S_{(U,V)}
=
\begin{pmatrix}
U^{\sm 1/2} & 0\\
VU^{\sm 1/2} & U^{1/2}
\end{pmatrix}.
\end{equation}
The corresponding covariance matrix is
\begin{equation}
\gamma_{(U,V)}
=
\frac{1}{2}
S_{(U,V)}S_{(U,V)}^T.
\end{equation}

\begin{figure}
\centering
\includegraphics[width=1\linewidth]{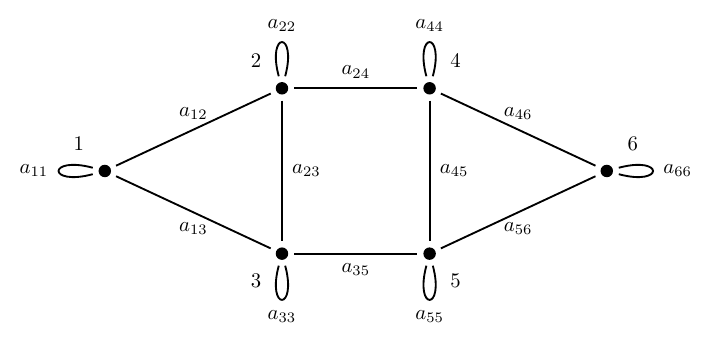}
\caption{Illustration of the complex weighted graph associated with a Gaussian pure state. Vertices represent bosonic modes, edges and self-loops represent nonzero entries of the complex adjacency matrix $Z$, and the labels indicate the corresponding complex weights.}
\label{fig:2}
\end{figure}

It is convenient to combine the two real matrices into the complex symmetric matrix
\begin{equation}
Z
=
V+iU.
\end{equation}
Since $U>0$, the matrix $Z$ uniquely specifies a Gaussian pure state and may be interpreted as the adjacency matrix of a complex weighted graph~\citep{PhysRevA.83.042335}. An example of such a graph is shown in Fig.~\ref{fig:2}.

A canonical family of finitely squeezed CV graph states is obtained by first initializing all modes in the oscillator ground state, subsequently applying single-mode squeezing operations
\begin{equation}
\hat S_k(-r_k)
=
\exp\left[
-\frac{i}{2}r_k
\left(
\hat q_k\hat p_k
+
\hat p_k\hat q_k
\right)
\right],
\end{equation}
and finally applying controlled-$Z$ gates according to a real weighted graph with adjacency matrix $A$. The resulting Gaussian pure state is described by
\begin{equation}
Z
=
A
+
i \operatorname{diag}
\left(
e^{\sm 2r_1},
\ldots,
e^{\sm 2r_n}
\right).
\end{equation}

A Gaussian pure state associated with $Z$ is uniquely characterized by the complex nullifier equation
\begin{equation}
\label{equ:nullifier}
\left(
\hat{\boldsymbol p}
-
Z\hat{\boldsymbol q}
\right)
\ket{Z}
=
0.
\end{equation}
For the finitely squeezed graph states introduced above, the corresponding generalized stabilizer relation for mode $k$ is~\citep{PhysRevA.83.042335}
\begin{equation}
\exp\left(
\sm\frac{1}{2}
e^{\sm 2r_k}s^2
\right)
X_k(s)
Z_k\left(
i e^{\sm 2r_k}s
\right)
Z(A_ks)
\ket{Z}
=
\ket{Z}.
\end{equation}
In the limit $r_k\rightarrow\infty$, the imaginary contribution vanishes, and this relation reduces to the stabilizer equation of an ideal CV graph state. The above construction is not the only possible finite-energy approximation to an ideal graph state; alternative parametrized families are discussed in Ref.~\citep{PhysRevA.83.042335}.

The action of a Gaussian unitary with symplectic matrix
\begin{equation}
S
=
\begin{pmatrix}
A & B\\
C & D
\end{pmatrix}
\end{equation}
transforms the complex adjacency matrix according to
\begin{equation}
Z'
=
(C+DZ)(A+BZ)^{\sm 1}.
\end{equation}
This transformation gives rise to a finite set of graphical rules for purity-preserving Gaussian operations, which are listed explicitly in Ref.~\citep{PhysRevA.83.042335}.

Quadrature measurements can likewise be described in terms of nullifiers. The measured quadrature, shifted by the observed outcome, defines a new nullifier of the post-measurement state. By taking suitable invertible linear combinations of the original nullifiers, they can be chosen such that only one fails to commute with the measurement nullifier. The measurement update then consists of replacing this noncommuting nullifier while retaining the remaining commuting nullifiers.

Without loss of generality, it is sufficient to consider measurements of $\hat q_j$, since measurements of other quadratures can be reduced to this case by Gaussian Clifford operations. A measurement of $\hat q_j$ with outcome $s_j$ introduces the nullifier $\hat q_j-s_j$.
Up to an outcome-dependent displacement, which we neglect here, the corresponding graphical transformation is the deletion of vertex $j$ and all of its incident edges.

Thus, Gaussian pure states, Gaussian unitaries, and quadrature measurements admit an efficient graphical description in terms of transformations of the complex adjacency matrix $Z$.

\section{Details on finite Abelian Pauli measurements}\label{app:details_on_pauli_meas}

Here, we give details on the finite Abelian Pauli measurement. In particular, we show that a Pauli
measurement on a pure finite-Abelian stabilizer state is uniform on one coset
of the subgroup of commutation phases generated by the stabilizer.

Let $\ket{S}$ be a stabilizer state on
$\mathcal H_G$, and let $\mathcal S$ denote its full Pauli stabilizer group.
Let $P$ be a
Pauli operator whose phase has been chosen such that
$P^{r_P}=\mathbbm 1$, with $r_P$ minimal. Its possible eigenvalue labels
belong to
\begin{equation}
    \mu_{r_P}
    :=
    \{\lambda\in U(1):\lambda^{r_P}=1\},
\end{equation}
and the corresponding spectral projectors are
\begin{equation}
    \Pi_{P,\lambda}
    =
    \frac{1}{r_P}
    \sum_{t\in\mathbb Z_{r_P}}
    \lambda^{-t}P^t.
    \label{equ:app_coset_projector}
\end{equation}
For $S\in\mathcal S$, we have
\begin{equation}
    PS
    =
    \omega_P(S)SP.
\end{equation}
Since $P^{r_P}=\mathbbm 1$, every $\omega_P(S)$ is an $r_P$th root of
unity. The image
$
    K_P
    =
    \omega_P(\mathcal S)
$
is therefore a finite cyclic subgroup of $\mu_{r_P}$. We demonstrate below that, for any outcome
$\lambda_0$ satisfying
$\Pi_{P,\lambda_0}\ket{S}\neq0$,
\begin{equation}
    p_S(\lambda)
    :=
    \bra{S}\Pi_{P,\lambda}\ket{S}
    =
    \begin{cases}
        \lvert K_P\rvert^{-1},
        & \lambda\in\lambda_0K_P,\\[2mm]
        0,
        & \lambda\notin\lambda_0K_P.
    \end{cases}
    \label{equ:app_coset_distribution_statement}
\end{equation}
Thus, $K_P$ controls the intrinsic measurement randomness, whereas the
representative $\lambda_0$ fixes which coset is supported.

First consider $S_\kappa\in\mathcal S$ with
$\omega_P(S_\kappa)=\kappa$. From
$PS_\kappa=\kappa S_\kappa P$ and
Eq.~\eqref{equ:app_coset_projector},
\begin{align}
    \Pi_{P,\kappa\lambda}S_\kappa
    &=
    \frac{1}{r_P}
    \sum_t
    (\kappa\lambda)^{-t}P^tS_\kappa
    \nonumber\\
    &=
    \frac{1}{r_P}
    \sum_t
    \lambda^{-t}S_\kappa P^t
    =
    S_\kappa\Pi_{P,\lambda}.
    \label{equ:app_coset_projector_covariance}
\end{align}
Applying this identity to the stabilized state gives
\begin{equation}
    \Pi_{P,\kappa\lambda}\ket{S}
    =
    S_\kappa\Pi_{P,\lambda}\ket{S}.
    \label{equ:app_coset_component_covariance}
\end{equation}
Since $S_\kappa$ is unitary, the two projected components have equal norm and
hence
\begin{equation}
    p_S(\kappa\lambda)
    =
    p_S(\lambda).
    \label{equ:app_coset_orbit_uniformity}
\end{equation}
Consequently, the outcome distribution is constant on every $K_P$-orbit in
$\mu_{r_P}$. This argument alone does not yet exclude support on several
different orbits. The fact that a pure stabilizer state supports precisely one
orbit follows from maximality of its stabilizer group, as shown next.

Introduce the annihilator of $K_P$ in the exponent group,
\begin{equation}
    T_P
    :=
    K_P^\perp
    =
    \{t\in\mathbb Z_{r_P}:\kappa^t=1
    \text{ for every }\kappa\in K_P\}.
    \label{equ:app_coset_annihilator}
\end{equation}
Equivalently, $t\in T_P$ if and only if $P^t$ commutes with every stabilizer:
indeed,
\begin{equation}
    P^tS
    =
    \omega_P(S)^tSP^t.
\end{equation}
Because the joint stabilized subspace is one-dimensional, every Pauli that
commutes with all of $\mathcal S$ acts as a scalar on
$\ket{S}$. Hence, for every $t\in T_P$, there exists a phase
$\tau(t)$ such that
\begin{equation}
    P^t\ket{S}
    =
    \tau(t)\ket{S}.
    \label{equ:app_coset_power_eigenvalue}
\end{equation}
Equivalently, $\tau(t)^{-1}P^t\in\mathcal S$. Moreover, $\tau$ is a character
of $T_P$, since
\begin{equation}
    P^{t+t'}\ket{S}
    =
    \tau(t)\tau(t')\ket{S}.
\end{equation}

For $t\notin T_P$, there exists an $S\in\mathcal S$ such that
$\omega_P(S)^t\neq1$. Stabilizer invariance then gives
\begin{align}
    \langle P^t\rangle_S
    &:=
    \bra{S} P^t \ket{S}
    \nonumber\\
    &=
    \bra{S} S^\dagger P^tS \ket{S}
    =
    \omega_P(S)^t\langle P^t\rangle_S,
\end{align}
and therefore
\begin{equation}
    \langle P^t\rangle_S
    =
    \begin{cases}
        \tau(t), & t\in T_P,\\
        0, & t\notin T_P.
    \end{cases}
    \label{equ:app_coset_power_expectations}
\end{equation}
This is the key stabilizer selection rule: only those powers of the measured
Pauli that commute with the full stabilizer can have nonzero expectation
value.

For every $t\in T_P$, the stabilizer state is an eigenstate of $P^t$,
\begin{equation}
    P^t\ket{S}
    =
    \tau(t)\ket{S}.
\end{equation}
Let $\lambda_0$ be a supported measurement outcome, so that
$\Pi_{P,\lambda_0}\ket{S}\neq0$. Since
$\Pi_{P,\lambda_0}$ is a polynomial in $P$, it commutes with $P^t$, and
\begin{equation}
    P^t\Pi_{P,\lambda_0}
    =
    \lambda_0^t\Pi_{P,\lambda_0}.
\end{equation}
Projecting onto the $\lambda_0$-eigenspace therefore gives
\begin{equation}
    \lambda_0^t\Pi_{P,\lambda_0}\ket{S}
    =
    \tau(t)\Pi_{P,\lambda_0}\ket{S}.
\end{equation}
Because the projected component is nonzero, it follows that
\begin{equation}
    \tau(t)
    =
    \lambda_0^t
    ,
    \label{equ:app_coset_character_extension}
\end{equation}
for every  $t\in T_P$.
Thus, every supported eigenvalue of $P$ must reproduce the definite
eigenvalues of all stabilizer-compatible powers $P^t$. 
Using Eqs.~\eqref{equ:app_coset_projector},
\eqref{equ:app_coset_power_expectations}, and
\eqref{equ:app_coset_character_extension}, the outcome probability becomes
\begin{align}
    p_S(\lambda)
    &=
    \frac{1}{r_P}
    \sum_{t\in\mathbb Z_{r_P}}
    \lambda^{-t}\langle P^t\rangle_S
    \nonumber\\
    &=
    \frac{1}{r_P}
    \sum_{t\in T_P}
    \left(\frac{\lambda_0}{\lambda}\right)^t.
    \label{equ:app_coset_probability_fourier_sum}
\end{align}
The last expression is a finite character sum over $T_P$. Character
orthogonality yields
\begin{equation}
    p_S(\lambda)
    =
    \begin{cases}
        \lvert T_P\rvert/r_P,
        & \lambda\lambda_0^{-1}\in T_P^\perp,\\
        0,
        & \lambda\lambda_0^{-1}\notin T_P^\perp.
    \end{cases}
    \label{equ:app_coset_character_orthogonality}
\end{equation}
Finite-Abelian duality gives
\begin{equation}
    T_P^\perp
    =
    (K_P^\perp)^\perp
    =
    K_P,
    \qquad
    \lvert T_P\rvert\lvert K_P\rvert
    =
    r_P.
    \label{equ:app_coset_double_annihilator}
\end{equation}
Substitution into Eq.~\eqref{equ:app_coset_character_orthogonality} proves
Eq.~\eqref{equ:app_coset_distribution_statement}.

\section{Local Clifford equivalence for CV graph states} \label{app:LC_equ}

The local multiplication rule for CV graphs is the direct analogue of local multiplication for qudit graphs. Similarly, CV local complementation agrees, up to a sign convention, with local complementation in the qudit setting.

Reference~\citep{PhysRevA.80.052333} shows that two CV stabilizer states are related by a local Gaussian Clifford operation if and only if their generator matrices satisfy a specific matrix equation. Reference~\citep{bahramgiri2006graph} derives the same matrix condition for local Clifford equivalence of prime-dimensional qudit graph states. It further proves that this condition is equivalent to the existence of a finite sequence of local complementations and local multiplications relating the corresponding graphs. Importantly, the proof does not rely on the field being \textit{finite}.

\subsection{Proof}

Following the proof structure of \cite{bahramgiri2006graph} and using the results of \cite{PhysRevA.80.052333}, we show that two CV graph states are local Clifford equivalent if and only if their corresponding graphs are related by a finite sequence of CV local complementations and local multiplications.

We first introduce the notation and definitions required for the proof. 
A stabilizer state $\ket{S}$ is the simultaneous $+1$ eigenstate of $n$ independent, mutually commuting elements $g_i=\exp(i\phi)X(\boldsymbol{a}_i)Z(\boldsymbol{b}_i)$ of the Heisenberg-Weyl group~\cite{PhysRevA.80.052333}:
\begin{equation}
    S=\langle\{\exp(i \phi) X(r\boldsymbol{a}_j)Z(r\boldsymbol{b}_j) : r \in \mathbbm{R}\}_{j=1}^n \rangle.
\end{equation}
To stabilizer generators of the form
$g_i=\exp(i\phi)X(\boldsymbol{a}_i)Z(\boldsymbol{b}_i)$, we associate the generator matrix
\begin{equation}
A=
\left(
\begin{array}{c|c}
\boldsymbol{a}_1 & \boldsymbol{b}_1 \\
\boldsymbol{a}_2 & \boldsymbol{b}_2 \\
\vdots & \vdots \\
\boldsymbol{a}_n & \boldsymbol{b}_n \\
\end{array}\right) ,
\end{equation}
which encodes the generators up to phase. The phase of each generator can be adjusted independently using local Clifford operations, specifically Heisenberg--Weyl displacements~\cite{PhysRevA.80.052333}. These phases may therefore be omitted when studying local Clifford equivalence.

The action of a local Clifford operation on a stabilizer state can be characterized through the transformation of its generator matrix. Let
$h=h_1\cdots h_n\in Cl(1)^{\otimes n}$ be an $n$-mode local Clifford operator. If the initial stabilizer has generator matrix $A$, the transformed generator matrix is~\cite{PhysRevA.80.052333}
\begin{equation}
A'=AY,
\end{equation}
where
\begin{equation} \label{equ:LC_trafo_matrix}
Y=\begin{pmatrix}
E & F \\
E' & F'
\end{pmatrix},
\end{equation}
with $E=\textrm{diag}(e_1,\dots,e_n)$, $F=\textrm{diag}(f_1,\dots,f_n)$, $E'=\textrm{diag}(e'_1,\dots,e'_n)$, and $F'=\textrm{diag}(f'_1,\dots,f'_n)$, satisfying
$e_if_i'-f_ie_i'=1$ for every $i$.

A generator matrix is defined only up to invertible row operations, including row scaling and row addition. Consequently, two stabilizer states with generator matrices $A$ and $B$ are local Clifford equivalent if and only if~\cite{PhysRevA.80.052333}
\begin{equation} 
B=UAY,
\end{equation}
where $U$ is invertible and $Y$ is a local Clifford transformation matrix of the form given in Eq.~\eqref{equ:LC_trafo_matrix}. This generator-matrix characterization is the CV analogue of the discrete-variable characterization stated in Lemma~6 of \cite{bahramgiri2006graph}.

CV graph states are precisely the stabilizer states whose generator matrices have the form $A=(\mathbbm{1}| M)$, where $M$ is a symmetric matrix with vanishing diagonal. Moreover, every CV stabilizer state can be transformed into a graph state by a local Clifford operation~\cite{PhysRevA.80.052333}.

We now follow the proof of Theorem~5 in \cite{bahramgiri2006graph}, which relates local Clifford equivalence of graph states to sequences of local complementations and local multiplications.

We use notation analogous to that of the discrete-variable setting~\cite{bahramgiri2006graph}. As described in the main text, see Sec.~\ref{sec:graph_man_rules}, both graph transformations can be implemented by suitable local Gaussian operations. Local multiplication at qumode $v$ by a nonzero factor $b$ is denoted by $G\circ_b v$ and transforms the adjacency matrix according to
\begin{equation}
M'=I(v,b)MI(v,b),
\end{equation}
where $I(v,b)=\textrm{diag}(1,\dots,1,b,1,\dots,1)$, with $b$ in the $v$-th diagonal entry. Local complementation at qumode $v$ with parameter $a$ is denoted by $G*_a v$ and transforms the adjacency matrix as
\begin{equation}
M'_{(j,k)}=M_{(j,k)}+aM_{(v,j)}M_{(v,k)}.
\end{equation}

Theorem~5 of \cite{bahramgiri2006graph} states that these two graph transformations completely characterize local Clifford equivalence: two graph states are local Clifford equivalent if and only if their graphs are related by a finite sequence of local complementations and local multiplications.

The discrete-variable proof is entirely algebraic. The main proof tool is the generator-matrix characterization of local Clifford equivalence given in Lemma~6 of \cite{bahramgiri2006graph}. As established above, the same characterization holds for CV graph states. The remainder of the proof uses only the field axioms and does not rely on the field being \textit{finite}. It therefore applies directly over the real numbers.

Hence, two CV graph states are local Clifford equivalent if and only if their corresponding graphs are related by a finite sequence of generalized local complementations and local multiplications.

For completeness, we sketch below the proof idea of Theorem~5 from \cite{bahramgiri2006graph}, and defer for the complete proof to \cite{bahramgiri2006graph}.

\textbf{Proof sketch.}
Consider two graph states with generator matrices $A=(\mathbbm{1}|M)$ and $B=(\mathbbm{1}|N)$. If the two graph states are local Clifford equivalent, then
\begin{equation}
B=UAY,
\end{equation}
where $U$ is invertible and $Y$ is a local Clifford transformation matrix of the form given in Eq.~\eqref{equ:LC_trafo_matrix}. We decompose $Y$ into a product of $n$ elementary matrices
\begin{equation}
Y_i=\begin{pmatrix}
E_i & F_i \\
E_i' & F_i'
\end{pmatrix},
\end{equation}
with $E_i=\textrm{diag}(1,\dots,1,e_i,1,\dots,1)$, $F_i=\textrm{diag}(0,\dots,0,f_i,0,\dots,0)$, $E_i'=\textrm{diag}(0,\dots,0,e'_i,0,\dots,0)$, and $F_i'=\textrm{diag}(1,\dots,1,f'_i,1,\dots,1)$. Since the elementary matrices commute, we may write $Y=\prod
_i Y_i$.

We call $Y_i$ \textit{trivial} if $E_i=\mathbbm{1}$ and $E'_i=0$. We prove the statement by induction on the number of non-trivial matrices $Y_i$. If all $Y_i$ are trivial, then $AY=(\mathbbm{1}|D)$ for some matrix $D$. The generator-matrix equality then implies $U=\mathbbm{1}$ and $Y=\mathbbm{1}$, and therefore $A=B$.

Suppose now that at least one $Y_i$ is non-trivial. We distinguish two cases.

\textbf{Case (i).} There exists a non-trivial matrix $Y_{i_0}$ with $e_{i_0} \neq 0$ for some $i_0$. Since the matrices $Y_i$ commute, we first consider the action of $Y_{i_0}$ on $A$, which gives $AY_{i_0}=(V|D)$. The matrix $V$ can be expressed explicitly in terms of $e_{i_0}'$, $e_{i_0}$, and $M_{(j,i_0)}$. By suitable row operations, $V$ can be inverted, yielding $V^{-1}AY_{i_0}=(\mathbbm{1}| V^{-1} D)$.

The matrix $V^{-1}D$ is symmetric but may have non-zero diagonal entries. These can be removed, without changing the off-diagonal entries, by applying a suitable trivial matrix $Y'$. Thus, $V^{-1}AY_{i_0}Y'$ is the generator matrix of a graph state whose adjacency matrix is given by
\begin{equation}
G'=G *_{i_0}(-e_{i_0}^{-1}e'_{i_0})\circ_{i_0}e^{-1}_{i_0},
\end{equation}
and is therefore obtained by the stated graph transformations.

Returning to the full generator equation, we obtain
\begin{equation}
B=UAY=UV(V^{-1}AY_{i_0}Y')(Y'^{-1}Y''),
\end{equation}
with $Y''=\prod_{i \neq i_0} Y_i$. The matrix $V^{-1}AY_{i_0}Y'$ is obtained by the graphical rules, while $Y'^{-1}Y''$ contains fewer non-trivial elementary matrices. The claim therefore follows by induction.

\textbf{Case (ii).} Suppose that $e_i=0$ for every non-trivial $Y_i$. Let $Y_{i_0}$ be non-trivial. If $M_{(i_0,j)}=0$ for every non-trivial $Y_j$, then the $i_0$-th row of $AY$ would vanish. Consequently, $UAY$ could not be a valid graph-state generator matrix. Hence, $\exists i_1$, such that $Y_{i_1}$ non-trivial and $M_{(i_0,i_1)} \neq 0$.

We then consider the joint action of these two non-trivial elementary matrices, giving $AY_{i_0}Y_{i_1}=(V|D)$. The matrix $V$ can be expressed in terms of $e'_{i_0}$, $e'_{i_1}$, $M_{(j,i_0)}$, and $M_{(j,i_1)}$. It can again be inverted by suitable row operations. This is possible because $e'_{i_0}$ and $e'_{i_1}$ are non-zero, as they must satisfy $e_{i_k}f_{i_k}'-e_{i_k}'f_{i_k}=1$, while $e_{i_k}=0$ for $k \in \{0,1\}$ by assumption in \textbf{Case (ii)}.

After removing the diagonal entries of the resulting adjacency matrix using a suitable trivial matrix $Y'$, we obtain
\begin{equation}
A'=V^{-1}AY_{i_0}Y_{i_1}Y'=(\mathbbm{1}|M'),
\end{equation}
where $M'$ is obtained from $M$ by a suitable sequence of the proposed graph transformations. Therefore,
\begin{equation}
B=UV^{-1}A'(Y'^{-1}Y''),
\end{equation}
with $Y''=\prod_{i \neq i_0 \lor i_1}Y_i$. Again, the number of non-trivial matrices $Y_i$ in $(Y'^{-1}Y'')$ is reduced, so the claim follows by induction.

For the converse direction, each local graph transformation is implemented by a corresponding local Clifford operation, as shown in Sec.~\ref{sec:graph_man_rules}. Hence, any finite sequence of local graph transformations maps a graph state to a local Clifford-equivalent graph state. $\square$

\section{Derivation of the noisy diamond-network update}
\label{app:diamond_protocol_derivation}

This appendix derives the graph transformation, effective output channel, and
stabilizer diagnostics stated in Sec.~\ref{sec:example}.

\subsection{Ideal graph transformation}

A local complementation on $j$ transforms the edge between its two neighbors
according to
\begin{equation}
    A_{(A,B)}\longmapsto
    A_{(A,B)}\sm\delta_jA_{(j,A)}A_{(j,B)}.
    \label{eq:app_diamond_edge_update}
\end{equation}
It therefore contributes $\sm\delta_ja_jb_j$ to the output edge. Because the
intermediate vertices are mutually disconnected, complementing one $j$ does
not change the edges incident on any other $k$. The contributions add, giving
Eq.~\eqref{eq:diamond_output_edge}. A subsequent $\hat q$ measurement deletes
each intermediate vertex and its incident edges, leaving
\begin{equation}
    A_{\mathrm{out}}
    =\begin{pmatrix}0&\kappa\\\kappa&0\end{pmatrix}.
    \label{eq:app_diamond_output_adjacency}
\end{equation}

\subsection{Propagation of a fixed displacement error}

For a fixed realization of the input noise, write
\begin{equation}
    N(\bm\xi)
    =Z_A(\xi_A)Z_B(\xi_B)
    \prod_{j=1}^{m}Z_{j}(\xi_j).
    \label{eq:app_diamond_input_displacement}
\end{equation}
The graphical NSF$_\mathbbm R$ rule gives
\begin{equation}
    Z_{j}(\xi_j)
    \longmapsto
    Z_{j}(\xi_j)Z(\sm A_{j}\delta_j\xi_j),
    \label{eq:app_diamond_local_complementation_noise}
\end{equation}
which, for the present graph, becomes
\begin{equation}
    Z_{j}(\xi_j)
    \longmapsto
    Z_A(\sm\delta_ja_j\xi_j)
    Z_{j}(\xi_j)
    Z_B(\sm\delta_jb_j\xi_j).
    \label{eq:app_diamond_single_path_noise}
\end{equation}
Output-mode $Z$ displacements commute with the local complementations. Since
the intermediate modes are disconnected, the updates for different $j$ do not
modify one another. Hence,
\begin{equation}
\begin{aligned}
    &N'(\bm\xi)\\
    &={}
    Z_A\!\left(\xi_A\sm\sum_j\delta_ja_j\xi_j\right)
    Z_B\!\left(\xi_B\sm\sum_j\delta_jb_j\xi_j\right)
    \prod_jZ_{j}(\xi_j).
    \label{eq:app_diamond_noise_before_measurement}
\end{aligned}
\end{equation}
The corrected $\hat q$ measurements delete the intermediate modes and remove
the factors supported on them, proving
Eqs.~\eqref{eq:diamond_output_displacement} and
\eqref{eq:diamond_output_variables}.

\subsection{Output density and characteristic function}

Pushing the independent input density forward under
Eq.~\eqref{eq:diamond_output_variables} gives
\begin{equation}
\begin{aligned}
    &\lambda_{\mathrm{out}}(u,v) \\
    &=
    \int d\xi_A\,d\xi_B\prod_{j=1}^{m}d\xi_j\,
    \lambda_A(\xi_A)\lambda_B(\xi_B)
    \prod_{j=1}^{m}\lambda_j(\xi_j)
    \\
    &\times
    \delta\!\left(u-\xi_A+\sum_j\delta_ja_j\xi_j\right)
    \delta\!\left(v-\xi_B+\sum_j\delta_jb_j\xi_j\right).
    \label{eq:app_diamond_pushforward}
\end{aligned}
\end{equation}
Integrating over $\xi_A$ and $\xi_B$ yields
Eq.~\eqref{eq:diamond_output_density}; inserting the associated displacements
gives Eq.~\eqref{eq:diamond_output_state}.

For the characteristic function,
\begin{equation}
\begin{aligned}
    \chi_{\mathrm{out}}(s,t)
    &=\mathbb E\!\left[e^{-i(su+tv)}\right]
    \\
    &=\mathbb E[e^{-is\xi_A}]\mathbb E[e^{-it\xi_B}]
    \prod_{j=1}^{m}
    \mathbb E\!\left[e^{i\delta_j(a_js+b_jt)\xi_j}\right].
    \label{eq:app_diamond_characteristic_factorization}
\end{aligned}
\end{equation}
Independence factorizes the expectations, while
Eq.~\eqref{eq:diamond_input_characteristic} identifies the last factor as
$\chi_j(\sm\delta_j(a_js+b_jt))$. This proves
Eq.~\eqref{eq:diamond_output_characteristic}.

\subsection{Stabilizer expectation values}

Under the Weyl conventions used here,
\begin{equation}
    N_{\mathrm{out}}(\bm\xi)^\dag
    K_A(s)K_B(t)N_{\mathrm{out}}(\bm\xi)
    =e^{-i(su+tv)}K_A(s)K_B(t).
    \label{eq:app_diamond_stabilizer_conjugation}
\end{equation}
Since $K_A(s)K_B(t)$ stabilizes $\ket{G_\kappa}$, averaging over the noise gives
\begin{equation}
    \expval{K_A(s)K_B(t)}
    =\mathbb E\!\left[e^{-i(su+tv)}\right]
    =\chi_{\mathrm{out}}(s,t).
    \label{eq:app_diamond_stabilizer_is_characteristic}
\end{equation}
This proves Eqs.~\eqref{eq:diamond_joint_stabilizer} and
substitution of
$\chi_\mu(t)=e^{-\gamma_\mu|t|}$ gives
Eq.~\eqref{eq:diamond_cauchy_stabilizer}.

\subsection{Regularized overlap}

Let
\begin{equation}
    P_\rho(\bm x)
    :=\langle G_{\bm x}\rvert\rho\lvert G_{\bm x}\rangle.
\end{equation}
Its characteristic function is the joint stabilizer expectation value,
\begin{equation}
    \int_{\mathbbm R^2}d^2\bm x\,
    P_\rho(\bm x)e^{-i\bm t\cdot\bm x}
    =\expval{K_A(t_A)K_B(t_B)}.
    \label{eq:app_diamond_overlap_characteristic}
\end{equation}
Using the Gaussian Fourier identity
\begin{equation}
    e^{-\lVert\bm x\rVert^2/\Delta^2}
    =\left(\frac{\Delta}{2\sqrt{\pi}}\right)^2
    \int_{\mathbbm R^2}d^2\bm t\,
    e^{-\Delta^2\lVert\bm t\rVert^2/4}e^{-i\bm t\cdot\bm x},
    \label{eq:app_diamond_gaussian_fourier_identity}
\end{equation}
we obtain
\begin{equation}
    O_\Delta(\rho)
    =\left(\frac{\Delta}{2\sqrt{\pi}}\right)^2
    \int_{\mathbbm R^2}d^2\bm t\,
    e^{-\Delta^2\lVert\bm t\rVert^2/4}
    \expval{K_A(t_A)K_B(t_B)}.
    \label{eq:app_diamond_overlap_stabilizer_formula}
\end{equation}
Inserting Eq.~\eqref{eq:diamond_cauchy_stabilizer} proves
Eq.~\eqref{eq:diamond_cauchy_overlap}.

\section{Finite-squeezing corrections to the NSF$_\mathbbm{R}$}
\label{app:finite_squeezing}

The exact NSF$_\mathbbm{R}$ developed in Sec.~\ref{sec: cont_var_nsf} relies on the
real stabilizers of an infinitely squeezed CV state.  Multiplication by these
stabilizers maps every real displacement error to a stabilizer-equivalent real
displacement, so that the Weyl-diagonal noise channels remain physical and can
be updated independently.  We show here why this translation ceases to be
exact at finite squeezing and quantify the error made by retaining its ideal
form.

Recall from Sec.~\ref{Sec.Background} that a zero-mean Gaussian pure state is
described by $Z=V+iU$, where $V=V^T$ and $U=U^T>0$, and satisfies the complex
nullifier equation in Eq.~\eqref{equ:nullifier}.  For a real displacement
$X(\bm q)Z(\bm p)$, exponentiating this equation and applying the
Baker-Campbell-Hausdorff formula gives
\begin{align}
    X(\bm q)Z(\bm p)\ket{Z}
    ={}&
    \exp\!\left(
        -i\bm p^T\bm q
        +\frac{i}{2}\bm q^TV\bm q
    \right)
    \exp\!\left(-\frac{1}{2}\bm q^TU\bm q\right)
    \nonumber\\
    &\times
    Z(-iU\bm q)
    Z(\bm p-V\bm q)
    \ket{Z}.
    \label{eq:app_finite_exact_translation}
\end{align}
The first factor is a global phase.  The final real displacement
$Z(\bm p-V\bm q)$ is precisely the displacement obtained from the ideal
stabilizer translation.  Finite squeezing contributes the additional factor
\begin{equation}
    \exp\!\left(-\frac{1}{2}\bm q^TU\bm q\right)
    Z(-iU\bm q).
    \label{eq:app_finite_correction}
\end{equation}
For the finitely squeezed graph states introduced in Appendix~\ref{app:gaussian_states},
$V=A$ and $U=\operatorname{diag}(e^{-2r_1},\ldots,e^{-2r_n})$.  For a
displacement supported on mode $v$,
Eq.~\eqref{eq:app_finite_exact_translation} then reduces to the generalized
graph-state stabilizer relation given in that section.

The factor in Eq.~\eqref{eq:app_finite_correction} is not a unitary Weyl
operator.  In particular, commuting its complex displacement through a real
$X$ displacement gives
\begin{equation}
    X(\bm a)Z(-iU\bm q)
    =
    e^{-\bm a^TU\bm q}
    Z(-iU\bm q)X(\bm a),
    \label{eq:app_finite_nonunit_commutation}
\end{equation}
whose scalar factor need not have unit modulus.  Reordering translated noise
terms can therefore change their weights rather than only their phases.  The
set of physical Weyl-diagonal channels is consequently not closed under the
finite-squeezing translation, and the channels cannot in general be reduced
and propagated independently as in the exact NSF$_\mathbbm{R}$.

Although Eq.~\eqref{eq:app_finite_correction} converges formally to the
identity as $U\rightarrow0$, this is not convergence in operator norm:
$Z(-iU\bm q)=\exp(\bm q^TU\hat{\boldsymbol q})$ is unbounded for nonzero
$U\bm q$.  The approximation must instead be evaluated on the family of
Gaussian states $\ket{Z}$.  Since the position covariance of
$\ket{Z}$ is $(2U)^{-1}$, Eq.~\eqref{eq:app_finite_exact_translation}
implies
\begin{equation}
    \left|
        \bra{Z}
        Z(\bm p-V\bm q)^\dag
        X(\bm q)Z(\bm p)
        \ket{Z}
    \right|
    =
    \exp\!\left(-\frac{1}{4}\bm q^TU\bm q\right).
    \label{eq:app_finite_branch_overlap}
\end{equation}
Thus, the squared overlap between the exactly displaced state and its ideal
NSF representative is
$
    \exp\!\left(-\frac{1}{2}\bm q^TU\bm q\right),
    \label{eq:app_finite_branch_fidelity}
$
and the trace-norm difference between their pure-state density operators is
$
    2\sqrt{
        1-\exp\!\left(-\frac{1}{2}\bm q^TU\bm q\right)
    }.
    \label{eq:app_finite_branch_trace_norm}
$
For fixed $\bm q$, the branch infidelity is therefore linear in
$\bm q^TU\bm q$, whereas the trace-norm difference is of order
$\sqrt{\bm q^TU\bm q}$.

We next apply this comparison to the displacement channel introduced in
Sec.~\ref{Sec.Background}.  For the same density
$\lambda(\bm q,\bm p)$, define the state obtained by the ideal translation as
\begin{equation}
    \rho_{\mathrm{NSF}}
    :=
    \int d\bm q\,d\bm p\,
    \lambda(\bm q,\bm p)
    Z(\bm p-V\bm q)
    \ketbra{Z}
    Z(\bm p-V\bm q)^\dag.
    \label{eq:app_finite_ideal_channel}
\end{equation}
Convexity of the trace norm and
Eq.~\eqref{eq:app_finite_branch_trace_norm} yield
\begin{align}
    \left\|
        \mathcal E(\ketbra{Z})-\rho_{\mathrm{NSF}}
    \right\|_1
    \leq{}&
    2\int d\bm q\,d\bm p\,
    \lambda(\bm q,\bm p)
    \nonumber\\[-1mm]
    &\times
    \sqrt{
        1-\exp\!\left(-\frac{1}{2}\bm q^TU\bm q\right)
    }.
    \label{eq:app_finite_channel_trace_bound}
\end{align}
If the $X$-displacement distribution has a finite first moment, then
$1-e^{-x}\leq x$ further gives
\begin{equation}
    \left\|
        \mathcal E(\ketbra{Z})-\rho_{\mathrm{NSF}}
    \right\|_1
    \leq
    \sqrt{2\left\|U\right\|_{\mathrm{op}}}
    \int d\bm q\,d\bm p\,
    \lambda(\bm q,\bm p)\|\bm q\|.
    \label{eq:app_finite_first_moment_bound}
\end{equation}

A bound linear in $U$ follows in terms of the squared Uhlmann fidelity
$F(\rho,\sigma)=\left\|\sqrt{\rho}\sqrt{\sigma}\right\|_1^2$.  Joint concavity
of its square root together with
Eq.~\eqref{eq:app_finite_branch_overlap} gives, whenever the second moment is
finite,
\begin{align}
    1-F\!\left(
        \mathcal E(\ketbra{Z}),\rho_{\mathrm{NSF}}
    \right)
    &\leq
    \frac{1}{2}
    \int d\bm q\,d\bm p\,
    \lambda(\bm q,\bm p)\bm q^TU\bm q
    \nonumber\\
    &\leq
    \frac{\left\|U\right\|_{\mathrm{op}}}{2}
    \int d\bm q\,d\bm p\,
    \lambda(\bm q,\bm p)\|\bm q\|^2.
    \label{eq:app_finite_second_moment_bound}
\end{align}
Accordingly, for the canonical finitely squeezed graph states, the trace-norm
error is at most of order $e^{-\min_v r_v}$ under a finite first-moment
assumption, while the infidelity is at most of order
$e^{-2\min_v r_v}$ under a finite second-moment assumption.  Even without
these moment assumptions, Eq.~\eqref{eq:app_finite_channel_trace_bound}
converges to zero for every fixed displacement distribution as
$U\rightarrow0$ by dominated convergence, although no distribution-independent
rate follows.

For a sequence of displacement errors, the Weyl labels
can first be propagated to the final graph-state representative and combined
into a single accumulated label.  The bounds above then apply with $\bm q$
replaced by its accumulated $X$ component $\bm q_{\mathrm{tot}}$.  Hence a
uniform fidelity approximation for a growing circuit additionally requires
\begin{equation}
    \left\|U\right\|_{\mathrm{op}}
    \mathbb E\|\bm q_{\mathrm{tot}}\|^2
    \ll 1.
    \label{eq:app_finite_circuit_condition}
\end{equation}
The accumulated-error bounds can also be expressed directly in terms of the
individual displacement distributions.  Let $\bm q_j$ denote the propagated
$X$ component of the $j$th displacement error, so that
\begin{equation}
    \bm q_{\mathrm{tot}}
    =
    \sum_{j=1}^{N}\bm q_j .
\end{equation}
Writing $\mathbb E_j$ for expectation with respect to the corresponding
propagated distribution $\lambda_j$, the triangle inequality gives
\begin{equation}
    \left\|
        \mathcal E_{\mathrm{tot}}(\ketbra{Z})
        -
        \rho_{\mathrm{NSF}}
    \right\|_1
    \leq
    \sqrt{2\left\|U\right\|_{\mathrm{op}}}
    \sum_{j=1}^{N}
    \mathbb E_j\|\bm q_j\|.
    \label{eq:app_finite_individual_first_moment_bound}
\end{equation}
Similarly, Minkowski's inequality yields the second-moment bound
\begin{align}
    1-F\!\left(
        \mathcal E_{\mathrm{tot}}(\ketbra{Z}),
        \rho_{\mathrm{NSF}}
    \right)
    &\leq
    \frac{1}{2}
    \left(
        \sum_{j=1}^{N}
        \sqrt{\mathbb E_j\!\left[\bm q_j^TU\bm q_j\right]}
    \right)^2
    \nonumber\\
    &\leq
    \frac{\left\|U\right\|_{\mathrm{op}}}{2}
    \left(
        \sum_{j=1}^{N}
        \sqrt{\mathbb E_j\|\bm q_j\|^2}
    \right)^2 .
    \label{eq:app_finite_individual_second_moment_bound}
\end{align}
These estimates require only the individual moments and therefore remain valid
without evaluating the full convolution. 

Finite squeezing therefore does not preserve the exact independent-channel
NSF$_\mathbbm{R}$ structure, but the ideal translation is recovered statewise in the
strong-squeezing limit, with quantitative accuracy controlled jointly by
$U$ and the propagated displacement distribution.

\section{Derivation of the continuous-variable error probability tensor}
\label{app:cv_ept}

The CV error probability tensor combines all displacement errors into a single
phase-space probability density.  Write $\bm\xi=(\bm q,\bm p)$ and
$W(\bm\xi)=X(\bm q)Z(\bm p)$ up to the fixed Weyl phase convention.  The
accumulated channel is
\begin{equation}
    \mathcal E_\lambda(\rho)
    =
    \int_{\mathbb R^{2n}}d\bm\xi\,
    \lambda(\bm\xi)
    W(\bm\xi)\rho W(\bm\xi)^\dagger,
    \qquad
    \int d\bm\xi\,\lambda(\bm\xi)=1.
    \label{eq:app_ept_channel}
\end{equation}
We derive below the update rules summarized in
Sec.~\ref{sec:err_prob_framework}.

\subsection{Clifford transformations}

Let $U$ be a Gaussian Clifford unitary and let $A_U\in\mathrm{Sp}(2n,\mathbb R)$
be its action on Weyl labels,
\begin{equation}
    UW(\bm\xi)U^\dagger
    =
    e^{i\phi_U(\bm\xi)}W(A_U\bm\xi).
\end{equation}
The phase cancels between the two Kraus factors.  With
$\rho'=U\rho U^\dagger$, one obtains
\begin{equation}
\begin{aligned}
    U\mathcal E_\lambda(\rho)U^\dagger
    & =
    \int d\bm\xi\,
    \lambda(\bm\xi)
    W(A_U\bm\xi)\rho'W(A_U\bm\xi)^\dagger.
\end{aligned}
\end{equation}
Using $\bm\eta=A_U\bm\xi$ and
$|\det A_U|=1$ gives
\begin{equation}
    U\mathcal E_\lambda(\rho)U^\dagger
    =
    \int d\bm\eta\,
    \lambda(A_U^{-1}\bm\eta)
    W(\bm\eta)\rho'W(\bm\eta)^\dagger.
\end{equation}
Hence the updated density is the pushforward
\begin{equation}
    \lambda'(\bm\eta)
    =
    \lambda(A_U^{-1}\bm\eta).
    \label{eq:app_ept_clifford}
\end{equation}

\subsection{Composition with additional Weyl channels}

Consider two independent displacement channels with densities $\lambda_1$ and
$\lambda_2$.  Since
$W(\bm\xi)W(\bm\eta)\propto W(\bm\xi+\bm\eta)$ and the phase again cancels in
the conjugation channel,
\begin{equation}
\begin{aligned}
    \mathcal E_{\lambda_1}\mathcal E_{\lambda_2}(\rho)
    ={}&
    \int d\bm\xi\,d\bm\eta\,
    \lambda_1(\bm\xi)\lambda_2(\bm\eta)
    W(\bm\xi+\bm\eta)\rho
    W(\bm\xi+\bm\eta)^\dagger.
\end{aligned}
\end{equation}
Setting $\bm\zeta=\bm\xi+\bm\eta$ yields another channel of the form
Eq.~\eqref{eq:app_ept_channel}, with
\begin{equation}
    \lambda_{12}(\bm\zeta)
    =
    (\lambda_1*\lambda_2)(\bm\zeta)
    =
    \int d\bm\xi\,
    \lambda_1(\bm\zeta-\bm\xi)\lambda_2(\bm\xi).
    \label{eq:app_ept_convolution}
\end{equation}
The convolution may equivalently be evaluated in Fourier space
~\cite{bracewell1999fourier}.

\subsection{Quadrature measurements}

It is sufficient to consider a measurement of $\hat q_k$, since any other
quadrature can first be mapped to $\hat q_k$ by a Gaussian Clifford unitary.
Let $\Pi_x=\ketbra{x}_{\hat q_k}$.  The identities
\begin{equation}
    \Pi_x X_k(q_k)
    =
    X_k(q_k)\Pi_{x-q_k},
    \qquad
    [\Pi_x,Z_k(p_k)]=0
\end{equation}
give
\begin{equation}
\begin{aligned}
    &\Pi_x\mathcal E_\lambda(\rho)\Pi_x
     \\ &=
    \int d\bm q\,d\bm p\,
    \lambda(\bm q,\bm p)
    X(\bm q)Z(\bm p)
    \Pi_{x-q_k}\rho\Pi_{x-q_k}
    Z(\bm p)^\dagger X(\bm q)^\dagger.
    \label{eq:app_ept_measurement}
\end{aligned}
\end{equation}
Thus an $X_k(q_k)$ error shifts the ideal outcome by $q_k$.  If the measured
mode is discarded, $p_k$ is unobservable and can be marginalized,
\begin{equation}
    \bar\lambda(\bm q,\bm{\bar p})
    =
    \int_{\mathbbm R}dp_k\,
    \lambda(\bm q,\bm{\bar p},p_k),
\end{equation}
where $\bm{\bar p}$ contains all momentum-displacement components except
$p_k$.  In particular, if $p_0(x)$ denotes the ideal outcome density after
integrating the remaining error coordinates, the physical density is the
classical convolution
\begin{equation}
    p(x)
    =
    \int_{\mathbbm R}dq_k\,
    \lambda_{q_k}(q_k)p_0(x-q_k),
\end{equation}
with $\lambda_{q_k}$ the marginal distribution of the outcome-shifting error.

\subsection{Discarding modes}

Let $U$ be a set of discarded modes and $\bar U$ its complement.  Splitting
$\bm\xi=(\bm\xi_{\bar U},\bm\xi_U)$, invariance of the partial trace under
unitaries supported on $U$ gives
\begin{equation}
\begin{aligned}
    \operatorname{tr}_U[\mathcal E_\lambda(\rho)]
    ={}&
    \int d\bm\xi_{\bar U}\,
    \lambda_{\bar U}(\bm\xi_{\bar U})
    W(\bm\xi_{\bar U})
    \operatorname{tr}_U(\rho)
    W(\bm\xi_{\bar U})^\dagger,
\end{aligned}
\end{equation}
where
\begin{equation}
    \lambda_{\bar U}(\bm\xi_{\bar U})
    =
    \int d\bm\xi_U\,
    \lambda(\bm\xi_{\bar U},\bm\xi_U).
    \label{eq:app_ept_partial_trace}
\end{equation}

\subsection{Reduction modulo stabilizer equivalence}

For an ideal infinitely squeezed stabilizer state, let
\begin{equation}
    L_S
    =
    \operatorname{span}_{\mathbbm R}
    \{(\bm a_i,\bm b_i)\}_{i=1}^{n}
    \subset\mathbbm R^{2n}
\end{equation}
be its real stabilizer-label subspace.  Weyl errors whose labels differ by an
element of $L_S$ act identically on the reference state up to phase.  The
probability density can therefore be pushed to the quotient
$\mathbbm R^{2n}/L_S$ by integrating over each coset,
\begin{equation}
    \lambda_{/L_S}([\bm\xi])
    =
    \int_{\bm\ell\in L_S}d\bm\ell\,
    \lambda(\bm\xi+\bm\ell),
    \label{eq:app_ept_stabilizer_quotient}
\end{equation}
with the usual choice of compatible quotient and subspace measures.

A finitely squeezed pure Gaussian state has complex nullifiers and no
nontrivial unitary Heisenberg--Weyl stabilizer. Equivalent noise
operators can therefore not be identified by Eq.~\eqref{eq:app_ept_stabilizer_quotient}.
Gaussian components of the noise may instead be absorbed into the covariance
matrix and first moments, using the Gaussian Gottesman-Knill type theorem~\cite{PhysRevLett.89.207903}. Any remaining non-Gaussian displacement
distribution is kept explicitly in the error probability tensor.  

\section{Explicit Clifford update rules for NSF$_G$}\label{app:update_rules_normalizer_gates}
Here, we summarize the update rules of the three elementary
normalizer gates. The phase component $a$ is always updated modulo
$2\mathfrak g$.

For the Fourier transform
\begin{equation}
    F_G\lvert x\rangle
    =
    \frac{1}{\sqrt{\mathfrak g}}
    \sum_{y\in G}\chi_x(y)\lvert y\rangle,
\end{equation}
one has
\begin{align}
    F_GX(h)F_G^\dagger
    &=
    Z(h),
    \\
    F_GZ(g)F_G^\dagger
    &=
    X(-g),
\end{align}
and therefore
\begin{equation}
    F_G\sigma(a,g,h)F_G^\dagger
    =
    \gamma^a\chi_h(g)
    Z(h)X(-g).
    \label{equ:abelian_fourier_label_update}
\end{equation}
Thus $(g,h)\mapsto(h,-g)$, with the displayed phase absorbed into the updated
value of $a$. A partial Fourier transform applies this rule only to the chosen
cyclic factors.

For an automorphism gate $U_\alpha$, define the dual automorphism
$\alpha^\vee$ by
\begin{equation}
    \chi_{\alpha^\vee(g)}(x)
    =
    \chi_g(\alpha^{-1}(x)).
\end{equation}
Then
\begin{align}
    U_\alpha X(h)U_\alpha^\dagger
    &=
    X(\alpha(h)),
    \\
    U_\alpha Z(g)U_\alpha^\dagger
    &=
    Z(\alpha^\vee(g)),
\end{align}
so that
\begin{equation}
    (a,g,h)
    \longmapsto
    \bigl(a,\alpha^\vee(g),\alpha(h)\bigr).
    \label{equ:abelian_automorphism_label_update}
\end{equation}

Finally, let $D_\xi$ be a quadratic phase gate and write
\begin{equation}
    \xi(x+h)
    =
    \xi(x)\xi(h)B_\xi(x,h).
\end{equation}
For fixed $h$, the bicharacter $B_\xi(x,h)$ is a character in $x$; hence there
is a homomorphism $\beta_\xi:G\to G$ satisfying
\begin{equation}
    B_\xi(x,h)
    =
    \chi_{\beta_\xi(h)}(x).
\end{equation}
Since $D_\xi$ is diagonal,
\begin{align}
    D_\xi Z(g)D_\xi^\dagger
    &=
    Z(g),
    \\
    D_\xi X(h)D_\xi^\dagger
    &=
    \xi(h)X(h)Z(\beta_\xi(h)).
\end{align}
After restoring the standard $ZX$ order,
\begin{equation}
    D_\xi\sigma(a,g,h)D_\xi^\dagger
    =
    \gamma^a
    \frac{\xi(h)}{\chi_{\beta_\xi(h)}(h)}
    Z(g+\beta_\xi(h))X(h).
    \label{equ:abelian_quadratic_label_update}
\end{equation}
Thus $(g,h)\mapsto(g+\beta_\xi(h),h)$, together with an efficiently
computable phase update.

\end{document}